\pdfoutput=1
\documentclass[10.5pt,a4paper]{article}

\newcommand{\ArxivAuthorName}{Weiran Zhao \qquad Ting Gao}
\newcommand{\ArxivAffiliation}{Center for Mathematical Sciences, Huazhong University of Science and Technology}
\newcommand{\ArxivEmail}{\texttt{weiran.zhao.271@gmail.com} \qquad \texttt{tgao0716@hust.edu.cn}}
\usepackage[a4paper,left=2.0cm,right=2.0cm,top=2.2cm,bottom=2.2cm,headheight=21pt]{geometry}
\usepackage[T1]{fontenc}
\usepackage[utf8]{inputenc}
\usepackage{amsmath,amssymb,amsthm,mathtools}
\usepackage{bm}
\usepackage{booktabs}
\usepackage{array}
\usepackage{tabularx}
\usepackage{multirow}
\usepackage{colortbl}
\usepackage{xcolor}
\usepackage{graphicx}
\usepackage{tikz}
\usetikzlibrary{arrows.meta,positioning,shapes.geometric,fit,backgrounds,calc}
\usepackage[most]{tcolorbox}
\usepackage{enumitem}
\usepackage{fancyhdr}
\usepackage{titlesec}
\usepackage{caption}
\usepackage{float}
\usepackage{needspace}
\usepackage{chngcntr}
\usepackage{hyperref}

\usepackage{newtxtext}
\usepackage[scaled=0.88]{helvet}
\usepackage[varqu,varl,scaled=0.86]{zi4}

\definecolor{Navy}{HTML}{0F2744}
\definecolor{NavySoft}{HTML}{1E3A5F}
\definecolor{Teal}{HTML}{0E7490}
\definecolor{TealBg}{HTML}{F0F9FF}
\definecolor{Emerald}{HTML}{0F766E}
\definecolor{EmeraldBg}{HTML}{ECFDF5}
\definecolor{Amber}{HTML}{B45309}
\definecolor{AmberBg}{HTML}{FFFBEB}
\definecolor{Indigo}{HTML}{4338CA}
\definecolor{IndigoBg}{HTML}{EEF2FF}
\definecolor{Crimson}{HTML}{B91C1C}
\definecolor{CrimsonBg}{HTML}{FEF2F2}
\definecolor{Slate}{HTML}{1E293B}
\definecolor{Muted}{HTML}{475569}
\definecolor{Border}{HTML}{CBD5E1}
\definecolor{RowTint}{HTML}{F8FAFC}
\definecolor{RowHi}{HTML}{EFF6FF}

\hypersetup{
  colorlinks=true,
  linkcolor=Navy,
  citecolor=Teal,
  urlcolor=Indigo,
  pdftitle={Sequential Admission and Predictive Participation of Symbolic Rules in Self-Evolving Agents under Delayed Feedback},
  pdfauthor={Weiran Zhao, Ting Gao}
}

\renewcommand{\headrulewidth}{0.4pt}
\renewcommand{\headrule}{\hbox to\headwidth{\color{Border}\leaders\hrule height \headrulewidth\hfill}}
\fancypagestyle{plain}{\fancyhf{}\fancyfoot[C]{\fontsize{9}{11}\selectfont\color{Slate}Page \thepage}\renewcommand{\headrulewidth}{0pt}}

\titleformat{\section}{\sffamily\Large\bfseries\color{Navy}}{\thesection}{0.75em}{}[\vspace{-4pt}{\color{Navy!25}\titlerule[0.6pt]}]
\titleformat{\subsection}{\sffamily\large\bfseries\color{NavySoft}}{\thesubsection}{0.65em}{}
\titleformat{\subsubsection}{\sffamily\normalsize\bfseries\color{Teal}}{\thesubsubsection}{0.6em}{}

\newtheoremstyle{enthm}
  {6pt}{6pt}{\normalfont}{}{\sffamily\bfseries\color{Navy}}{.}{0.5em}{}
\theoremstyle{enthm}
\newtheorem{proposition}{Proposition}
\newtheorem{lemma}{Lemma}
\newtheorem{theorem}{Theorem}

\newtheorem{remark}{Remark}

\tikzset{
  flowarr/.style={-{Stealth[length=2.2mm]}, line width=1.0pt, color=Navy!85},
  dasharr/.style={-{Stealth[length=2.0mm]}, line width=0.95pt, dashed, color=#1},
  pnode/.style={draw=#1!75, fill=white, rounded corners=3.5pt, align=left, inner sep=4.5pt, font=\sffamily\fontsize{8.0}{10.5}\selectfont, text=Slate, line width=0.8pt},
  softbox/.style={draw=#1!45, fill=#1!6, rounded corners=4pt, line width=0.8pt},
}

\newcommand{\code}[1]{\texttt{\small #1}}
\newcommand{\ind}{\mathbf{1}}
\newcommand{\E}{\mathbb{E}}
\newcommand{\Prob}{\mathbb{P}}
\newcommand{\tblnote}[1]{\vspace{2.5pt}\par\noindent{\fontsize{8.2}{10.8}\selectfont\color{Muted}#1}}

\begin{document}

% ==================== Title & Abstract ====================
\thispagestyle{plain}
\begin{center}
  {\sffamily\fontsize{14.8}{20.5}\selectfont\bfseries\color{Navy}
  Sequential Admission and Predictive Participation\\
  of Symbolic Rules in Self-Evolving Agents under Delayed Feedback}\\[6pt]
  {\fontsize{10.8}{14.0}\selectfont\bfseries\color{Slate}\ArxivAuthorName}\\[2.5pt]
  {\fontsize{9.5}{12.5}\selectfont\color{Muted}\ArxivAffiliation}\\[1.5pt]
  {\fontsize{9.2}{12.0}\selectfont\color{Muted}\ArxivEmail}
\end{center}

\vspace{4pt}
\begin{tcolorbox}[
  enhanced, breakable, colback=RowTint, colframe=Navy!35, borderline west={3pt}{0pt}{Navy},
  arc=2.5pt, left=3.8mm, right=3.8mm, top=2.6mm, bottom=2.6mm
]
  {\fontsize{9.4}{12.8}\selectfont
  {\sffamily\bfseries\color{Navy}Abstract}\quad
  When a self-evolving forecasting agent proposes a new symbolic rule, the holding-period return labels required to validate it have not yet settled. When should the rule be formally admitted, and how much may it participate during probation? We propose \textbf{Martingale-CEGAR}, decoupling reversible probationary weight from formal structural commitment. Candidates accumulate evidence across interleaved substreams matching the minimum causal settlement lag, latch daily, and commit at five-day decision boundaries. Absolute admission (\code{CalAbs}) tests cross-sectional ranking skill; same-stream joint admission (\code{CalIUT}) further requires paired rank gain over the parent on the same substream and step. Under explicit conditional-null assumptions on realized effective scores, we bound both online formal-promotion FDR (and time-uniform SupFDR) and the expected true-null shadow weight ratio at any pre-specified time and asset.

  In historical replays on CSI 300 and CSI 500 constituents, promotions occur in both pools under \code{CalAbs}, whereas all four \code{BalancedIUT} joint-gating paths record zero promotions. On CSI 500 under \code{CalAbs}, \code{CART} and \code{LLM} proposers promote 18 and 20 nodes over the full trajectory including warmup, achieving formal non-root participation in 393 and 357 of 432 evaluation epochs. The \code{LLM} proposer attains a five-day RankIC higher by $0.00092$ and a full-sample Net Sharpe ratio lower by $0.0120$. Across both pools and three historical windows, all six paired 95\% confidence intervals for proposer Net Sharpe differences span zero, as do intervals comparing downstream deep-tail free-boundary exits against the matched no-risk baseline.

  \vspace{3.5pt}
  \noindent{\sffamily\bfseries\color{Navy}Keywords:} anytime-valid inference; e-processes; online false discovery rate; delayed feedback; symbolic rule trees; probationary predictive participation; American option free boundary}
\end{tcolorbox}

% ==================== Section 1 ====================
\needspace{6\baselineskip}
\section{Introduction}
\label{sec:intro}

\subsection{The Delayed-Feedback Dilemma in Rule Admission and Core Empirical Finding}

In non-stationary, low-signal-to-noise cross-sectional financial forecasting, whenever a forecasting agent---whether driven by deterministic symbolic search or a large language model---proposes a new rule based on recent feedback, the system confronts an immediate decision dilemma: the holding-period return labels needed to validate that rule have not yet settled. Incorporating candidate rules prematurely amplifies false discoveries through adaptive search and repeated peeking; conversely, withholding all predictive influence until stringent statistical certification completes risks forfeiting the regime window in which a valid rule is most informative.

This paper addresses a unified scientific question: \textbf{While return labels remain unsettled, to what extent may a newly proposed rule participate in forecasting with reversible weight? Under what evidentiary criteria should the system formally commit the rule? And how do formal promotion counts, realized participation frequency, cross-sectional ranking quality, and trading performance differ in practice?} Inspired by the closed-loop refinement paradigm of Counterexample-Guided Abstraction Refinement (CEGAR \cite{clarke2000}), we introduce \textbf{Martingale-CEGAR}. The framework decouples reversible probationary participation from formal admission and controls two distinct statistical estimands over substreams interleaved by the minimum causal settlement lag: (i) the \textbf{online false discovery rate (FDR)} of formal structural promotions, and (ii) the \textbf{expected true-null predictive weight ratio} of probationary rules at any pre-specified time and stock.

Historical replays across CSI 300 and CSI 500 A-share constituents yield a concrete, quantitatively grounded core finding. On CSI 500 under \code{CalAbs}, \code{CART} and \code{LLM} each promote 2 nodes during the 2016--2017 warmup (84 five-day epochs) and promote 16 and 18 nodes during the 2018--2026 evaluation window (432 epochs), totaling 18 and 20 promoted nodes over the full trajectory. Across the 432 evaluation epochs, they exhibit formal non-root participation in 393 and 357 epochs (\code{LLM} minus \code{CART} is 36 fewer epochs, or $-8.33$ percentage points). Listing \code{CART} first and \code{LLM} second, their five-day cross-sectional median-rank correlations (RankIC) are $0.05869$ and $0.05961$ (\code{LLM} higher by $0.00092$), their full-sample geometric annualized net returns are $+2.09\%$ and $+1.87\%$ (computed from unrounded ledger values, \code{LLM} lower by $0.23$ percentage points), and their full-sample Net Sharpe ratios are $+0.2042$ and $+0.1922$ (\code{LLM} lower by $0.0120$, 95\% CI spanning zero). This replay demonstrates that formal promotion counts cannot summarize realized participation, ranking quality, or trading outcomes; all four layers must be evaluated jointly within one coherent framework.

\subsection{Main Contributions and Related Literature}

Our academic contributions are distilled into three parts:
\begin{enumerate}[leftmargin=2em,itemsep=2pt]
  \item \textbf{Probation, promotion, and hibernation for editable symbolic trees under delayed settlement}: On a four-state symbolic tree isolating macro-regime routing (8 market features) from stock selection (8 cross-sectional features), we establish event-driven triggers, finite-horizon budget allocation, daily admission latching, and five-day boundary commitment, clearly separating reversible probationary weights, formal active-tree aggregation weights, and survivor renormalization upon hibernation.
  \item \textbf{Conditional control of formal false promotions and fixed-time true-null shadow weight ratios}: Without assuming statistical independence across interleaved substreams, we establish three-phase virtual supermartingale domination around realized effective scores (Proposition \ref{prop:virtual}), proving online FDR and SupFDR bounds for single-channel absolute admission (Theorem \ref{thm:calabs}) and same-stream joint admission (Theorem \ref{thm:caliut}), a fixed-time and fixed-stock expected true-null shadow weight-ratio bound (Theorem \ref{thm:shadow}), a single-detector mean time-to-first-alarm lower bound (Theorem \ref{thm:arl}), and an active-tree trajectory squared-loss regret bound (Theorem \ref{thm:regret}).
  \item \textbf{Dual-pool four-layer empirical evidence and a downstream execution case study}: On CSI 300 and CSI 500 historical paths, we document directional divergences across promotions, formal and shadow participation, cross-sectional RankIC, and net trading metrics (geometric annualized net return, Net Sharpe, and maximum drawdown), and evaluate a normalized American put free-boundary exit rule as a downstream execution case study via three classes of paired comparisons.
\end{enumerate}

\textbf{Relationship to three nearest literature threads and the new cross-clock coupling problem.} Building on anytime-valid testing by betting, lag-split e-processes, and cross-filtration evidence combination \cite{ville1939,waudby2024,henzi2022,choe2024}, this paper engages directly with three closely related lines of work:
\begin{itemize}[leftmargin=2em,itemsep=1.5pt]
  \item \textbf{Decoupling LLM proposals from a frozen statistical referee}: Qu, Chen, and Wang \cite{qu2026} analyze separating LLM factor proposals from a frozen statistical referee together with admission waiting costs and portfolio outcomes. We extend from flat factor screening to local symbolic-tree edits (macro splits and leaf re-metric resets) and introduce bounded reversible probationary participation during the validation period.
  \item \textbf{Asynchronous online multiple testing and time-uniform bounds}: Xu and Ramdas \cite{xu2024} (Section 5) introduce asynchronous online e-LOND, Xu and Ramdas \cite{xu2022} study dynamic online multiple testing and time-uniform supremum FDR (SupFDR), and Berger \cite{berger1982} establishes the intersection-union testing (IUT) principle.
  \item \textbf{Alternate subtrees and growing-expert aggregation}: Esteban et al.\ \cite{esteban2024} (MLHAT) permit alternate subtrees to contribute weighted predictions before replacing primary branches, Mourtada and Maillard \cite{mourtada17a} and the sleeping-experts literature \cite{freund1997,herbster1998,joulani2013} analyze tracking regret with growing expert pools, and Chugg et al.\ \cite{chugg2026} study e-value multi-agent statistical contracts. We explicitly separate reversible probationary slot weights, monotone cumulative formal promotions, and active-tree aggregation weights, deriving separate conditional bounds and trajectory certificates for each.
\end{itemize}

Beyond these foundations, our two-clock design introduces a specific statistical coupling problem: once a candidate rule satisfies the daily admission criteria on an odd/even substream and latches admission while awaiting formal commitment at the next five-day epoch boundary, its production wealth immediately freezes against further daily updates, yet an already-frozen in-flight bet remains unsettled on the opposite interleaved substream; meanwhile, the latched slot may continue receiving positive shadow weight before cumulative formal discoveries $R_t$ increment. Naively applying per-stream real-vs.-virtual wealth domination across both substreams fails because adverse settlement of the opposite-stream in-flight bet can drive virtual wealth below frozen production wealth. Proposition \ref{prop:virtual} resolves this by partitioning probation into unlatched, latched-pending-commit, and latched-retired phases, retaining per-stream domination while unlatched and switching to a cross-stream virtual mean-wealth lower bound $1/\alpha_j$ during the pending-commit phase---guaranteed because the triggering stream carries no duplicate in-flight bet---to bridge cleanly into Theorems \ref{thm:calabs}--\ref{thm:shadow}.

For closed-loop feedback, the system locally records the predicates, feature subsets, and terminal wealth of retired candidates; the \code{LLM} proposer branch retrieves up to four relevant records and passes only a sanitized summary containing operation type, predicate feature names, leaf feature names, and rejection status to the language model (omitting raw numeric thresholds and wealth values). Detailed module-by-module literature attribution is provided in Appendix \ref{app:related} (Table \ref{tab:attribution}).

% ==================== Section 2 ====================
\needspace{6\baselineskip}
\section{How Candidate Rules Enter Prediction: Two Clocks, Symbolic Trees, and Local Experts}
\label{sec:method}

\subsection{The Two-Clock Timeline Through a Real Rule Lifecycle}
\label{sec:clocks}

We begin with a concrete historical rule to anchor the full lifecycle. On the CSI 300 \code{CalAbs-LLM} path, the sole formally promoted split node \code{N15} branches from root \code{N0} under macro coverage condition \code{(mkt\_ret\_60d > 0.003) OR (mkt\_dd\_60d > -0.053)}. During probation, it accumulates daily-return evidence across interleaved substreams while contributing bounded shadow weight to the blended forecast. The promotion log for \code{N15} records settled epoch index 331; the engine executes the formal commitment while preparing forecasts for epoch 333, making \code{N15} formally eligible starting at epoch 333, and the node ends the sample in \code{HIBERNATED} status.

To prevent timescale conflation, we strictly separate five clock and horizon symbols throughout the paper: $t \in \mathbb{Z}_{\ge 0}$ indexes \textbf{daily execution days}, $k \in \mathbb{Z}_{\ge 0}$ indexes \textbf{five-day decision epochs} (one regular evolution epoch every five trading days), $s \in \{0, \dots, d-1\}$ indexes \textbf{modulo-$d$ interleaved substreams}, $r \in \mathbb{Z}_{\ge 0}$ indexes \textbf{within-stream steps}, and $\tau > 0$ is reserved exclusively for residual American put protection maturity in Section \ref{sec:option_risk} (detector alarm times use subscripted $T$, and the Shiryaev--Roberts statistic $R^{\mathrm{SR}}$ is distinguished from cumulative formal discoveries $R_t$). On both daily and five-day grids, adjacent open-to-open return intervals share the intermediate trading day's opening boundary and follow a strict causal sequence:
\begin{enumerate}[leftmargin=2em,itemsep=2pt]
  \item \textbf{Daily clock (lag $d_{\mathrm{daily}} = 2$ trading days)}: After close $t-1$, using only public features $\mathcal{X}_t$ available by close $t-1$ and the settled history $\mathcal{G}_t^{\mathrm{settle}}$, the engine freezes the decision $\sigma$-field $\mathcal{I}_t := \sigma(\mathcal{G}_t^{\mathrm{settle}}, \mathcal{X}_t)$, tree coverage masks $M_{j,t}$, predictable betting eligibility, raw and calibrated forecasts, normalization scales, and broker order intents (the newest matured daily return at that moment is $\mathrm{open}(t-2)\to\mathrm{open}(t-1)$). Betting fractions $\lambda_{u,j,s,t}$ are already fixed following stream $s$'s previous eligible update; current settlement reads that predetermined value before updating the next fraction, and forecast packets do not store separate bets. At open $t$, splits, dividends, and share-swap mergers settle first, followed by order execution under prior-close frozen intents. The current endpoint return $[\mathrm{open}(t), \mathrm{open}(t+1)]$ and endpoint validity mask $V_t$ (yielding realized effective coverage $A_{j,t} := M_{j,t} \cap V_t$) mature at open $t+1$, determine post-settlement step validity, and enter decisions no earlier than day $t+2$. Pre-forecast coverage $M_{j,t}$, predictable betting eligibility, settlement-revealed valid endpoints $V_t$, and post-settlement effective update status are strictly separated.
  \item \textbf{Five-day clock (lag $d = 2$ five-day epochs) and latched commitment}: Five-day return labels span the open of epoch $k$ to the open of epoch $k+1$ and enter pre-open evolution and aggregation no earlier than epoch $k+2$. On the daily admission clock, a probationary slot latches an admission flag only when \textbf{the required channel(s) are active on the current step, within-stream effective update counts meet the minimum threshold (at least 8 steps per stream), and within-stream required wealth reaches $d/\alpha_j$} (exact thresholds in Section \ref{sec:theory}); latched admissions then wait independently until the next five-day epoch boundary for formal commitment.
\end{enumerate}

Splitting modulo $d$ into $d$ interleaved substreams $s \in \{0,\dots,d-1\}$, let $t_{s,r} = s + r d$ denote the calendar execution day corresponding to step $r$ on substream $s$ (and $k_{s,r} = s + r d$ on the five-day grid). Defining the post-settlement $\sigma$-field $\mathcal{F}_{s,r} := \mathcal{G}_{t_{s,r}+d}^{\mathrm{settle}}$ and $\mathcal{F}_{s,-1} := \mathcal{G}_{t_{s,0}}^{\mathrm{settle}}$ yields a nested within-stream filtration chain requiring no cross-stream independence:
\begin{equation}\label{eq:filtration}
  \mathcal{F}_{s,r-1} \;=\; \mathcal{G}_{t_{s,r}}^{\mathrm{settle}} \;\subseteq\; \mathcal{I}_{t_{s,r}} \;\subseteq\; \mathcal{G}_{t_{s,r}+d}^{\mathrm{settle}} \;=\; \mathcal{F}_{s,r}.
\end{equation}

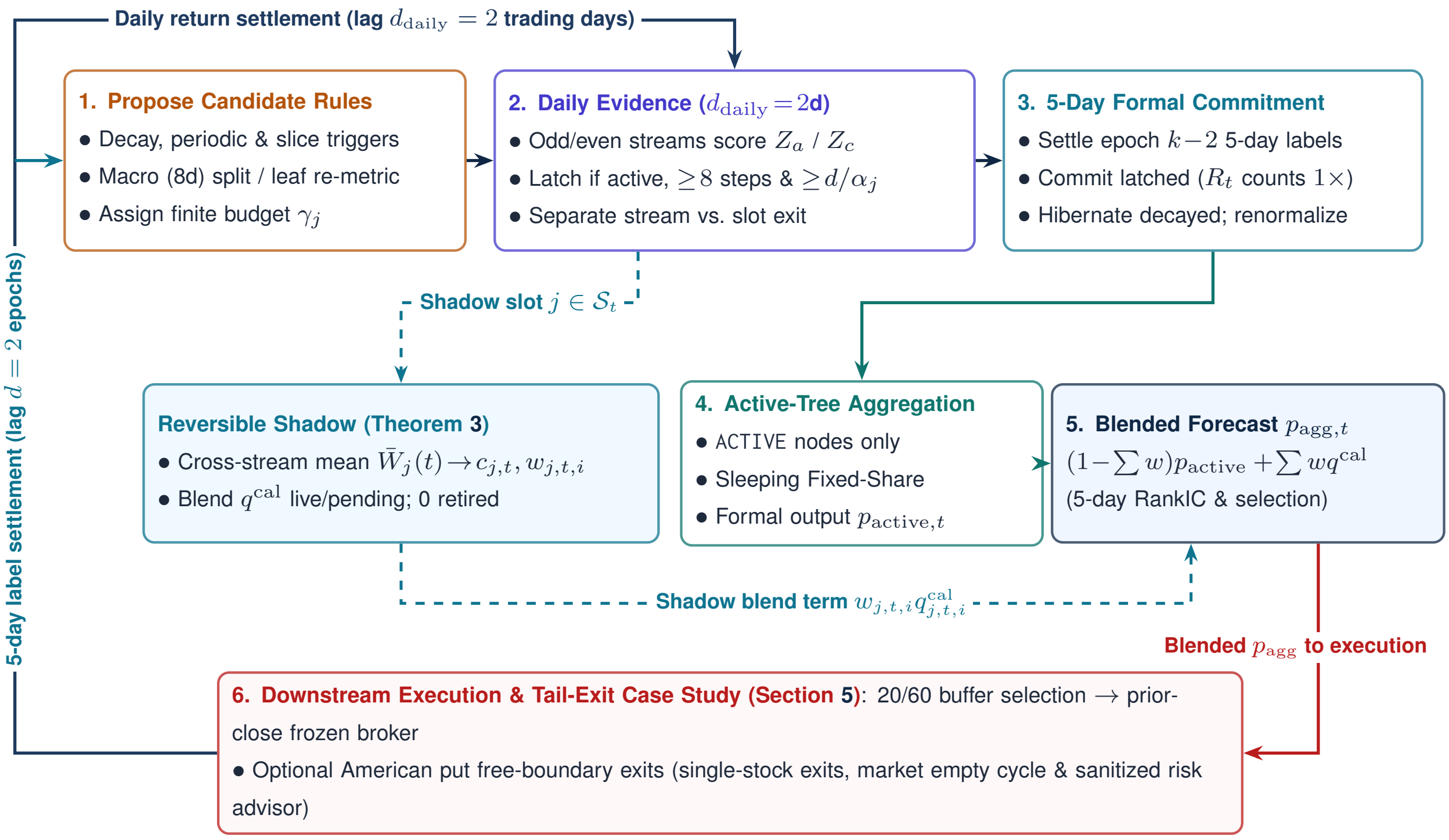
\begin{figure}[!htbp]
\centering
\begin{tikzpicture}
  % Tier 1: Left-to-right crisp layout at native 8.0pt (total width ~16.5 cm inside 17.0 cm textwidth)
  \node[pnode=Amber, text width=4.25cm, minimum height=2.05cm] (P1) at (0, 0) {%
    \textbf{\color{Amber}1. Propose Candidate Rules}\\
    $\bullet$ Decay, periodic \& slice triggers\\
    $\bullet$ Macro (8d) split / leaf re-metric\\
    $\bullet$ Assign finite budget $\gamma_j$
  };
  \node[pnode=Indigo, text width=5.15cm, minimum height=2.05cm] (P2) at (5.35, 0) {%
    \textbf{\color{Indigo}2. Daily Evidence ($d_{\mathrm{daily}}\!=\!2$d)}\\
    $\bullet$ Odd/even streams score $Z_a$ / $Z_c$\\
    $\bullet$ Latch if active, $\ge\!8$ steps \& $\ge\!d/\alpha_j$\\
    $\bullet$ Separate stream vs.\ slot exit
  };
  \node[pnode=Teal, text width=4.45cm, minimum height=2.05cm] (P3) at (10.80, 0) {%
    \textbf{\color{Teal}3. 5-Day Formal Commitment}\\
    $\bullet$ Settle epoch $k\!-\!2$ 5-day labels\\
    $\bullet$ Commit latched ($R_t$ counts $1\times$)\\
    $\bullet$ Hibernate decayed; renormalize
  };

  % Tier 2: Shadow path & Formal aggregation & Final blend
  \node[pnode=Teal, fill=TealBg, text width=5.55cm, minimum height=1.80cm] (SH) at (1.55, -3.45) {%
    \textbf{\color{Teal}Reversible Shadow (Theorem \ref{thm:shadow})}\\
    $\bullet$ Cross-stream mean $\bar{W}_j(t) \!\to\! c_{j,t}, w_{j,t,i}$\\
    $\bullet$ Blend $q^{\mathrm{cal}}$ live/pending; 0 retired
  };
  \node[pnode=Emerald, text width=3.80cm, minimum height=1.80cm] (P4) at (6.80, -3.45) {%
    \textbf{\color{Emerald}4. Active-Tree Aggregation}\\
    $\bullet$ \code{ACTIVE} nodes only\\
    $\bullet$ Sleeping Fixed-Share\\
    $\bullet$ Formal output $p_{\mathrm{active},t}$
  };
  \node[pnode=Navy, fill=RowHi, text width=4.15cm, minimum height=1.80cm] (AGG) at (11.20, -3.45) {%
    \textbf{\color{Navy}5. Blended Forecast $p_{\mathrm{agg},t}$}\\
    $(1\!-\!\sum w)p_{\mathrm{active}} + \!\sum w q^{\mathrm{cal}}$\\
    (5-day RankIC \& selection)
  };

  % Tier 3: Execution & Risk Control
  \node[pnode=Crimson, fill=CrimsonBg!55, text width=11.35cm, minimum height=1.38cm] (EX) at (5.30, -6.75) {%
    \textbf{\color{Crimson}6. Downstream Execution \& Tail-Exit Case Study (Section \ref{sec:option_risk})}: 20/60 buffer selection $\to$ prior-close frozen broker\\
    $\bullet$ Optional American put free-boundary exits (single-stock exits, market empty cycle \& sanitized risk advisor)
  };

  % Main backbone arrows
  \draw[flowarr, color=Navy] (P1.east) -- (P2.west);
  \draw[flowarr, color=Navy] (P2.east) -- (P3.west);
  % P3 -> P4 routed cleanly between Tier 1 and Tier 2
  \draw[flowarr, color=Emerald] (P3.south) -- ++(0, -0.58) -| (P4.north);
  % P2 -> SH routed cleanly from P2 south-west
  \draw[dasharr=Teal] ($(P2.south)+(-1.1,0)$) -- ++(0, -0.58) -| node[pos=0.25, fill=white, inner sep=1.4pt, font=\sffamily\fontsize{7.7}{9.0}\selectfont\bfseries, text=Teal]{Shadow slot $j \in \mathcal{S}_t$} (SH.north);
  % P4 -> AGG
  \draw[flowarr, color=Emerald] (P4.east) -- (AGG.west);
  % SH -> AGG routed cleanly in wide channel between Tier 2 and Tier 3
  \draw[dasharr=Teal] (SH.south) -- ++(0, -0.68) -| node[pos=0.26, fill=white, inner sep=1.8pt, font=\sffamily\fontsize{7.7}{9.0}\selectfont\bfseries, text=Teal]{Shadow blend term $w_{j,t,i}q_{j,t,i}^{\mathrm{cal}}$} ($(AGG.south)+(-0.65,0)$);

  % AGG -> EX routed cleanly outside right side
  \draw[flowarr, color=Crimson] ($(AGG.south)+(0.80,0)$) |- (EX.east);
  \node[font=\sffamily\fontsize{7.7}{9.0}\selectfont\bfseries, text=Crimson, fill=white, inner sep=1.5pt, anchor=east] at (13.30, -5.55) {Blended $p_{\mathrm{agg}}$ to execution};

  % Two explicit delayed causal feedback loops routed far outside left of P1
  \draw[flowarr, color=NavySoft] (EX.west) -- (-2.85, -6.75) -- (-2.85, 1.60) -- node[pos=0.50, fill=white, inner sep=2pt, font=\sffamily\fontsize{7.7}{9.0}\selectfont\bfseries, text=NavySoft]{Daily return settlement (lag $d_{\mathrm{daily}}=2$ trading days)} (5.35, 1.60) -- (P2.north);
  \draw[flowarr, color=Teal] (-2.85, 0) -- (P1.west);
  \node[font=\sffamily\fontsize{7.7}{9.0}\selectfont\bfseries, text=Teal, fill=white, inner sep=1.8pt, rotate=90] at (-2.85, -3.40) {5-day label settlement (lag $d=2$ epochs)};
\end{tikzpicture}
\caption{Two-clock workflow of Martingale-CEGAR for sequential rule admission and reversible probationary participation. The formal admission pathway governs whether a node enters the \code{ACTIVE} tree at a five-day epoch boundary to form $p_{\mathrm{active}}$; the reversible shadow pathway assigns per-stock weights $w_{j,t,i}$ from settled cross-stream mean wealth to form the blended output $p_{\mathrm{agg}}$, which then feeds downstream portfolio execution and optional tail-exit rules.}
\label{fig:architecture}
\end{figure}

Table \ref{tab:notation} summarizes the core mathematical notation, Figure \ref{fig:architecture} illustrates the two converging pathways of formal admission and reversible shadow participation, and the subsequent five-step protocol box separates production logic from proof virtual accounting.

\begin{table}[!htbp]
\centering
\caption{Summary of Core Mathematical Notation and Measurability (Clocks, Discovery Counts, and Detector Statistics Strictly Separated)}
\label{tab:notation}
\renewcommand{\arraystretch}{1.15}
\setlength{\tabcolsep}{5pt}
\footnotesize
\begin{tabularx}{\textwidth}{@{}>{\raggedright\arraybackslash}p{4.45cm} >{\raggedright\arraybackslash}X@{}}
\toprule
\textbf{Symbol} & \textbf{Mathematical Meaning and Measurability} \\
\midrule
$t, k \in \mathbb{Z}_{\ge 0}$; $s, r$; $\tau > 0$ & Daily execution index, five-day epoch index; modulo-$d$ substream and within-stream step; $\tau$ reserved exclusively for American put protection horizon (years) \\
\rowcolor{RowTint}
$\mathcal{G}_t^{\mathrm{settle}}, \mathcal{I}_t, \mathcal{F}_{s,r}, \mathcal{B}_b$ & Pre-open settled filtration, period-$t$ decision $\sigma$-field $\sigma(\mathcal{G}_t^{\mathrm{settle}}, \mathcal{X}_t)$, post-settlement substream filtration, and birth-decision filtration \\
$M_{j,t}, V_t, A_{j,t}$ & Pre-forecast coverage set ($\mathcal{I}_t$-measurable), settlement endpoint validity mask, and realized effective coverage $A_{j,t} = M_{j,t} \cap V_t$ \\
\rowcolor{RowTint}
$q_{j,t}^{\mathrm{raw}}, q_{j,t}^{\mathrm{cal}}, p_{\mathrm{active},t}, p_{\mathrm{agg},t}$ & Candidate raw ranking score, online calibrated probability, active-tree formal aggregate, and final forecast after reversible shadow blending \\
$Z_{u,j,t}^{\mathrm{eff}} \ge -1$; $L_{s,r} \ge -1$ & Realized effective admission score on channel $u \in \{a, c\}$ (0 on skipped/degenerate steps); realized effective decay-detector score \\
\rowcolor{RowTint}
$W_{u,j,s}(t), \widetilde{W}_{u,j,s}(t)$ & Production wealth of slot $j$ on substream $s$, channel $u$, and virtual proof supermartingale (both initialized at $1$) \\
$\alpha, \gamma_j, \alpha_j, b_j, R_t$ & Nominal risk level, finite spending weight, birth-locked slot level, birth decision clock, and cumulative committed formal promotions by $t$ \\
\rowcolor{RowTint}
$R_{s,r}^{\mathrm{SR}}, D_{s,r}^{\mathrm{CU}}, T_{s,\mathrm{cal}}^{\mathrm{SR}}, T_{s,\mathrm{eff}}^{\mathrm{SR}}$ & Grid-averaged SR and Page-CUSUM detector statistics, single-stream calendar alarm step, and effective alarm step (distinct from $R_t$ and $\tau$) \\
$\mathcal{S}_t = \mathcal{S}_t^{\mathrm{act}} \sqcup \mathcal{S}_t^{\mathrm{lat+}} \sqcup \mathcal{S}_t^{\mathrm{lat-}}$ & Internal three-phase partition of \code{SHADOW} slots: unlatched, admission-latched pending 5-day commit, and retirement-latched (no 5th tree state) \\
\rowcolor{RowTint}
$b^*(\tau, \sigma, r_{\mathrm{eff}}), x_t, d_{\mathrm{mkt},t}$ & Normalized American put free boundary, normalized spot ratio $S_t/K_t$, and signed market distance to boundary $x_{\mathrm{mkt},t} - b^*_{\mathrm{mkt},t}$ \\
\bottomrule
\end{tabularx}
\end{table}

\needspace{16\baselineskip}
\begin{tcolorbox}[
  enhanced, colback=RowTint, colframe=NavySoft!50,
  title={\sffamily\fontsize{8.8}{10.5}\selectfont\bfseries Five-Step Probation and Commitment Protocol: Production Logic vs.\ Proof Virtual Accounting},
  coltitle=white, colbacktitle=Navy, arc=2pt, left=3mm, right=3mm, top=2mm, bottom=2mm
]
{\fontsize{8.3}{11.2}\selectfont
\begin{enumerate}[leftmargin=1.6em,itemsep=2pt]
  \item[\textbf{(1)}] \textbf{Pre-Open Freeze ($\mathcal{I}_t$)}: \emph{[Production]} Freeze coverage mask $M_{j,t}$, raw score $q^{\mathrm{raw}}$, calibrated probability $q^{\mathrm{cal}}$, normalization scale $c_t$, and predictable eligibility; read the betting fraction $\lambda_{u,j,s,t}$ already fixed after stream $s$'s previous eligible update. \emph{[Virtual]} Set $\lambda^{\mathrm{virt}} = \lambda$ for unlatched slots whose stream $s$ is not yet retired, and $0$ otherwise.
  \item[\textbf{(2)}] \textbf{Daily Settlement and Gating}: \emph{[Production]} Reveal $V_t$, score on $A_{j,t} = M_{j,t} \cap V_t$, update eligible unlatched candidates, and test admission latching sequentially ($\alpha_j>0$, required channel(s) active on the current step, within-stream effective counts $\ge 8$, and within-stream wealth $\ge d/\alpha_j$); if unmet, test \textbf{single-stream early retirement} (stream step cap or early-exit wealth floor) first, and separately test \textbf{whole-slot retirement latching} (all streams retired or slot age cap). \emph{[Virtual]} Mirror updates on unlatched slots $\mathcal{S}_t^{\mathrm{act}}$, preserving per-stream domination $W_{u,j,s}(t) \le \widetilde{W}_{u,j,s}(t)$.
  \item[\textbf{(3)}] \textbf{Latched-Pending-Commit Phase ($\mathcal{S}_t^{\mathrm{lat+}}$)}: \emph{[Production]} Real wealth freezes against daily updates upon latching, while the slot may still contribute shadow weight via its frozen cross-stream mean wealth. \emph{[Virtual]} Continue settling any opposite-stream in-flight bet frozen prior to latching, while placing no new bets on the triggering stream so $\bar{W}_{u^*,j}^{\mathrm{virt}}(t) \ge 1/\alpha_j$, ensuring $w_{j,t,i} \le 1 \le \alpha_j \bar{W}_{u^*,j}^{\mathrm{virt}}(t)$.
  \item[\textbf{(4)}] \textbf{Five-Day Decision Boundary}: \emph{[Production]} Execute in order: settle epoch $k-2$ five-day labels, commit latched promotions/retirements, and generate epoch $k$ forecasts; each slot increments $R_t$ by $1$ only upon its initial formal promotion commitment. \emph{[Virtual]} Invoke $\max(1, R_t) \ge 1 + R_{b_j}^-$ strictly on $\{D_j(t)=1\}$.
  \item[\textbf{(5)}] \textbf{Retirement Exit and Later States}: \emph{[Production]} Retirement-latched ($\mathcal{S}_t^{\mathrm{lat-}}$) or exited slots receive zero shadow weight; subsequent hibernation or wake-up never re-increments $R_t$ or clears historical wealth records. \emph{[Virtual]} Zero-weight slots contribute zero numerator error, and monotone $R_t$ preserves the denominator lower bound.
\end{enumerate}
}
\end{tcolorbox}

\subsection{Four-State Symbolic Tree, Trigger Mechanisms, and Finite-Horizon Budget Allocation}
\label{sec:tree_budget}

\textbf{Four-state lifecycle and feature isolation.} The symbolic tree has maximum depth 3, with every node occupying one of four states: formally active (\code{ACTIVE}), probationary (\code{SHADOW}), hibernated memory (\code{HIBERNATED}), or permanently retired (\code{RETIRED}). Without introducing a fifth tree state, \code{SHADOW} is internally partitioned into unlatched updating, admission-latched pending five-day commit, and retirement-latched phases. The initial tree contains only root \code{N0} covering all observations. When an active node decays or is superseded, it moves to \code{HIBERNATED} and leaves the active expert pool, with surviving active experts renormalized proportionally to their existing weights; initial weights are borrowed along the ancestor chain at proportion $\eta$ only when a candidate formally commits promotion or a hibernated node passes wake-up certification. A non-root node that remains hibernated for 60 consecutive five-day epochs with wake-up statistic below $1.5$ transitions permanently to \code{RETIRED}.

Internal routing predicates may reference only 8 macro market-state features (20- and 60-day cumulative market returns \code{mkt\_ret\_20d}/\code{60d}, 5/20-day volatility ratio \code{mkt\_vol\_ratio\_5\_20}, 60-day rolling drawdown \code{mkt\_dd\_60d}, limit-up/down breadth \code{mkt\_limit\_up/dn\_breadth}, standardized market turnover \code{mkt\_turnover\_z}, and 20-day cross-sectional dispersion \code{mkt\_cs\_disp\_20d}). Leaf experts may reference only 8 cross-sectional stock features (5-day reversal, 20- and 60-day momentum, 20-day volatility, standardized turnover, 20-day Amihud illiquidity, intraday price location, and volume-price correlation).

\textbf{Three trigger classes and finite-horizon spending allocation.} Three triggers operating strictly on settled history initiate local structural edits (macro-predicate splits or route-preserving leaf re-metric resets): (1) active-node Shiryaev--Roberts (SR) decay-detector alarms; (2) periodic comparative probes; and (3) macro sub-slice opportunity probes (triggered when a macro quantile slice exhibits a ranking skill gap exceeding $0.06$ relative to the full sample in settled history, subject to a 10-epoch minimum interval). Relative to the short-budget baseline, the balanced configuration jointly modifies multiple scheduling controls: nominal level $\alpha$ increases from $0.10$ to $0.15$; the decay-detector target lower bound $B_{\mathrm{ARL}}$ decreases from $20$ to $6$---under the two-stream mapping $h(2, B_{\mathrm{ARL}}) = 2(2 B_{\mathrm{ARL}} - 1)$, reducing the two-stream detector threshold from $78$ to $22$ (distinct from the daily admission threshold $d/\alpha_j$); cooldown tightens from $6$ to $4$ epochs; periodic probe cadence shortens from $36$ to $14$ epochs; concurrent proposal groups per parent rise from $1$ to $2$; and the macro sub-slice opportunity probe is enabled.

For up to $K$ positive-budget candidate slots, we construct the $q=1$ \textbf{finite-horizon telescoping spending sequence}:
\begin{equation}\label{eq:finite_telescoping}
  \gamma_j \;=\; \frac{c(c + K)}{K(c + j - 1)(c + j)}\,\ind\{1 \le j \le K\}, \qquad \sum_{j=1}^{K}\gamma_j \;=\; 1.
\end{equation}
Under the balanced configuration $(c=80, q=1, K=120)$, weights are positive for slots $1$ through $120$ and strictly zero from slot $121$ onward (CSI 500 \code{CalAbs-CART} utilizes all 120 slots). For the $j$-th candidate slot born at decision clock $b_j$, the asynchronous online e-LOND birth level is defined as
\begin{equation}\label{eq:elond_budget}
  \alpha_j \;:=\; \min\!\Big(1,\; \alpha \gamma_j (1 + R_{b_j}^-)\Big),
\end{equation}
where $R_{b_j}^-$ denotes the cumulative number of formal promotions committed prior to decision $b_j$ (never decremented by subsequent hibernation or retirement; finite-precision rational rounding details appear in Appendix \ref{app:numerics}). Table \ref{tab:budget_compare} compares per-slot weights across the illustrative infinite sequence, empirical short-budget baseline, and balanced finite-horizon schedule: at slot 45, the balanced weight $\gamma_{45}$ equals $21.20\times$ the formula-extrapolated empirical short-budget baseline and $22.47\times$ the illustrative infinite sequence (empirically, the short-budget baseline spawns 6 candidate slots per pool).

\begin{table}[!htbp]
\centering
\caption{Comparison of Spending Parameters, Slot-45 Weight $\gamma_{45}$, and Reference Scope Across Three Budget Schedules}
\label{tab:budget_compare}
\renewcommand{\arraystretch}{1.15}
\setlength{\tabcolsep}{5pt}
\footnotesize
\begin{tabularx}{\textwidth}{@{}>{\raggedright\arraybackslash}p{3.95cm} c c r X@{}}
\toprule
\textbf{Budget Configuration} & \textbf{Nominal $\alpha$} & \textbf{Spending Params} & \textbf{Slot-45 $\gamma_{45}$} & \textbf{Ratio vs.\ Balanced \& Empirical Scope} \\
\midrule
Illustrative infinite fast-decay & Weights only & $c=1.2,\, q=1.15$ & $0.00038282$ & Balanced is $22.47\times$ (illustrative sequence) \\
\rowcolor{RowTint}
Empirical short-budget CART & $0.10$ & $c=3,\, q=1.6$ & $0.00040568$ & Formula-extrapolated $21.20\times$; 6 empirical slots/pool \\
Balanced finite-horizon budget & $0.15$ & $c=80,\, q=1,\, K=120$ & $0.00860215$ & Positive for 1--120, 0 after; CSI 500 CART uses 120 \\
\bottomrule
\end{tabularx}
\tblnote{Note: The finite-horizon schedule satisfies $\sum_{j=1}^K \gamma_j = 1$ over $1 \le j \le K$ and assigns exact weight $0$ for $j > K$.}
\end{table}

\subsection{Two Classes of Local Leaf Experts and Offline Proposal Protocol}
\label{sec:tree_leaf}

Root \code{N0} and residual child nodes along an available ancestor chain employ two distinct fitting procedures. Both share clipped univariate standardization ($z \in [-4, 4]$) and a three-block nonlinear basis mapping: given $k_f$ selected cross-sectional stock features ($2 \le k_f \le 8$) standardized into $\mathbf{z}$, three coordinatewise blocks are concatenated into a design vector of dimension at most $3 k_f \le 24$,
\begin{equation}\label{eq:basis_map}
  \bm{\phi}(\mathbf{z}) \;=\; \left[\mathbf{z},\;\; \frac{\mathbf{z}^2 - 1}{2},\;\; \max(\mathbf{z}, 0) - 0.3989422804\right],
\end{equation}
without cross-feature product interactions. Both classes enforce a historical observation cap of $240{,}000$ stock-epoch rows, bandwidth scale $g(b) := \max\{0.25, (b/2)^2\}$, fast-decay age weights $\omega_m = 0.995^{\Delta k_m}$ ($\Delta k_m = \max(1, k - k_m)$), prior pseudo-count $\alpha_0 = 12.0$, and prior center $p_0 = 0.5$.

\textbf{(1) Root two-timescale long-anchored ridge regression (\code{N0}).} The root node estimates feature standardization means and standard deviations using normalized slow-decay weights ($0.9995^{\Delta k_m}$) with base ridge penalty $\lambda_0 = 1200\, g(b)$ in three sequential steps:
\begin{enumerate}[leftmargin=2em,itemsep=1.5pt]
  \item \emph{Slow-decay long-anchor fit}: Rescale slow weights to match the total fast-weight mass $\sum_m \omega_m$ (denoted $\tilde{\omega}_m^{\mathrm{long}}$), form long-anchor intercept $\bar{y}_{\mathrm{long}} = (\alpha_0 p_0 + \sum_m \tilde{\omega}_m^{\mathrm{long}} Y_m)/(\alpha_0 + \sum_m \omega_m)$, and fit structural anchor coefficients $\hat{\bm{\theta}}_{\mathrm{long}}$ under penalty $\lambda_0$.
  \item \emph{Fast-decay fit shrunk toward the long anchor}: Using fast weights $\omega_m$ and intercept $\bar{y}_{\mathrm{short}} = (\alpha_0 p_0 + \sum_m \omega_m Y_m)/(\alpha_0 + \sum_m \omega_m)$, define anchor-shrinkage penalty $\lambda_{\mathrm{anc}} = \frac{w_{\mathrm{anc}}}{1 - w_{\mathrm{anc}}}\lambda_0$ with $w_{\mathrm{anc}} = 0.55$, and solve
  \begin{equation}\label{eq:root_ridge}
    \hat{\bm{\theta}}_{\mathrm{short}} \;=\; \arg\min_{\bm{\theta}} \left\{ \sum_{m \in \mathcal{D}_0^{\mathrm{settle}}} \omega_m \big[(Y_m - \bar{y}_{\mathrm{short}}) - \bm{\phi}(\mathbf{z}_m)^\top \bm{\theta}\big]^2 + \lambda_0 \|\bm{\theta}\|_2^2 + \lambda_{\mathrm{anc}}\|\bm{\theta} - \hat{\bm{\theta}}_{\mathrm{long}}\|_2^2 \right\}.
  \end{equation}
  \item \emph{24-epoch stability-gated blend}: Whenever the settled history contains at least 36 \textbf{distinct} settled epochs and the trailing 24 epochs contain at least 64 rows, center those trailing labels around their unweighted sample mean and fit a recent estimate $\hat{\bm{\theta}}_{\mathrm{rec}}$ with ridge penalty $\max(\lambda_0/2,\, 50)$. Provided both $\|\hat{\bm{\theta}}_{\mathrm{rec}}\|_2 > 10^{-10}$ and $\|\hat{\bm{\theta}}_{\mathrm{long}}\|_2 > 10^{-10}$, compute clipped nonnegative cosine alignment $c_{\mathrm{align}} = \mathrm{clip}(\cos(\hat{\bm{\theta}}_{\mathrm{rec}}, \hat{\bm{\theta}}_{\mathrm{long}}), 0, 1)$ and modulate the short-term weight to $\eta_{\mathrm{eff}} = (1 - w_{\mathrm{anc}})(0.20 + 0.80\, c_{\mathrm{align}})$; otherwise retain the default short weight $1 - 0.55 = 0.45$. The root outputs blended coefficients $(1 - \eta_{\mathrm{eff}})\hat{\bm{\theta}}_{\mathrm{long}} + \eta_{\mathrm{eff}}\hat{\bm{\theta}}_{\mathrm{short}}$ and intercept $(1 - \eta_{\mathrm{eff}})\bar{y}_{\mathrm{long}} + \eta_{\mathrm{eff}}\bar{y}_{\mathrm{short}}$.
\end{enumerate}

\textbf{(2) Residual child ridge regression on available ancestor chains.} Non-root residual child experts standardize features via unweighted sample means and standard deviations. The engine separates two ancestor predictions: (i) the \textbf{in-sample refitted training baseline} $p_{\mathrm{anc},m}^{(\mathrm{fit})}$ (evaluating the nearest available ancestor chain fitted on all currently settled history back across historical training rows); and (ii) the \textbf{pre-decision frozen reference} $p_{\mathrm{anc}}^{\mathrm{raw}}(x)$ locked prior to execution for downstream sequential testing. Defining residuals $e_m := Y_m - p_{\mathrm{anc},m}^{(\mathrm{fit})}$ and penalty $\lambda_v := 1200 \times 0.35 \times g(b_v) = 420\, g(b_v)$, the residual branch disables parent-coefficient shrinkage (the parameter $3000$ belongs strictly to a non-residual fallback branch) and omits direct long-anchor blending. Intercept $a_v$ is estimated prior to slopes $\hat{\bm{\theta}}_v$, producing clipped raw ranking scores:
\begin{equation}\label{eq:leaf_ridge}
  a_v \;=\; \frac{\sum_m \omega_m e_m}{\sum_m \omega_m + \alpha_0 + 0.1\lambda_v}, \qquad
  \hat{\bm{\theta}}_v \;=\; \arg\min_{\bm{\theta}} \left\{ \sum_{m \in \mathcal{D}_v^{\mathrm{settle}}} \omega_m \big[e_m - a_v - \bm{\phi}(\mathbf{z}_m)^\top \bm{\theta}\big]^2 + \lambda_v \|\bm{\theta}\|_2^2 \right\},
\end{equation}
\begin{equation}\label{eq:leaf_pred}
  p_v^{\mathrm{raw}}(x) \;=\; \mathrm{clip}\!\Big(p_{\mathrm{anc}}^{\mathrm{raw}}(x) + a_v + \bm{\phi}(\mathbf{z})^\top \hat{\bm{\theta}}_v,\;\; 0.05,\;\; 0.95\Big).
\end{equation}
While a positive-slope affine transform preserves strict ordering, clipping to $[0.05, 0.95]$ can introduce boundary ties. Accordingly, ranking-gate channels (absolute AUROC and paired comparative rank) evaluate the pre-decision frozen raw scores $p_v^{\mathrm{raw}}$ directly, whereas active-tree squared-loss aggregation and reversible shadow blending use calibrated probabilities $p_v^{\mathrm{cal}}$ obtained via online empirical-Bayes slope shrinkage (prior strength $0.15$, slope clipped to $[0.05, 0.65]$).

\textbf{Pluggable proposers and offline cache protocol.} The architecture supports both deterministic symbolic tree search (\code{CART}, searching macro splits over the trailing 36 settled epochs) and a sanitized large language model proposer (\code{LLM}, selecting the best of three candidates via historical rank-Kelly pre-screening). Outbound diagnostic payloads strip explicit calendar dates, stock tickers, and index names under an outbound compliance filter. On JSON parsing failures or invalid DSL outputs, the frozen \code{LLM} proposer retries using symbolic error feedback for up to two total attempts before returning an empty set. Empirical runs execute against a fixed read-only sanitized response cache (requested model \code{deepseek-chat}, server-logged model \code{deepseek-flash}, temperature $0.2$, totaling 326 unique responses with zero live network calls; across the four \code{LLM} runs, proposer calls total 16, 20, 14, and 71, and risk-advisor calls total 45, 45, 45, and 55).

% ==================== Section 3 ====================
\needspace{6\baselineskip}
\section{Statistical Guarantees for Formal Admission and Shadow Participation}
\label{sec:theory}

Without assuming statistical independence across interleaved substreams, this section establishes five real-arithmetic statistical properties covering formal admission, reversible shadow participation, decay monitoring, and active-tree aggregation. Complete proofs appear in Appendix \ref{app:proofs}, and finite-precision arithmetic contracts are confined to Appendix \ref{app:numerics}.

\subsection{Three Shadow Phases and Virtual Supermartingale Domination}

To bridge daily evidence latching with five-day boundary commitment, Proposition \ref{prop:virtual} controls virtual supermartingale domination across the three internal phases of \code{SHADOW}: unlatched, admission-latched pending commit, and retirement-latched. For candidate slot $j$, channel $u \in \{a, c\}$, and substream $s \in \{0, \dots, d-1\}$, initial wealth is identically $W_{u,j,s,0} \equiv 1$; discounted pre-birth warmup statistics enter only the predictable betting fraction $\lambda_{u,j,s,t} \in [0, 0.90]$. Denote by $Z_{u,j,t}^{\mathrm{eff}}$ the \textbf{realized effective score} actually fed into channel $u$ after intersecting $V_t$, checking coverage, and handling degeneracies. Channel $u$ on slot $j$ is said to satisfy \textbf{Assumption A1} if on every predictable eligible step $\{E_{j,s,t} = 1\}$, $Z_{u,j,t}^{\mathrm{eff}} \ge -1$ almost surely and $\E[Z_{u,j,t}^{\mathrm{eff}} \mid \mathcal{I}_t] \le 0$.

\begin{proposition}[Three-Phase Virtual Supermartingale Domination under Delayed Settlement, Single-Stream Early Retirement, and Latched Commitment]\label{prop:virtual}
Let the stream-level virtual eligibility indicator be
\[
  E_{j,s,t} := \ind\{\text{slot } j \text{ is unlatched at } \mathcal{I}_t \text{ and stream } s \text{ is not retired}\} \in \mathcal{I}_t
\]
\noindent (setting $\lambda_{u,j,s,t}^{\mathrm{virt}} = 0$ after stream $s$ retires early, while still settling any pre-latch in-flight bet frozen on the opposite stream). If channel $u$ satisfies Assumption A1 on $\{E_{j,s,t} = 1\}$, then the recursive process $\widetilde{W}_{u,j,s,r} = \widetilde{W}_{u,j,s,r-1}\big(1 + \lambda_{u,j,s,t_{s,r}}^{\mathrm{virt}} Z_{u,j,t_{s,r}}^{\mathrm{eff}}\big)$ is a nonnegative $(\mathcal{F}_{s,r})$-supermartingale initialized at $1$, and for every deterministic time $t \ge 0$:
\begin{enumerate}[leftmargin=2em,itemsep=1.5pt]
  \item[\textbf{(1)}] \textbf{Unlatched ($j \in \mathcal{S}_t^{\mathrm{act}}$)}: Per-stream domination $\ind\{j \in \mathcal{S}_t^{\mathrm{act}}\} W_{u,j,s}(t) \le \widetilde{W}_{u,j,s}(t)$ holds for every $s$.
  \item[\textbf{(2)}] \textbf{Admission-latched pending 5-day commit ($j \in \mathcal{S}_t^{\mathrm{lat+}}$)}: Admission is prohibited if $\alpha_j = 0$ (so $j \notin \mathcal{S}_t^{\mathrm{lat+}}$). If $\alpha_j > 0$, the triggering substream $s^*$ has reached $d/\alpha_j$ on the required channel(s) and opens no further bets; for a true-null channel $u^*$, cross-stream virtual mean wealth satisfies $\bar{W}_{u^*,j}^{\mathrm{virt}}(t) := \frac{1}{d}\sum_{s=0}^{d-1}\widetilde{W}_{u^*,j,s}(t) \ge \frac{1}{\alpha_j}$, whence any per-stock shadow weight $w_{j,t,i} \in [0,1]$ obeys $w_{j,t,i} \le 1 \le \alpha_j \bar{W}_{u^*,j}^{\mathrm{virt}}(t)$.
  \item[\textbf{(3)}] \textbf{Retirement-latched or exited ($j \in \mathcal{S}_t^{\mathrm{lat-}}$ or $j \notin \mathcal{S}_t$)}: Shadow weight is strictly $w_{j,t,i} = 0$; cumulative formal promotions $R_t$ count each slot at most once upon initial five-day commitment, unaffected by later hibernation, wake-up, or retirement.
  \item[\textbf{(4)}] \textbf{Unlatched crossing implies virtual crossing}: Crossing $d/\alpha_j$ while unlatched prior to $t$ implies that the virtual process satisfies $\sup_{r: t_{s,r}+d \le t} \widetilde{W}_{u,j,s,r} \ge d/\alpha_j$.
\end{enumerate}
\end{proposition}

Once a slot enters $\mathcal{S}_t^{\mathrm{lat+}}$, settlement of an opposite-stream in-flight bet can reduce virtual wealth below frozen production wealth (illustrated by the $3/4 \to 3/8$ path in Appendix \ref{app:proof_prop1}); Part (2) bypasses per-stream domination during the pending-commit interval via the cross-stream mean-wealth lower bound $1/\alpha_j$.

\begin{remark}[Sufficient Condition for Assumption A1]\label{rem:a1_boundary}
By the tower property, $\E[Z^{\mathrm{eff}} \mid \mathcal{I}_t, V_t] \le 0$ implies Assumption A1. For both the tie-broken absolute AUROC channel and the comparative \code{dual\_rank} channel defined below, conditional permutation symmetry (exchangeability) of binary labels on $A_{j,t}$ given $(\mathcal{I}_t, V_t)$ is a sufficient condition for Assumption A1 (proof and asymmetric-score counterexamples in Appendix \ref{app:proof_fdr}).
\end{remark}

\subsection{Absolute and Comparative Channel Scoring and Online FDR Control}

The framework supports single-channel absolute admission (\code{CalAbs}) and same-stream joint admission (\code{CalIUT}, empirically instantiated as \code{BalancedIUT}). We formalize both ranking-channel scores in exact correspondence with the frozen implementation.

\textbf{Absolute AUROC channel (exact tie-broken averaging with high-tie linear fallback).} Let $A_{j,t} = M_{j,t} \cap V_t$, $n = |A_{j,t}|$, $n_1 = \sum_{i \in A_{j,t}} Y_{t,i}$, $n_0 = n - n_1$, and let $q = q_{j,t}^{\mathrm{raw}}$ be the frozen candidate score with predictable scale $c_t > 0$ (defined as $1.2$ times the sample standard deviation of up to the trailing 30 settled scores clipped to $[0.10, 1]$, defaulting to $0.35$ if fewer than 8 scores exist or if the standard deviation is non-finite or $\le 10^{-9}$). Writing the odd clipping map $g_c(z) := \mathrm{clip}(z/c, -1, 1)$, the real-valued absolute score branches by the $(\mathcal{I}_t, V_t)$-measurable tie structure of $q$:
\begin{enumerate}[leftmargin=2em,itemsep=1.5pt]
  \item \emph{Degenerate cases}: If $n < 2$, $n_1 \in \{0, n\}$, or all entries of $q$ are tied, set $Z_a^* = 0$ (effective update counts are tracked independently by coverage eligibility).
  \item \emph{Untied case}: Using strict ranks, compute raw skill $2\,\mathrm{AUC}(Y_t, q) - 1$ and set $Z_a^* = g_{c_t}\big(2\,\mathrm{AUC}(Y_t, q) - 1\big)$.
  \item \emph{Moderate-tie case}: Denoting tie-group sizes of $q$ on $A_{j,t}$ by $m_g$, whenever $0 < \sum_g \lfloor m_g^2 / 4 \rfloor \le 10{,}000$, let $\Pi(q)$ be the set of all strict rankings consistent with inter-group order that break within-group ties uniformly, and define
  \begin{equation}\label{eq:abs_tie_avg}
    Z_a^* \;=\; \frac{1}{|\Pi(q)|} \sum_{\pi \in \Pi(q)} g_{c_t}\!\big(2\,\mathrm{AUC}_\pi(Y_t) - 1\big).
  \end{equation}
  Equation \eqref{eq:abs_tie_avg} is evaluated deterministically via exact combinatorial convolution without Monte Carlo randomization. Nonlinear clipping and averaging do not generally commute: one \textbf{cannot} compute midrank AUROC first and then rescale-clip (Appendix \ref{app:proof_fdr} exhibits a three-stock analytical counterexample where midrank-then-clip yields conditional mean $+1/3$, whereas Eq.\ \eqref{eq:abs_tie_avg} has exact conditional mean $0$).
  \item \emph{High-tie-complexity fallback}: Whenever $\sum_g \lfloor m_g^2 / 4 \rfloor > 10{,}000$ and both label classes appear, fall back deterministically to the unscaled linear midrank skill score (using 0-based midranks $r_i(q)$):
  \begin{equation}\label{eq:abs_lin_fallback}
    Z_{\mathrm{lin}} \;=\; \frac{\sum_{i \in A_{j,t}} \big[2 r_i(q) - (n - 1)\big] Y_{t,i}}{n_1 n_0}.
  \end{equation}
  Branch selection depends solely on the $(\mathcal{I}_t, V_t)$-measurable group sizes $m_g$, never on realized positive count $n_1$.
\end{enumerate}
Appendix \ref{app:proof_fdr} proves that under conditional label exchangeability, all four real-valued branches have conditional mean $0$; paired with conservative downward rational rounding preserving the $-1$ floor, $\E[Z_{a,j,t}^{\mathrm{eff}} \mid \mathcal{I}_t] \le 0$ holds uniformly.

\textbf{Comparative channel (\code{dual\_rank}).} Lemma \ref{lem:cmp_rank} defines a linear paired rank-comparison score whose denominator is independent of the realized class product $n_1 n_0$ and therefore measurable given $(\mathcal{I}_t, V_t)$:

\begin{lemma}[Lower Bound and Conditional Zero Mean of Paired \code{dual\_rank}]\label{lem:cmp_rank}
On effective coverage $A_{j,t} = M_{j,t} \cap V_t$ ($n = |A_{j,t}|$), let $r_i(p) \in [0, n-1]$ denote 0-based midranks, define centered ranks $a_i(p) := 2 r_i(p) - (n - 1)$ and candidate-minus-parent rank differences $\delta_i := a_i(q_t^{\mathrm{raw}}) - a_i(p_t^{\mathrm{raw}})$, which satisfy $\sum_{i \in A_{j,t}} \delta_i = 0$. Set $Z_c = 0$ if $n < 2$, $\max_i |q_{t,i}^{\mathrm{raw}} - p_{t,i}^{\mathrm{raw}}| \le 10^{-12}$, or $\bm{\delta} = \mathbf{0}$; otherwise define
\begin{equation}\label{eq:dual_rank}
  \Delta R \;=\; \frac{2\sum_{i \in A_{j,t}} Y_{t,i} \delta_i}{n(n-1)}, \qquad
  B_- \;=\; \frac{\sum_{i \in A_{j,t}} |\delta_i|}{n(n-1)}, \qquad
  D \;=\; \max\!\big\{10^{-4},\; B_-\big\}, \qquad
  Z_c \;=\; \frac{\Delta R}{D}.
\end{equation}
Then $Z_c \ge -1$ for all $Y_t \in [0, 1]^n$; moreover, because $D$ is $(\mathcal{I}_t, V_t)$-measurable, conditional label exchangeability given $(\mathcal{I}_t, V_t)$ yields $\E[\Delta R \mid \mathcal{I}_t, V_t] = 0$, and upward denominator rounding with downward ratio rounding (Appendix \ref{app:numerics}) guarantees $\E[Z_{c,j,t}^{\mathrm{eff}} \mid \mathcal{I}_t] \le 0$.
\end{lemma}

Throughout, the comparative null $\mathcal{H}_0^c$ is defined by Assumption A1 on the realized comparative score $Z_c$ (its analytical distinction from unrescaled mean AUC difference is illustrated in Appendix \ref{app:proof_fdr}).

Theorems \ref{thm:calabs} and \ref{thm:caliut} now establish online formal-promotion FDR and SupFDR bounds under \code{CalAbs} and \code{CalIUT}. Let $b_j$ denote the decision clock at which slot $j$ is born, and define an increasing birth filtration $(\mathcal{B}_b)_{b \ge 0}$ containing the proposed rule, spending weight $\gamma_j$, prior committed count $R_{b_j}^-$, true-null indicator $H_j$, and persistent null channel $u^*(j)$ under joint mode, excluding subsequent outcomes. With \code{min\_shadow\_active\_epochs} $= 3$, the minimum daily effective update count per substream is $\max(1, \lfloor (5 \times 3 + 1)/2 \rfloor) = 8$, evaluated against the stream's stored post-update count; admission latches only when $\alpha_j > 0$, required channel(s) are active on the current step, each required channel reaches at least 8 effective steps on that stream, and within-stream wealth reaches $d/\alpha_j$ (\code{CalIUT} requires both channels to cross simultaneously on the same stream and step, disallowing cross-stream splicing).

\begin{theorem}[Online Formal-Promotion FDR Control under Absolute Admission \code{CalAbs}]\label{thm:calabs}
Under absolute admission (\code{CalAbs}, comparative channel disabled), slot $j$ latches at the daily same-stream criterion (requiring channel $a$ active, stream count $\ge 8$, and $W_{a,j,s}(t) \ge d/\alpha_j$) and commits at the next five-day boundary. Let $\mathcal{H}_0^a$ be the $\mathcal{B}_{b_j}$-measurable set of true-null slots persistently satisfying Assumption A1 on channel $a$ throughout probation, $D_j(t) \in \{0,1\}$ indicate whether slot $j$ has formally committed by time $t$, and $\mathrm{FDP}_t(\mathcal{H}_0^a) := \sum_{j \in \mathcal{H}_0^a} D_j(t) / \max(1, R_t)$. Without assuming cross-stream independence, for any pre-specified horizon $T \ge 0$ and time-uniformly:
\begin{equation}\label{eq:fdr_calabs}
  \mathrm{FDR}_T^{\mathrm{CalAbs}}(\mathcal{H}_0^a) \;=\; \E\big[\mathrm{FDP}_T(\mathcal{H}_0^a)\big]
  \;\le\; \sup_{t \ge 0}\E\big[\mathrm{FDP}_t(\mathcal{H}_0^a)\big]
  \;\le\; \E\!\left[\sup_{t \ge 0}\mathrm{FDP}_t(\mathcal{H}_0^a)\right] \;\le\; \alpha.
\end{equation}
\end{theorem}

\begin{theorem}[Online Union-Null FDR and SupFDR Control under Same-Stream Joint Admission \code{CalIUT}]\label{thm:caliut}
Under same-stream joint admission (\code{CalIUT}), slot $j$ latches only when both channels $a$ and $c$ are active on the same substream $s$ and step, each has within-stream effective count $\ge 8$, and simultaneously $W_{a,j,s}(t) \ge d/\alpha_j$ and $W_{c,j,s}(t) \ge d/\alpha_j$, committing at the next five-day boundary. Let the union-null set $\mathcal{H}_0^\cup := \mathcal{H}_0^a \cup \mathcal{H}_0^c$ consist of slots $j$ admitting a $\mathcal{B}_{b_j}$-measurable fixed channel $u^*(j) \in \{a, c\}$ persistently satisfying Assumption A1 throughout probation. Without assuming cross-stream independence,
\begin{equation}\label{eq:fdr_caliut}
  \mathrm{FDR}_T^{\mathrm{CalIUT}}(\mathcal{H}_0^\cup) \;=\; \E\big[\mathrm{FDP}_T(\mathcal{H}_0^\cup)\big]
  \;\le\; \sup_{t \ge 0}\E\big[\mathrm{FDP}_t(\mathcal{H}_0^\cup)\big]
  \;\le\; \E\!\left[\sup_{t \ge 0}\mathrm{FDP}_t(\mathcal{H}_0^\cup)\right] \;\le\; \alpha.
\end{equation}
\end{theorem}

\subsection{Fixed-Time Expected True-Null Weight-Ratio Bound for Reversible Shadow Participation}

Prior to formal commitment, Theorem \ref{thm:shadow} bounds the expected predictive weight ratio attributable to true-null probationary slots at any pre-specified time and stock. For probationary slots $j \in \mathcal{S}_t$ (unlatched or admission-latched pending commit; zero for retirement-latched slots), define progressive caps $c_{j,t} := \min\big\{1,\, \alpha_j \max(0, \bar{W}_j(t) - 1)\big\}$ from settled cross-stream mean wealth ($\bar{W}_{a,j}(t)$ under \code{CalAbs}; $\min\{\bar{W}_{a,j}(t), \bar{W}_{c,j}(t)\}$ under dual-channel \code{CalIUT}). For each stock $i$ covered by active shadow slots $\mathcal{S}_t(i)$, per-stock convex normalization $w_{j,t,i} := c_{j,t}\ind\{i \in M_{j,t}\} / \max\big(1, \sum_{l \in \mathcal{S}_t(i)} c_{l,t}\big)$ ensures total shadow weight per stock never exceeds $1$, forming the blended forecast
\begin{equation}\label{eq:shadow_blend}
  p_{\mathrm{agg},t,i} \;=\; \left(1 - \sum_{j \in \mathcal{S}_t(i)} w_{j,t,i}\right) p_{\mathrm{active},t,i} + \sum_{j \in \mathcal{S}_t(i)} w_{j,t,i}\, q_{j,t,i}^{\mathrm{cal}}.
\end{equation}

\begin{theorem}[Fixed-Time Expected True-Null Weight-Ratio Bound for Reversible Shadow Participation]\label{thm:shadow}
Under Eqs.\ \eqref{eq:elond_budget} and \eqref{eq:shadow_blend}, Proposition \ref{prop:virtual}, and the birth filtration chain of Theorems \ref{thm:calabs}--\ref{thm:caliut}, for any \textbf{pre-specified fixed time $t \ge 0$} and any asset $i$:
\begin{enumerate}[leftmargin=2em,itemsep=1.5pt]
  \item[\textbf{(a)}] \textbf{Absolute true-null control (both \code{CalAbs} and \code{CalIUT})}: With $\mathcal{N}_0 = \mathcal{H}_0^a$,
  \begin{equation}\label{eq:shadow_bound}
    \E\!\left[\frac{\sum_{j \in \mathcal{N}_0 \cap \mathcal{S}_t} w_{j,t,i}}{1 + R_t}\right] \;\le\; \alpha.
  \end{equation}
  \item[\textbf{(b)}] \textbf{Union true-null control (dual-channel \code{CalIUT})}: When caps are formed using $\min\{\bar{W}_{a,j}(t), \bar{W}_{c,j}(t)\}$ satisfying $c_{j,t} \le \alpha_j \bar{W}_{u^*,j}(t)$, Eq.\ \eqref{eq:shadow_bound} holds equally for $\mathcal{N}_0 = \mathcal{H}_0^a \cup \mathcal{H}_0^c$.
\end{enumerate}
\end{theorem}

\subsection{Single-Detector Mean Waiting Lower Bound and Active-Tree Trajectory Regret}

Complementing admission and shadow guarantees, Theorem \ref{thm:arl} lower-bounds the mean effective time-to-first-alarm of a single decay/wake-up detector under the no-decay null, while Theorem \ref{thm:regret} bounds the cumulative squared-loss regret of formal active-tree predictions $p_{\mathrm{active}}$.

\begin{theorem}[Multi-Stream Mean Effective Waiting Lower Bound for a Single Detector]\label{thm:arl}
Consider a single active or hibernated node monitored across modulo-$d$ interleaved substreams by Shiryaev--Roberts (SR) and Page-CUSUM e-detectors \cite{shin2024}. At substream $s$ step $r$, let $A_{s,r} \in \{0, 1\}$ be the $\mathcal{I}_{t_{s,r}}$-measurable update eligibility indicator (statistics and cumulative effective counts $N_{s,r} := \sum_{u=0}^r A_{s,u}$ freeze when $A_{s,r}=0$). Recursions are evolved separately for each grid point $\lambda_g \in \Lambda \subset (0,1)$ prior to equal-weight averaging (Appendix \ref{app:proof_arl}), and initial values cannot trigger alarms. Given target $B_{\mathrm{ARL}} > 0$, set $h(1, B_{\mathrm{ARL}}) = B_{\mathrm{ARL}}$ and, for $d \ge 2$, $h(d, B_{\mathrm{ARL}}) = \max\{0, d(2 B_{\mathrm{ARL}} - 1)\}$. If realized detector scores satisfy $L_{s,r} \ge -1$ a.s.\ and $\E[L_{s,r} \mid \mathcal{I}_{t_{s,r}}] \le 0$ on $\{A_{s,r}=1\}$, then denoting single-stream calendar alarm step $T_{s,\mathrm{cal}}^{\mathrm{SR}}$, single-stream effective alarm step $T_{s,\mathrm{eff}}^{\mathrm{SR}}$, cross-stream minimum effective alarm step $T_{\mathrm{min,eff}}^{\mathrm{SR}} := \min_{0 \le s < d} T_{s,\mathrm{eff}}^{\mathrm{SR}}$, and total system effective updates through the first calendar alarm inclusive $N_{\mathrm{tot,eff}}^{\mathrm{SR}}$ (taking $+\infty$ on no alarm), we have without cross-stream independence:
\begin{equation}\label{eq:arl_bound}
  \E\big[N_{\mathrm{tot,eff}}^{\mathrm{CUSUM}}\big] \;\ge\; \E\big[N_{\mathrm{tot,eff}}^{\mathrm{SR}}\big] \;\ge\; \E\big[T_{\mathrm{min,eff}}^{\mathrm{SR}}\big] \;\ge\; B_{\mathrm{ARL}}.
\end{equation}
\end{theorem}

On the formal active tree, all \code{ACTIVE} nodes are aggregated via a multi-stream sleeping-expert Fixed-Share aggregator producing
\[
  p_{\mathrm{active},k}(x_i) \;=\; \frac{\sum_{v \in A_k(i)} w_{k,v} p_{k,v}^{\mathrm{cal}}(x_i)}{\sum_{v \in A_k(i)} w_{k,v}},
\]
with sleeping active nodes not covering stock $i$ imputed as $\tilde{p}_{k,v}(x_i) := p_{\mathrm{active},k}(x_i)$. A comparator sequence $(i_0, \dots, i_{T-1})$ is a \textbf{legal comparator trajectory} if at every step $k$, expert $i_k$ belongs to the available active pool with positive pre-forecast weight $w_{k,i_k} > 0$ and positive post-Bayes weight $\tilde{w}_{k,i_k} > 0$, forecasts, coverage masks, and updates match logged execution one-to-one, and all topological and borrowing events occur strictly between steps.

\begin{lemma}[Bounded Sleeping Completion and Batch $1/2$-Exp-Concave Mixability]\label{lem:mixability}
Suppose active expert predictions and labels lie in $[0, 1]$ and every row has positive active covering weight $W_i > 0$. For any $0 < \mu \le 1/2$ and active expert $v$, the sleeping-completed batch squared loss $\tilde{\ell}_{k,v}$ and Bayesian posterior weight $\tilde{w}_{k,v} \propto w_{k,v} e^{-\mu \tilde{\ell}_{k,v}}$ satisfy $\ell_k(p_{\mathrm{active},k}) - \tilde{\ell}_{k,v} \le \frac{1}{\mu}\ln(\tilde{w}_{k,v}/w_{k,v})$.
\end{lemma}

\begin{theorem}[Trajectory Squared-Loss Regret Bound for Active-Tree Aggregation]\label{thm:regret}
On a dynamic tree trajectory featuring ancestor weight borrowing (effective proportion $\eta \in (0,1)$), survivor renormalization upon hibernation removal, and uniform weak-ancestor insertion, let $\mathcal{S}_+ = \{s : T_s \ge 1\}$ denote nonempty settled five-day substreams. For any legal comparator trajectory $(i_0, \dots, i_{T-1})$, let $w_{0,s} > 0$ be the first comparator's pre-forecast weight on stream $s$, $S_s^{\mathrm{eff}}$ the count of effective lineage switches traced backward along weight ancestry, $K_{\max}$ maximum active pool size, $\beta \in (0,1)$ the Fixed-Share mixing rate, $D_s^{\mathrm{don}}$ total conservative donor events (including initial synchronization), $E_s \le D_s^{\mathrm{don}}$ backward-traced recipient entry edges, and $c_{s,m}$ uniform insertions raising pool size to $m \ge 2$ with $U_s := \sum_{m \ge 2} c_{s,m}\ln\frac{m}{m-1}$. Under $0 < \mu \le 1/2$ and row-wise positive coverage, active-tree formal predictions $p_{\mathrm{active}}$ obey
\begin{equation}\label{eq:regret_bound}
  \sum_{k=0}^{T-1}\big[\ell_k(p_{\mathrm{active},k}) - \tilde{\ell}_{k,i_k}\big]
  \;\le\; \mathrm{TeleFinal} \;\le\; \mathrm{TelePre} \;\le\; \mathrm{CountBound},
\end{equation}
where the real-valued closed-form combinatorial bound (derived via step-wise weight preservation in Appendix \ref{app:proof_thm3}) is
\begin{equation}\label{eq:countbound_closed}
\begin{aligned}
  \mu\,\mathrm{CountBound} \;=\; \sum_{s \in \mathcal{S}_+} \Big[
    &\ln\frac{1}{w_{0,s}}
    + (T_s - 1 - S_s^{\mathrm{eff}})\ln\frac{1}{1-\beta}
    + S_s^{\mathrm{eff}}\ln\frac{K_{\max}}{\beta} \\
    &+ E_s\ln\frac{1}{\eta}
    + (D_s^{\mathrm{don}} - E_s)\ln\frac{1}{1-\eta}
    + U_s
  \Big].
\end{aligned}
\end{equation}
\end{theorem}

% ==================== Section 4 ====================
\needspace{6\baselineskip}
\section{Structural Evolution and Predictive Performance in Historical Replay}
\label{sec:experiments}

\subsection{Evaluation Windows, Missing-Label Rules, Performance Metrics, and Placebo Diagnostics}
\label{sec:exp_setup}

\textbf{Data panels and unified time windows.} Empirical evaluation draws on historical daily equity panels for Chinese A-share CSI 300 and CSI 500 constituents from 2016 through December 3, 2026 settlement (final execution day December 2, 2026). Years 2016--2017 serve as warmup (84 five-day epochs); 2018 through December 3, 2026 settlement constitutes the evaluation period, comprising 432 five-day evaluation epochs (516 epochs total including warmup; 514 settled five-day epochs for trajectory certification) and 2,163 daily net returns. These 2,163 daily returns consist of 729 development days in 2018--2020 (used for Section \ref{sec:option_risk} tail-tier selection), 1,211 evaluation days in 2021--2025, 221 days in the 2026 revealed window, and 2 cross-window boundary returns (2021--2025 and 2026 are non-overlapping historical windows).

\textbf{Dual-clock missing-label handling and five-day RankIC.} On the daily admission clock, the cross-sectional return median is calculated strictly over prior-close eligible stocks with valid opening prices at both endpoints, excluding invalid-endpoint stocks from daily scoring. On the five-day clock, missing endpoint returns are imputed to zero; binary labels for training and classification are generated relative to that cross-sectional median, so zero-imputed rows are coded as positive when the median is negative. Five-day RankIC computes the Spearman midrank correlation between continuous five-day returns (including zero-imputed rows) and the epoch's blended forecast $p_{\mathrm{agg}}$, averaged across the 432 evaluation epochs. Table \ref{tab:missing_labels} reports missing-observation counts against exact sample denominators across both clocks.

\begin{table}[!htbp]
\centering
\caption{Missing-Label Handling and Affected Sample Scope Across the Daily Admission Clock and 5-Day Training/Evaluation Clock (2018--2026 Evaluation Window)}
\label{tab:missing_labels}
\renewcommand{\arraystretch}{1.16}
\setlength{\tabcolsep}{6pt}
\footnotesize
\begin{tabularx}{\textwidth}{@{}X r r@{}}
\toprule
\textbf{Missing-Label Audit Item (Actual Sample Denominators)} & \textbf{CSI 300} & \textbf{CSI 500} \\
\midrule
Trading days with $\ge$1 invalid daily open-to-open stock label & 277 / 2,163 (12.8\%) & 501 / 2,163 (23.2\%) \\
\rowcolor{RowTint}Stock-epoch observations with missing 5-day endpoint imputed to 0 & 165 / 126,994 (0.13\%) & 315 / 213,428 (0.15\%) \\
Zero-imputed observations coded as positive (when cross-sectional median < 0) & 106 / 165 (64.2\%) & 186 / 315 (59.0\%) \\
\rowcolor{RowTint}5-day evaluation epochs containing $\ge$1 zero-imputed observation & 120 / 432 (27.8\%) & 170 / 432 (39.4\%) \\
\bottomrule
\end{tabularx}
\tblnote{Note: On the daily admission clock, the cross-sectional return median is computed strictly over prior-close eligible stocks with valid opening prices at both endpoints; stocks with invalid endpoints are excluded from that day's scoring. On the 5-day clock, missing endpoint returns are imputed to zero; binary labels for training and classification evaluation are formed relative to that cross-sectional median, so zero-imputed rows are coded as positive when the median is negative. Five-day RankIC computes the Spearman midrank correlation between continuous 5-day returns (including zero-imputed rows) and the epoch's blended forecast $p_{\mathrm{agg}}$, averaged across the 432 evaluation epochs.}
\end{table}

\textbf{Performance metric definitions and transaction fee schedules.} Throughout the main text and appendices, core return and drawdown metrics are defined in decimal units (converted to percentages strictly for display):
\begin{equation}\label{eq:perf_metrics}
  \mathrm{AnnRet} \;=\; \exp\!\left\{\frac{252}{T}\sum_{t=1}^{T}\ln\!\big[1 + \max(r_t, -0.999999)\big]\right\} - 1, \qquad
  \mathrm{Calmar} \;=\; \frac{\mathrm{AnnRet}}{\mathrm{MDD} + 10^{-8}}.
\end{equation}
Geometric annualized net returns are computed directly from the 64 sealed double-precision daily-return ledgers; Net Sharpe equals mean daily net return divided by sample standard deviation multiplied by $\sqrt{252}$ (without deducting a risk-free rate); each sub-window maximum drawdown (MDD) resets NAV to $1.0$ at window start; and the Equal-Weight Benchmark has no forecast ranking, displaying its placeholder $0$ as ``N/A''. The baseline slippage-inclusive fee schedule charges $2.5\text{ bps}$ commission, $0.1\text{ bps}$ transfer fee, $5.0\text{ bps}$ one-way slippage, and stamp duty ($10.0/5.0\text{ bps}$ before/after the August 28, 2023 reduction, i.e., $7.6\text{ bps}$ buy / $12.6\text{ bps}$ sell currently). Appendix D additionally documents a 2026 low-fee schedule ($1.5\text{ bps}$ buy / $11.5\text{ bps}$ sell) and cross-version leaf-memory background records.

\textbf{Single-path circular-permutation and look-ahead probe diagnostics.} At the simulated broker layer, the three-stage prior-close frozen clock yields $0.0$ pre-open order-intent discrepancy across four probes (ordinary $+100$ open-price perturbation, 2-for-1 stock split, cash dividend ex-date, and external share-swap merger $10 \to 30$ shares), with ledger NAV reconstruction error $\le 6.71\times 10^{-14}$ across all 64 ledgers. Table \ref{tab:placebo} summarizes 64-seed paired circular-permutation diagnostics over the trailing 450 execution days (29 already-settled warmup days, $\alpha = 0.15$), testing two-stream null controls at threshold $2/\alpha$ against an intentional look-ahead positive control (PEEK) at single-process threshold $1/\alpha$.

\begin{table}[!htbp]
\centering
\caption{64-Seed Paired Circular-Permutation Single-Path Diagnostics on the Trailing 450 Execution Days ($\alpha=0.15$)}
\label{tab:placebo}
\renewcommand{\arraystretch}{1.15}
\setlength{\tabcolsep}{3.6pt}
\footnotesize
\begin{tabularx}{\textwidth}{@{}l X r r r r l@{}}
\toprule
\textbf{Pool} & \textbf{Single-Path Gate \& Subsampling Setup (2025-01-22 to 2026-12-02)} & \textbf{Cross.} & \textbf{Rate} & \textbf{95\% UCB} & \textbf{Term.\ $\log W$} & \textbf{Control} \\
\midrule
 & Daily score subsampled every 5d: 5-pt cold mixture & 0/64 & 0.00\% & 4.57\% & +0.1682 & Null control \\
\rowcolor{RowTint} & Daily score subsampled every 5d: warm plug-in bet & 0/64 & 0.00\% & 4.57\% & +0.1138 & Null control \\
 & Daily MTM ($d=2$): absolute channel warm plug-in & 1/64 & 1.56\% & 7.20\% & $-$0.1325 & Null control \\
\rowcolor{RowTint} & Daily MTM ($d=2$): paired dual-rank warm plug-in & 2/64 & 3.12\% & 9.51\% & $-$0.0755 & Null control \\
\rowcolor{RowHi} & Daily MTM ($d=2$): same-stream joint gate (CalIUT) & 0/64 & 0.00\% & 4.57\% & $-$0.4220 & Null control \\
\rowcolor{RowTint}\multirow{-6}{*}{CSI 300} & Intentional look-ahead control (PEEK, threshold $1/\alpha$) & 64/64 & 100.00\% & 100.00\% & +20.7728 & \textbf{Positive peek} \\
\midrule
 & Daily score subsampled every 5d: 5-pt cold mixture & 0/64 & 0.00\% & 4.57\% & +0.1211 & Null control \\
\rowcolor{RowTint} & Daily score subsampled every 5d: warm plug-in bet & 0/64 & 0.00\% & 4.57\% & +0.0943 & Null control \\
 & Daily MTM ($d=2$): absolute channel warm plug-in & 0/64 & 0.00\% & 4.57\% & $-$0.1116 & Null control \\
\rowcolor{RowTint} & Daily MTM ($d=2$): paired dual-rank warm plug-in & 2/64 & 3.12\% & 9.51\% & +0.0856 & Null control \\
\rowcolor{RowHi} & Daily MTM ($d=2$): same-stream joint gate (CalIUT) & 0/64 & 0.00\% & 4.57\% & $-$0.3084 & Null control \\
\rowcolor{RowTint}\multirow{-6}{*}{CSI 500} & Intentional look-ahead control (PEEK, threshold $1/\alpha$) & 64/64 & 100.00\% & 100.00\% & +16.3559 & \textbf{Positive peek} \\
\bottomrule
\end{tabularx}
\tblnote{Note: The evaluation window spans the trailing 450 execution days preceded by 29 already-settled warmup days; every arm scores daily open-to-open labels (the first two arms subsample the daily score every fifth day). The daily comparative channel pairs BalancedIUT-LLM against the short-budget baseline reference forecast. Two-stream null controls test threshold $2/\alpha$; the intentional look-ahead positive control (PEEK) bets after observing a positive current standardized score at single-process threshold $1/\alpha$, triggering $64/64$ crossings; the same-stream joint gate yields $0/64$ crossings (one-sided 95\% Clopper--Pearson upper bound $4.57\%$).}
\end{table}

\subsection{Four-Layer Core Results: Promotions, Formal/Shadow Participation, Ranking Quality, and Net Returns}
\label{sec:exp_evolution}

\begin{figure}[!htbp]
\centering
\includegraphics[width=\textwidth]{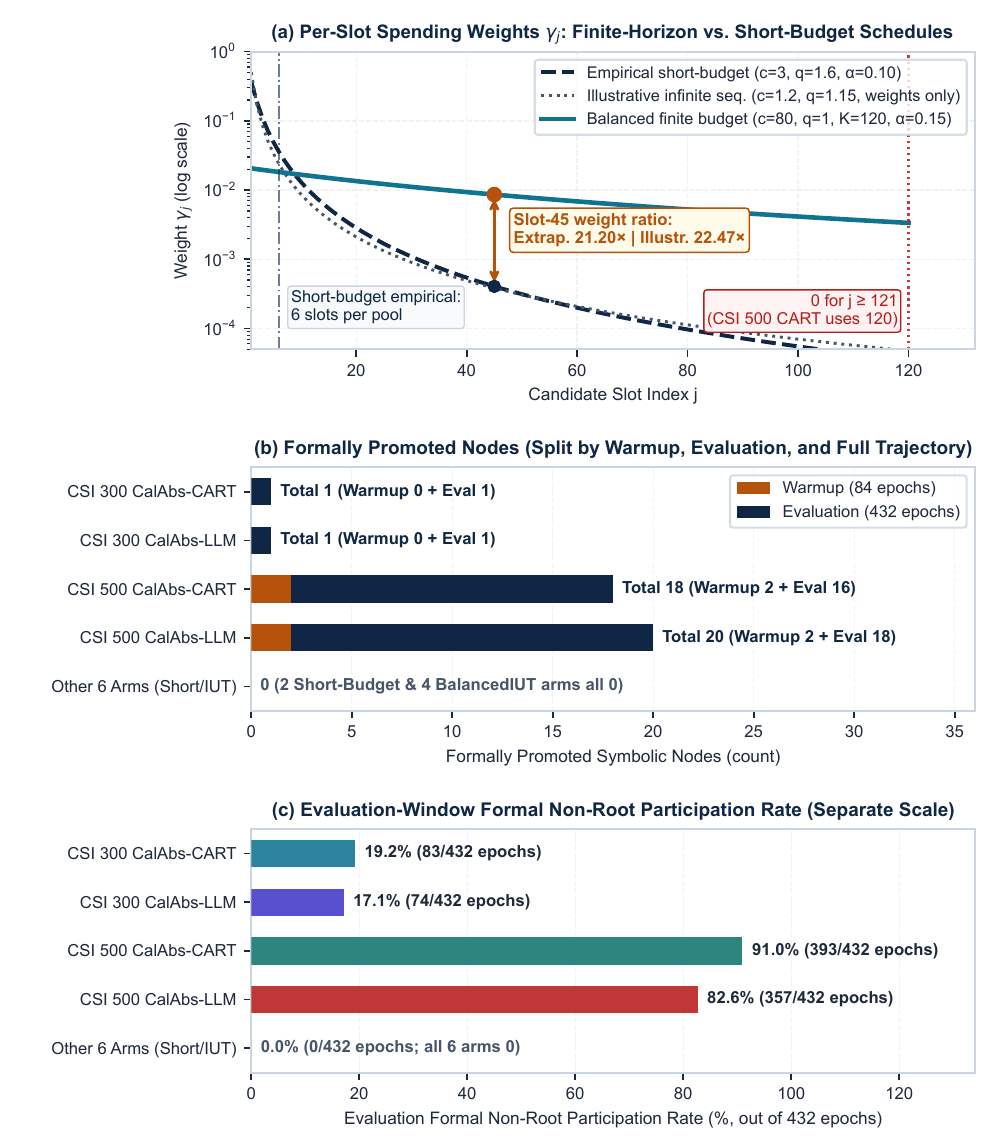}
\caption{Per-slot budget spending weights, formal node promotions, and evaluation-window formal non-root participation across ten forecasting engines. (a) Finite-horizon spending schedule (positive for slots 1--120, 0 from slot 121 onward) benchmarked against the empirical short-budget baseline ($c=3, q=1.6$, formula-extrapolated slot-45 ratio $21.20\times$, empirically spawning 6 slots per pool) and an illustrative infinite sequence ($c=1.2, q=1.15$, ratio $22.47\times$); (b) formal promotions split into warmup (84 epochs), evaluation (432 epochs), and full-trajectory totals (the remaining 6 paths---2 short-budget and 4 \code{BalancedIUT}---all record 0); (c) evaluation-window formal non-root participation rate (denominator 432 epochs) on an independent axis.}
\label{fig:budget_evolution}
\end{figure}

Table \ref{tab:main_four_layer} consolidates the four low-turnover absolute-admission (\code{CalAbs}) paths without option risk control under the baseline slippage-inclusive fee schedule, aligning promotion counts, 432-epoch formal non-root participation, five-day RankIC, geometric annualized net return, and Net Sharpe (with full-sample MDD in parentheses). Figure \ref{fig:budget_evolution} displays finite-horizon spending weights, split promotion counts, and evaluation-window formal participation on separate scales, while Table \ref{tab:engines} separates 432-epoch formal non-root participation from 516-epoch reversible shadow participation across all ten forecasting engines.

\begin{table}[!htbp]
\centering
\caption{Four-Layer Core Synthesis for Low-Turnover \code{CalAbs} Paths Without Option Risk Control: Promotions, Formal Participation, Ranking Quality, and Net Trading Performance}
\label{tab:main_four_layer}
\renewcommand{\arraystretch}{1.18}
\setlength{\tabcolsep}{4.5pt}
\footnotesize
\begin{tabularx}{\textwidth}{@{}l l c r r r r X@{}}
\toprule
\textbf{Pool} & \textbf{Proposer} & \textbf{Warm + Eval} & \textbf{Total} & \textbf{Formal Part.\ (432)} & \textbf{5d RankIC} & \textbf{Ann.\ Ret.} & \textbf{Net SR (MDD)} \\
\midrule
CSI 300 & CART & 0 + 1 & \textbf{1} & 83/432 (19.2\%) & 0.03855 & +10.32\% & +0.6425 (29.13\%) \\
\rowcolor{RowTint}CSI 300 & LLM & 0 + 1 & \textbf{1} & 74/432 (17.1\%) & 0.03949 & +9.97\% & +0.6311 (29.80\%) \\
\midrule
\rowcolor{RowHi}CSI 500 & CART & 2 + 16 & \textbf{18} & 393/432 (91.0\%) & 0.05869 & +2.09\% & +0.2042 (38.90\%) \\
\rowcolor{RowHi}CSI 500 & LLM & 2 + 18 & \textbf{20} & 357/432 (82.6\%) & 0.05961 & +1.87\% & +0.1922 (40.51\%) \\
\bottomrule
\end{tabularx}
\tblnote{Note: Reports the four low-turnover absolute-admission (\code{CalAbs}) paths without option-based tail exits under the baseline slippage-inclusive fee schedule (all four same-stream joint-admission \code{BalancedIUT} paths across both pools yield 0 formal promotions). Promotion counts are split into the 2016--2017 warmup (84 epochs) and 2018--2026 evaluation window (432 epochs); remaining metrics cover the 2018 to December 3, 2026 settlement evaluation span (432 five-day epochs; 2,163 daily net returns). Five-day RankIC is the cross-epoch mean Spearman midrank correlation between 5-day continuous returns (including zero-imputed rows) and $p_{\mathrm{agg}}$; annualized net return and Net Sharpe follow Section \ref{sec:exp_setup}.}
\end{table}

Synthesizing Table \ref{tab:main_four_layer}, Figure \ref{fig:budget_evolution}, and Table \ref{tab:engines} yields four core empirical findings:
\begin{enumerate}[leftmargin=2em,itemsep=2pt]
  \item \textbf{Directional divergence across the four layers on CSI 500}: Under CSI 500 \code{CalAbs}, listing \code{CART} first and \code{LLM} second, both promote 2 warmup nodes and promote 16 vs.\ 18 evaluation nodes (18 vs.\ 20 total; \code{LLM} $+2$); evaluation formal non-root participation spans $393/432$ vs.\ $357/432$ epochs (\code{LLM} $-36$ epochs, or $-8.33$ pp); five-day RankIC stands at $0.05869$ vs.\ $0.05961$ (\code{LLM} $+0.00092$); full-sample geometric annualized net return equals $+2.09\%$ vs.\ $+1.87\%$ (subtracting unrounded $1.8668\%$ minus $2.0946\%$, \code{LLM} $-0.23$ pp); and full-sample Net Sharpe stands at $+0.2042$ vs.\ $+0.1922$ (\code{LLM} $-0.0120$). On CSI 300, both promote 1 evaluation node, with formal non-root participation in $83/432$ vs.\ $74/432$ epochs, five-day RankIC of $0.03855$ vs.\ $0.03949$, annualized net return of $+10.32\%$ vs.\ $+9.97\%$ (unrounded $-0.35$ pp), and Net Sharpe of $+0.6425$ vs.\ $+0.6311$ ($-0.0114$).
  \item \textbf{Separation of formal non-root participation (432 epochs) from reversible shadow participation (516 epochs)}: Formal non-root participation is defined as at least one active non-root node having pool weight times coverage fraction exceeding $10^{-4}$. On CSI 500, \code{CART} and \code{LLM} spawn 120 and 107 candidate slots, exhibiting positive shadow weights in $455/516$ and $456/516$ full-trajectory epochs (summing all shadow weights per stock, averaging cross-sectionally, and averaging across active epochs yields $14.974\%$ and $17.292\%$, both with single-epoch peak $100\%$).
  \item \textbf{Complemented macro-routing interpretation of representative promoted nodes}: Appendix Table \ref{tab:app_promoted_nodes} traces parent lineage, raw predicate, branch side, and effective macro coverage (\code{false} branches take the logical complement of the entire predicate via De Morgan's law, while leaf re-metric edits inherit parent coverage). At display precision, CSI 500 \code{CART} node \code{N4} (\code{false} branch) covers cross-sectional dispersion $\le 0.071$, and \code{LLM} node \code{N2} (\code{false} branch) covers 60-day drawdown $> -0.067$.
  \item \textbf{Zero formal promotions with positive shadow participation under joint gating}: Across both pools and both proposers, all four \code{BalancedIUT} paths record zero formal promotions while still contributing bounded positive shadow weights during probation (Table \ref{tab:engines}).
\end{enumerate}

\begin{table}[!htbp]
\centering
\caption{Candidate Slots, Formal Non-Root Participation (432 Epochs), and Reversible Shadow Participation (516 Epochs) Across All Ten Forecasting Engines}
\label{tab:engines}
\renewcommand{\arraystretch}{1.15}
\setlength{\tabcolsep}{2.4pt}
\footnotesize
\begin{tabularx}{\textwidth}{@{}l X c r c c c c c@{}}
\toprule
\textbf{Pool} & \textbf{Engine Configuration} & \textbf{Calls(C/L)} & \textbf{Slots} & \textbf{Prom.(S/R)} & \textbf{Formal (432)} & \textbf{Shadow (516)} & \textbf{Mean Wt (Peak)} & \textbf{Cert.\ Tol.} \\
\midrule
 & Short-Budget Baseline (CART) & 3/0 & 6 & 0 (0/0) & 0/432 (0.0\%) & 12/516 & 0.07\% (0.1\%) & $2.22\times 10^{-16}$ \\
\rowcolor{RowTint} & BalancedIUT-CART & 16/0 & 32 & 0 (0/0) & 0/432 (0.0\%) & 64/516 & 0.13\% (0.9\%) & $2.22\times 10^{-16}$ \\
 & BalancedIUT-LLM & 0/16 & 30 & 0 (0/0) & 0/432 (0.0\%) & 117/516 & 0.20\% (1.3\%) & $2.22\times 10^{-16}$ \\
\rowcolor{RowHi} & CalAbs-CART & 16/0 & 32 & \textbf{1} (1/0) & 83/432 (19.2\%) & 231/516 & 3.55\% (80.2\%) & $4.44\times 10^{-16}$ \\
\rowcolor{RowHi}\multirow{-5}{*}{CSI 300} & CalAbs-LLM & 0/20 & 37 & \textbf{1} (1/0) & 74/432 (17.1\%) & 227/516 & 2.27\% (53.2\%) & $4.44\times 10^{-16}$ \\
\midrule
\rowcolor{RowTint} & Short-Budget Baseline (CART) & 3/0 & 6 & 0 (0/0) & 0/432 (0.0\%) & 13/516 & 0.48\% (1.0\%) & $2.22\times 10^{-16}$ \\
 & BalancedIUT-CART & 13/0 & 26 & 0 (0/0) & 0/432 (0.0\%) & 151/516 & 0.11\% (0.5\%) & $2.22\times 10^{-16}$ \\
\rowcolor{RowTint} & BalancedIUT-LLM & 0/14 & 26 & 0 (0/0) & 0/432 (0.0\%) & 151/516 & 0.18\% (1.0\%) & $2.22\times 10^{-16}$ \\
\rowcolor{RowHi} & CalAbs-CART & 92/0 & 120 & \textbf{18} (14/4) & 393/432 (91.0\%) & 455/516 & 14.97\% (100.0\%) & $3.33\times 10^{-15}$ \\
\rowcolor{RowHi}\multirow{-5}{*}{CSI 500} & CalAbs-LLM & 0/71 & 107 & \textbf{20} (13/7) & 357/432 (82.6\%) & 456/516 & 17.29\% (100.0\%) & $3.33\times 10^{-15}$ \\
\bottomrule
\end{tabularx}
\tblnote{Note: Evaluation-window formal non-root participation (denominator 432 epochs, defined as at least one active non-root node having pool weight $\times$ coverage fraction $> 10^{-4}$) is reported separately from full-trajectory reversible shadow participation (denominator 516 epochs including warmup; within active shadow epochs, total shadow weights are summed per stock, averaged across the cross-section, and then averaged across epochs). Under CSI 500 \code{CalAbs}, positive shadow weights occur in 455/516 (\code{CART}) and 456/516 (\code{LLM}) epochs, with exact cross-epoch mean active shadow weights of $14.974\%$ and $17.292\%$ (single-epoch peak $100\%$). S/R denotes macro-split vs.\ leaf re-metric promotions. The final column gives rounded per-row tolerances for the 514-epoch $p_{\mathrm{active}}$-vs.-\code{N0} trajectory certificates (exact grouped tolerances in Appendix \ref{app:numerics}).}
\end{table}

\subsection{Cross-Window Paired Proposer Inference and Benchmark Point-Estimate Reference}
\label{sec:exp_proposer}

\begin{figure}[!htbp]
\centering
\includegraphics[width=\textwidth]{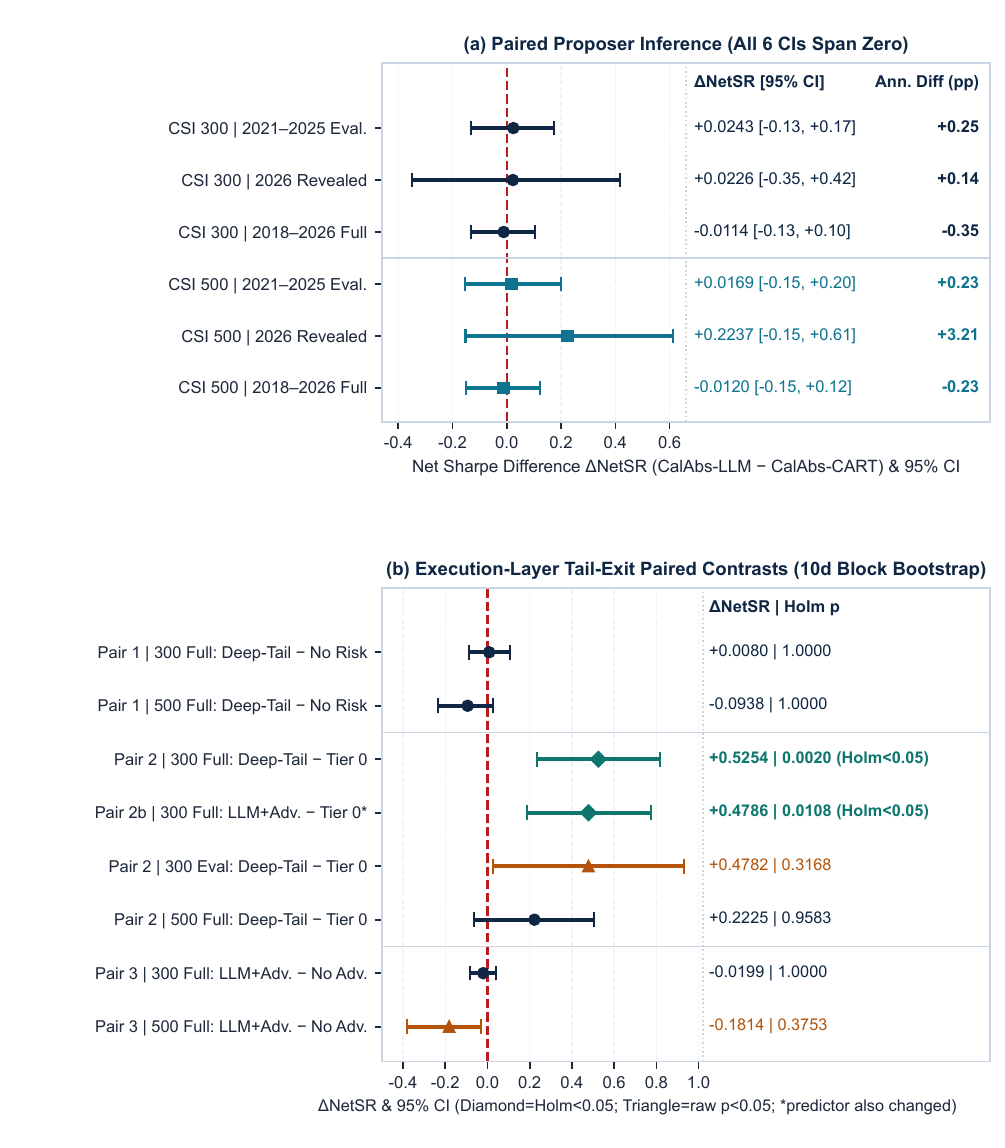}
\caption{Paired 10-day circular block bootstrap forest plots across both stock pools (10,000 resamples, seed 42). (a) Low-turnover \code{CalAbs-LLM} minus \code{CalAbs-CART} Net Sharpe differences and 95\% CIs across both pools and three windows, with unrounded annualized net return differences (pp) aligned on the right; (b) three classes of downstream free-boundary risk-control paired comparisons, where only two contrasts on CSI 300 2018--2026 full sample referencing legacy Tier 0 pass within-family 10-contrast Holm adjustment.}
\label{fig:frontier_bootstrap}
\end{figure}

Across both pools and three historical windows, we conduct paired statistical inference on Net Sharpe differences for low-turnover \code{CalAbs-LLM} minus \code{CalAbs-CART}, reporting unrounded geometric annualized net return differences (pp) alongside. Table \ref{tab:proposer_3win} and Figure \ref{fig:frontier_bootstrap}(a) summarize all six contrasts, with confidence intervals and $p$-values targeting $\Delta\mathrm{NetSR}$.

\begin{table}[!htbp]
\centering
\caption{Paired Proposer Inference and Unrounded Annualized Net Return Differences Across Two Stock Pools and Three Historical Windows (Low-Turnover \code{CalAbs-LLM} Minus \code{CalAbs-CART})}
\label{tab:proposer_3win}
\renewcommand{\arraystretch}{1.18}
\setlength{\tabcolsep}{3.6pt}
\footnotesize
\begin{tabularx}{\textwidth}{@{}l X c r r c r r@{}}
\toprule
\textbf{Pool} & \textbf{Historical Window} & \textbf{Ann.\ Ret.\ (LLM/CART)} & \textbf{Diff (pp)} & \textbf{$\Delta$NetSR} & \textbf{95\% Percentile CI} & \textbf{Raw $p$} & \textbf{Holm $p$} \\
\midrule
 & 2021--2025 Evaluation (1,211d) & +9.15\% / +8.90\% & +0.25 & +0.0243 & [$-$0.1310, +0.1740] & 0.7558 & 1.0000 \\
\rowcolor{RowTint} & 2026 Revealed Window (221d) & +9.54\% / +9.40\% & +0.14 & +0.0226 & [$-$0.3487, +0.4185] & 0.9124 & 1.0000 \\
\multirow{-3}{*}{CSI 300} & 2018--2026 Full Sample (2,163d) & +9.97\% / +10.32\% & $-$0.35 & $-$0.0114 & [$-$0.1306, +0.1035] & 0.8480 & 1.0000 \\
\midrule
\rowcolor{RowTint} & 2021--2025 Evaluation (1,211d) & +6.35\% / +6.11\% & +0.23 & +0.0169 & [$-$0.1534, +0.1988] & 0.8490 & 1.0000 \\
 & 2026 Revealed Window (221d) & +3.04\% / $-$0.16\% & +3.21 & +0.2237 & [$-$0.1519, +0.6130] & 0.2360 & 1.0000 \\
\rowcolor{RowTint}\multirow{-3}{*}{CSI 500} & 2018--2026 Full Sample (2,163d) & +1.87\% / +2.09\% & $-$0.23 & $-$0.0120 & [$-$0.1499, +0.1216] & 0.8613 & 1.0000 \\
\bottomrule
\end{tabularx}
\tblnote{Note: Both execution dates and next-open settlement dates lie within each sub-window (final 2026 execution day December 2, settlement December 3; the 2,163 full-sample returns comprise 729 development days in 2018--2020, 1,211 evaluation days in 2021--2025, 221 days in 2026, and 2 cross-window boundary returns; 2021--2025 and 2026 are non-overlapping historical windows). Confidence intervals and $p$-values pertain exclusively to $\Delta\mathrm{NetSR}$ (paired 10-day circular block bootstrap, 10,000 resamples, seed 42; 6 families of 10 contrasts per pool-window = 60 contrasts total, full results in Appendix Tables \ref{tab:app_bootstrap_full}--\ref{tab:app_bootstrap_csi500}). Annualized net return differences (percentage points, pp) are subtracted from unrounded ledger figures and may differ by 0.01 pp from rounded display values.}
\end{table}

\textbf{Paired circular block bootstrap protocol and results.} All 60 contrasts employ a paired 10-day circular block bootstrap \cite{politis1992} (10,000 resamples, seed 42), organized into 6 within-family Holm adjustment families \cite{holm1979} of 10 contrasts per pool-window (full tables in Appendix Tables \ref{tab:app_bootstrap_full} and \ref{tab:app_bootstrap_csi500}). Figure \ref{fig:frontier_bootstrap}(a) plots the 95\% percentile intervals against the vertical dashed $0.0$ indifference line with unrounded annualized net return differences aligned on the right: although point estimates in the two non-overlapping post-development windows (2021--2025 and 2026) tilt modestly positive (e.g., CSI 500 over the 221 days of 2026 shows $\Delta\mathrm{NetSR} = +0.2237$ and $+3.21$ pp annualized difference, with a wide CI of $[-0.15, +0.61]$), including the development window yields full-sample 2018--2026 point estimates hugging zero ($-0.0114$ on CSI 300; $-0.0120$ on CSI 500). All six 95\% percentile intervals in Table \ref{tab:proposer_3win} span zero (unrounded annualized differences $+0.25$, $+0.14$, and $-0.35$ pp on CSI 300; $+0.23$, $+3.21$, and $-0.23$ pp on CSI 500; all within-family Holm $p = 1.0000$), revealing no statistically distinguishable Net Sharpe gap between proposers under identical gating and low-turnover execution \cite{ledoit2008}.

\textbf{Descriptive point-estimate reference against Rolling LightGBM and Equal-Weight benchmarks.} Appendix Tables \ref{tab:csi300_main}--\ref{tab:csi500_risk} detail windowed annualized net returns, Net Sharpe, MDD, Calmar ratios, and four-decimal tied ranks across all 32 strategy arms. In the 2026 CSI 300 window, the two low-turnover \code{CalAbs} arms ($+0.8230$ and $+0.8456$; annualized $+9.40\%$ and $+9.54\%$) post higher point estimates than Rolling LightGBM ($-0.7488$; $-32.62\%$, configured with a $12{,}000$-row sample cap, 60-epoch rolling window, and 12-epoch refit cadence) and Equal-Weight ($-0.6226$; $-9.77\%$). Four-decimal tied ranks indicate matching four-decimal displays: on CSI 500, Short-Budget Baseline, \code{BalancedIUT-CART}, and \code{BalancedIUT-LLM} tie at \code{T-\#1} ($+0.2662$, $+3.30\%$) with a double-precision Net Sharpe range of roughly $1.6001\times 10^{-6}$; on CSI 300, ledger inspection confirms that Tier 2 without advisor triggers zero market empty days, making \code{CART Deep-Tail (Stock)} and \code{CART Deep-Tail (Full)} share identical execution paths (tied \code{T-\#3}, $+0.6036$, $+9.48\%$).

% ==================== Section 5 ====================
\needspace{6\baselineskip}
\section{Downstream Execution Case Study: American Put Free-Boundary Tail-Exit Rule}
\label{sec:option_risk}

\subsection{Prior-Close Frozen Broker Clock, Exit-Rule Parameters, and 2026 Critical-Day Audit}

Holding the upstream blended forecast stream $p_{\mathrm{agg}}$ fixed from Section \ref{sec:experiments}, this section serves as a downstream execution case study examining how layering a parameterized dynamic tail-exit rule (and optional sanitized risk advisor) onto the low-turnover rank-buffer portfolio alters annualized net return, Net Sharpe, and drawdown trade-offs. The simulated broker executes a three-stage clock---freezing intents at prior close $t-1$, settling corporate actions prior to limit/suspension-constrained matching at open $t$, and marking holdings alongside separate pending-settlement equity at close---cleanly distinguishing target empty-cycle days, realized zero-holding days, and $100\%$ cash (e.g., CSI 500 Rolling LGBM + Tight [Tier 0] holds $95.3052\%$ cash across five consecutive realized zero-holding days from January 3--9, 2019, with the remaining $4.6948\%$ representing pending \code{600270.SH $\to$ 601598.SH} share-swap merger equity).

We employ the optimal-stopping free boundary of the normalized finite-maturity American protective put linear complementarity problem (LCP) as a \textbf{parameterized execution tail-exit threshold rule}. On valid positive prices, let $K = (1 - \text{buffer}) \times H$ and normalized spot $x = S/K > 0$; given residual horizon $\tau > 0$, annualized volatility $\sigma > 0$, continuous dividend yield $q \ge 0$, and effective risk discount rate $r_{\mathrm{eff}} > 0$, the option value $v(x, \tau)$ solves
\begin{equation}\label{eq:american_lcp}
  \min\!\left\{\frac{\partial v}{\partial \tau} - \frac{1}{2}\sigma^2 x^2 \frac{\partial^2 v}{\partial x^2} - (r_{\mathrm{eff}} - q)x \frac{\partial v}{\partial x} + r_{\mathrm{eff}} v,\;\; v(x,\tau) - (1-x)^+\right\} = 0,
\end{equation}
with terminal condition $v(x,0) = (1-x)^+$, value-matching and smooth-pasting at free boundary $b^*(\tau;\sigma,r_{\mathrm{eff}},q) \in (0,1)$, and analytical perpetual envelope
\begin{equation}\label{eq:perpetual_bounds}
  b_\infty(\sigma, r_{\mathrm{eff}}, q) := \frac{\gamma_-}{\gamma_- - 1} \;\le\; b^*(\tau;\sigma,r_{\mathrm{eff}},q) \;\le\; \begin{cases} 1, & q = 0, \\ \min\!\big(1,\, r_{\mathrm{eff}}/q\big), & q > 0, \end{cases}
\end{equation}
where $\gamma_- = \big[-(r_{\mathrm{eff}} - q - \tfrac{1}{2}\sigma^2) - \sqrt{(r_{\mathrm{eff}} - q - \tfrac{1}{2}\sigma^2)^2 + 2 r_{\mathrm{eff}} \sigma^2}\big]/\sigma^2 < 0$ (the upper bound is explicitly $1$ when $q=0$). Signed boundary distance $x - b^*$ is multiplied by $10{,}000$ and reported in basis points (bp). The financial mechanism of using $b^*(\tau;\sigma,r_{\mathrm{eff}},q)$ as a dynamic exit threshold lies in state adaptivity: higher volatility $\sigma$ increases the option time value of waiting for a rebound, pushing $b^*$ downward to widen the exit buffer and curb high-volatility whipsaw liquidations; conversely, a higher effective risk discount rate $r_{\mathrm{eff}}$ raises the opportunity return of holding cash, shifting $b^*$ upward to tighten the threshold for earlier defensive exits.

\textbf{Five causal execution modules and development-period four-tier selection.} Table \ref{tab:exec_params} summarizes all frozen parameters for low-turnover rank-buffer execution and the Deep-Tail Crash tier (Tier 2), whose five modules operate causally at close $t-1$. First, all strategies share an entry/hold rank buffer (top 20 / hold 60) with daily probability EMA smoothing ($0.06$) as the low-turnover chassis, with rebalance timing jointly governed by minimum/maximum intervals ($3/12$ days), active-tree regime switches, and the 5/20-day volatility ratio ($\ge 1.4$). Second, Tier 2 reserves $9.5\%$ and $10.5\%$ strike buffers below the 45-day rolling index peak $H_{\mathrm{mkt}}$ and split-invariant post-entry stock peak $H_{i,t}$ to form $K = (1-\text{buffer}) \times H$ (market horizon $\tau = 15/252$ yr, base rate $r_{\mathrm{sys}}$ rising above $3\%$ when $\mathrm{VR}_{5/20} > 1.15$ and clipped to $[0.02, 0.30]$; single-stock horizon $\max(3, 20 - \text{days\_since\_rebal})/252$); prices must first fall through the strike buffer ($x < 1$) and then breach $b^* < 1$ to trigger a single-stock forced exit (with 5-day cooldown) or a market empty cycle (via index distance $d_{\mathrm{mkt}} \le 0$, constituent breach breadth $\ge 44\%$ against trailing 20-day peaks, or direct advisor override). Third, re-entry requires simultaneous hysteresis criteria ($\ge 5$ empty days, $d_{\mathrm{mkt}} \ge +80\text{ bp}$, breadth $< 0.85 \times 0.44$, and no active forced-empty directive), paired with linear exposure tapering ($0.85$--$1.00$) inside the $(0, 100)\text{ bp}$ near-boundary zone to curb boundary chattering. Fourth, when the sanitized risk advisor is enabled (read-only cache replay), it maps 8 symbolic diagnostic buckets to a discrete rate shift $\Delta r_{\mathrm{LLM},t} \in \{0.00, 0.05, 0.12\}$, forming $r_{\mathrm{eff},t} = \mathrm{clip}(r_{\mathrm{sys},t} + \Delta r_{\mathrm{LLM},t}, 0.02, 0.32)$ and indirectly lifting $b^*$. Over the 2018--2020 development window (729 days), selection among four tiers ordered from tight to wide (requiring at least one forced-exit date record or target empty day across pools) maximizes the recorded four-decimal objective
\begin{equation}\label{eq:j_dev}
  J_{\mathrm{Dev}} \;=\; \frac{1}{2}\sum_{m \in \{\text{300, 500}\}} \Big[\mathrm{NetSR}_{\mathrm{Dev},m} - 0.02\max\!\big(0,\, \mathrm{MDD}_{\mathrm{Dev},m}\% - 25.0\big)\Big]
\end{equation}
(Appendix Table \ref{tab:dev_tiers}): Tier 0 Legacy Tight ($4.0\%/3.5\%$ stock/market buffers, $28\%$ breadth, $J_{\mathrm{Dev}}=-0.3344$), Tier 1 Moderate Tail ($7.5\%/7.0\%$, $36\%$, $+0.0325$), Tier 2 Deep-Tail Crash ($10.5\%/9.5\%$, $44\%$, $+0.2442$, selected), and Tier 3 Extreme Circuit ($13.5\%/12.0\%$, $52\%$, $+0.1709$, trailing Tier 2 by $0.0733$).

\begin{table}[!htbp]
\centering
\caption{Frozen Parameters for Low-Turnover Rank-Buffer Execution and the Deep-Tail Crash Tier (Tier 2) American Put Free-Boundary Exit Rule}
\label{tab:exec_params}
\renewcommand{\arraystretch}{1.16}
\setlength{\tabcolsep}{5pt}
\footnotesize
\begin{tabularx}{\textwidth}{@{}>{\raggedright\arraybackslash}p{3.65cm} >{\raggedright\arraybackslash}X@{}}
\toprule
\textbf{Execution / Risk Module} & \textbf{Frozen Parameters and Causal Computation Rules (Evaluated at Close $t-1$)} \\
\midrule
Low-turnover rank-buffer chassis & Entry/hold rank buffers 20/60; daily probability EMA smoothing $\alpha_{\mathrm{EMA}}=0.06$; base rebalance cadence 5d jointly governed by minimum gap 3d, maximum hold 12d, active-tree regime transitions, and 5/20-day volatility ratio $\ge 1.4$ (not fixed 5-day calendar rebalancing). \\
\rowcolor{RowTint}Market deep-tail boundary (Tier 2) & Trailing 45-day rolling index peak $H_{\mathrm{mkt}}$; strike buffer 9.5\% ($K = (1-0.095)H_{\mathrm{mkt}}$, $x=S/K$); protection horizon $\tau=15/252$ yr; dividend yield $q=0.5\%$; base hazard discount rate $r_{\mathrm{sys}} = \mathrm{clip}(0.03 + 0.08\max(0, \mathrm{VR}_{5/20}-1.15), 0.02, 0.30)$. \\
Single-stock forced exit (Tier 2) & Split-invariant post-entry adjusted peak $H_{i,t}$; strike buffer 10.5\%; residual protection horizon $\max(3, 20 - \text{days\_since\_rebal})/252$ (counting from the last portfolio rebalance rather than individual entry or next scheduled rebalance); breaching $x_i \le b_i^*$ sets target weight to 0 with a 5-day re-entry cooldown, subject to broker execution constraints. \\
\rowcolor{RowTint}Market empty-cycle \& breadth entries & Three mutually exclusive entry channels: (1) base or shifted index distance $d_{\mathrm{mkt}} \le 0$; (2) constituent breach breadth $\ge 0.44$ (queried on the 3D surface using each stock's trailing 20-day rolling peak, 10.5\% buffer, and base rate $r_{\mathrm{sys}}$, without post-entry peak tracking or in-band rechecks); (3) direct risk-advisor defensive override (minimum advisor call interval 5d). \\
Recovery hysteresis \& near-boundary taper & Exiting a market empty cycle requires simultaneously: $\ge 5$ empty days elapsed, $d_{\mathrm{mkt}} \ge 0.008$ (+80 bp), breach breadth $< 0.85\times 0.44$, and no active forced-empty directive. When invested with $0 < d_{\mathrm{mkt}} < 0.01$ (100 bp), target gross exposure tapers linearly from 0.85 to $1.00$. Within $\pm 60$ bp ($|x - b_{\mathrm{surface}}| \le 0.006$) of zero distance, index queries and inspected held stocks trigger an $800\times 320$ fine-grid PDE recheck. \\
\bottomrule
\end{tabularx}
\tblnote{Note: All price ratios are evaluated on valid positive prices with $K=(1-\text{buffer})\times H$ and $x=S/K$; signed boundary distance $x-b^*$ is multiplied by $10{,}000$ and reported in basis points (bp). The $\pm 60$ bp fine-grid recheck band applies to base/shifted market index boundary queries and inspected held stocks.}
\end{table}

\begin{figure}[!htbp]
\centering
\includegraphics[width=\textwidth]{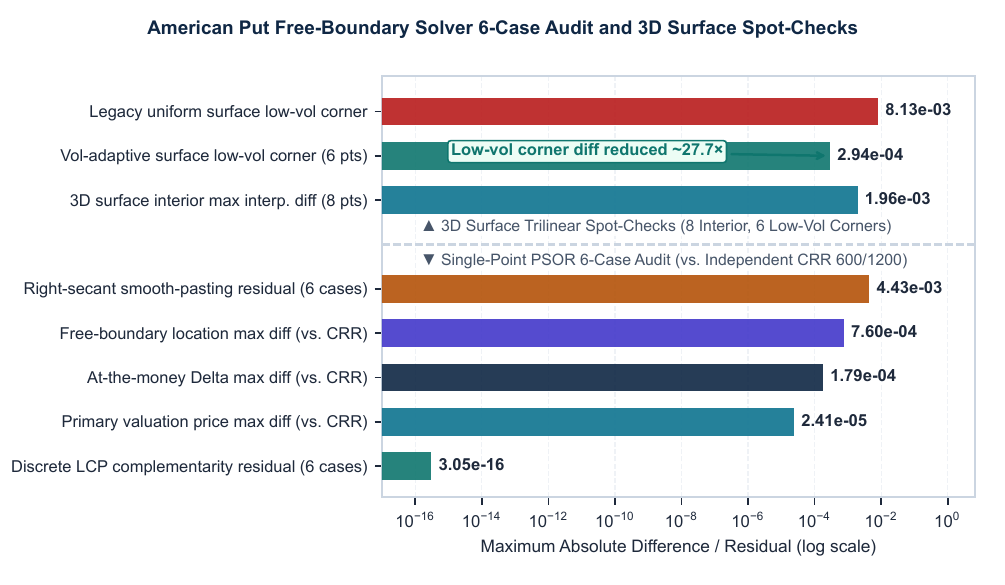}
\caption{Separated numerical audit of the single-point American put free-boundary solver across 6 representative cases (against independent CRR $600/1200$) and 3D interpolation surface spot-checks (log scale).}
\label{fig:option_solver}
\end{figure}

\textbf{Two-tier separated numerical audit and quantitative basis for the $\pm 60\text{ bp}$ recheck band.} Because execution triggers depend directly on the free-boundary location $b^*$ rather than option value $v$, primary valuation errors must be audited separately from free-boundary, derivative, and interface residuals. Figure \ref{fig:option_solver} separates two numerical tiers across a horizontal dashed divider on a log scale (discretization details and the 6-case audit table appear in Appendix \ref{app:numerics} and Table \ref{tab:solver_audit}). The upper zone audits the precomputed $[11\times 14\times 10]=1{,}540$-node 3D interpolation surface: volatility-adaptive spatial domains and local low-volatility upwinding reduce the 6-point low-volatility corner discrepancy roughly $27.7\times$, from $8.13\times 10^{-3}$ ($81.3\text{ bp}$) on the legacy uniform coarse surface down to $2.94\times 10^{-4}$ ($2.94\text{ bp}$), while the 8-point interior trilinear interpolation max difference is $1.96\times 10^{-3}$ ($19.6\text{ bp}$), quantitatively motivating Table \ref{tab:exec_params}'s $\sim 3\times$ safety band ($\pm 60\text{ bp}$) for automatic fine-grid single-point recomputation near zero distance. The lower zone audits the single-point conditional PSOR solver across 6 representative cases against an independent CRR binomial tree ($N=600/1200$ Richardson extrapolation): discrete LCP complementarity residual reaches $3.05\times 10^{-16}$, max price discrepancy is $2.41\times 10^{-5}$, ATM Delta discrepancy is $1.79\times 10^{-4}$, free-boundary discrepancy is only $7.60\times 10^{-4}$ ($7.6\text{ bp}$), right-secant smooth-pasting residual is $4.43\times 10^{-3}$, and the $+100$ reference-perturbation negative sensitivity control in Table \ref{tab:solver_audit} cleanly triggers rejection, ruling out numerical discretization distortion as a driver of downstream exit decisions.

\begin{figure}[!htbp]
\centering
\includegraphics[width=\textwidth]{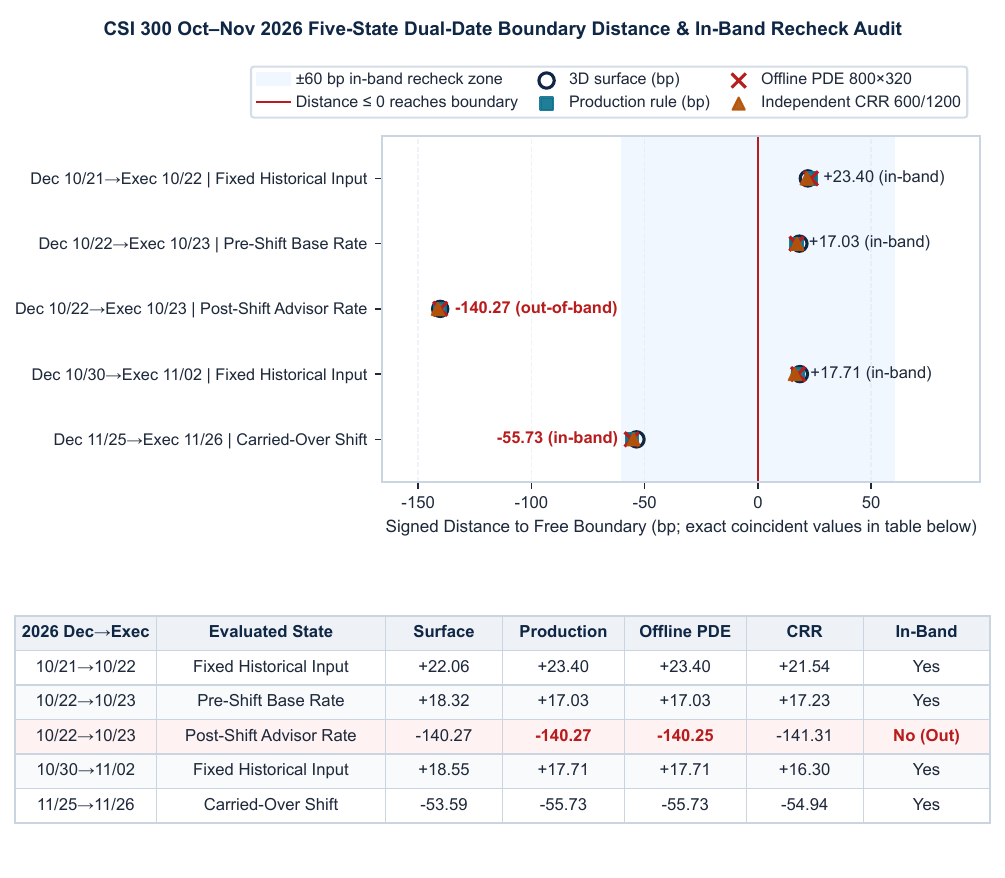}
\caption{Five-state dual-date free-boundary distance and in-band recheck audit on CSI 300 \code{CalAbs-LLM} (Adv.) during October--November 2026 (Dec = decision close, Exec = execution open; units in bp). Dates 10/22 and 11/02 are fixed historical input parity checks (0 recorded empty position); 10/23 and 11/26 are recorded shift-induced empty-cycle entries. Distance $\le 0$ satisfies the boundary condition (empty cycles may also enter via breadth or advisor overrides); all four numerical methods are plotted at exact unjittered coordinates, with coincident points and the out-of-band flag (No) on post-shift 10/23 legible directly in the aligned bottom table.}
\label{fig:option_2026}
\end{figure}

\textbf{Five-state dual-date critical-mechanism audit in Oct--Nov 2026.} Figure \ref{fig:option_2026} audits the production rule across five real pullback states on CSI 300 \code{CalAbs-LLM} (Adv.) along a dual-date ``Decision Close $\to$ Execution Open'' axis matching the prior-close frozen clock, separating the safe zone ($>0\text{ bp}$) from boundary-breach states ($\le 0\text{ bp}$) with a solid vertical line at $0\text{ bp}$ and shading the $\pm 60\text{ bp}$ fine-grid recheck band. The aligned bottom table reports unjittered exact values across 3D surface, production rule, offline $800\times 320$ PDE, independent CRR $600/1200$, and in-band status across two provenance tiers:
\begin{itemize}[leftmargin=2em,itemsep=1.5pt]
  \item \emph{Fixed historical input parity checks (10/21$\to$10/22 and 10/30$\to$11/02)}: Index pullbacks approach within roughly $+20\text{ bp}$ of the boundary, giving surface distances of $+22.06\text{ bp}$ and $+18.55\text{ bp}$. Because $|x - b_{\mathrm{surface}}| \le 0.006$ places both inside $\pm 60\text{ bp}$, the production rule invokes fine-grid recomputation to obtain $+23.40\text{ bp}$ and $+17.71\text{ bp}$ (matching offline PDE exactly; CRR gives $+21.54\text{ bp}$ and $+16.30\text{ bp}$), keeping both safely positive; ledgers record no empty cycle on either day, confirming in-band stability near zero.
  \item \emph{Recorded empty-cycle entry telemetry (10/22$\to$10/23 and 11/25$\to$11/26)}: The same-day before/after comparison on October 23 directly exposes the advisor's indirect mechanism. Pre-shift under the base discount rate, surface distance $+18.32\text{ bp}$ rechecks in-band to $+17.03\text{ bp}$ (offline PDE $+17.03\text{ bp}$, CRR $+17.23\text{ bp}$), remaining safely positive (consistent with 0 empty days without the advisor). Once the advisor outputs a positive rate shift lifting $b^*$, surface distance jumps to $-140.27\text{ bp}$, crossing zero to trigger a market empty cycle; because $|-140.27| > 60\text{ bp}$ falls outside the recheck band, production directly adopts surface value $-140.27\text{ bp}$ (in-band flag \textbf{No}), agreeing to $0.02\text{ bp}$ with offline $800\times 320$ PDE ($-140.25\text{ bp}$) and closely with CRR ($-141.31\text{ bp}$). On November 26, inside the 5-day advisor call cooldown, the engine carries forward the prior rate shift: surface $-53.59\text{ bp}$ rechecks in-band to $-55.73\text{ bp}$ (offline PDE $-55.73\text{ bp}$, CRR $-54.94\text{ bp}$), entering the second empty cycle through the final execution day December 2. Both entries arise indirectly from rate-shifted boundary elevation rather than direct advisor liquidation orders, and the maximum cross-solver spread across all five states is only $\sim 2.2\text{ bp}$.
\end{itemize}

\subsection{Annualized Return, Sharpe, and Drawdown Trade-Offs Across Three Paired Comparisons}
\label{sec:exp_risk_pairs}

Table \ref{tab:risk_three_pairs} and Figure \ref{fig:frontier_bootstrap}(b) extract three classes of paired comparisons from the 60 bootstrap contrasts (all under the baseline slippage-inclusive fee schedule). In Figure \ref{fig:frontier_bootstrap}(b), emerald diamonds mark contrasts passing within-family 10-contrast Holm adjustment ($p_{\mathrm{Holm}} < 0.05$), amber triangles mark contrasts with raw $p_{\mathrm{raw}} < 0.05$ but $p_{\mathrm{Holm}} \ge 0.05$, and navy circles mark contrasts whose raw 95\% CI spans zero, distinguishing single-contrast tendencies from multiplicity-adjusted differences.

\begin{table}[!htbp]
\centering
\caption{Three Classes of Paired Comparisons for the Downstream American Put Free-Boundary Tail-Exit Rule (Baseline Slippage-Inclusive Fee Schedule; All 60 Contrasts in Appendix Tables \ref{tab:app_bootstrap_full}--\ref{tab:app_bootstrap_csi500})}
\label{tab:risk_three_pairs}
\renewcommand{\arraystretch}{1.15}
\setlength{\tabcolsep}{2.4pt}
\footnotesize
\begin{tabularx}{\textwidth}{@{}>{\raggedright\arraybackslash}p{4.60cm} l c c c r >{\raggedright\arraybackslash}X@{}}
\toprule
\textbf{Paired Contrast (Cand.\ $-$ Ref.)} & \textbf{Pool} & \textbf{Ann.(C/R)} & \textbf{MDD(C/R)} & \textbf{$\Delta$NetSR [95\% CI]} & \textbf{Holm $p$} & \textbf{Profile} \\
\midrule
Pair 1: Deep-Tail vs. No Risk (CART) & CSI 300 & +9.48\%/+9.32\% & 33.09/29.80\% & +0.0080 [$-$0.09, +0.11] & 1.0000 & Same stream, no adv.; spans 0 \\
\rowcolor{RowTint}Pair 1: Deep-Tail vs. No Risk (CART) & CSI 500 & +1.49\%/+3.30\% & 38.62/37.76\% & $-$0.0938 [$-$0.23, +0.03] & 1.0000 & Lower point est.; spans 0 \\
\midrule
\rowcolor{EmeraldBg}Pair 2: Deep-Tail vs. Tier 0 (CART) & CSI 300 & +9.48\%/$-$0.02\% & 33.09/37.35\% & +0.5254 [+0.24, +0.82] & \textbf{0.0020} & Passes Holm (incl. Dev) \\
\rowcolor{RowTint}Pair 2: Deep-Tail vs. Tier 0 (CART) & CSI 500 & +1.49\%/$-$2.22\% & 38.62/45.41\% & +0.2225 [$-$0.07, +0.51] & 0.9583 & Same stream, no adv.; spans 0 \\
\rowcolor{EmeraldBg}Pair 2b: LLM+Adv. vs. Tier 0 (Cross) & CSI 300 & +8.52\%/$-$0.02\% & 33.54/37.35\% & +0.4786 [+0.19, +0.77] & \textbf{0.0108} & Dual change; passes Holm \\
\midrule
\rowcolor{RowTint}Pair 3: LLM+Adv. vs. No Adv. (Tier 2) & CSI 300 & +8.52\%/+8.92\% & 33.54/33.30\% & $-$0.0199 [$-$0.08, +0.04] & 1.0000 & Empty days 0$\to$10d \\
Pair 3: LLM+Adv. vs. No Adv. (Tier 2) & CSI 500 & $-$2.67\%/+0.49\% & 41.54/39.91\% & $-$0.1814 [$-$0.38, $-$0.03] & 0.3753 & Empty 19$\to$47d; raw p=0.0417 \\
\rowcolor{RowTint}Pair 3 (21--25): LLM+Adv. vs. No Adv. & CSI 500 & +1.79\%/+4.90\% & 21.10/23.39\% & $-$0.1752 [$-$0.51, +0.04] & 1.0000 & Eval. MDD down 2.29 pp \\
\bottomrule
\end{tabularx}
\tblnote{Note: Pair 1 compares deep-tail full risk control against the matched-forecast low-turnover baseline without option risk control (no advisor on either side); Pair 2 compares deep-tail against legacy tight Tier 0 (among all 60 contrasts, only the two shaded rows pass within-family Holm adjustment on CSI 300 2018--2026 full sample, both referencing Tier 0; Pair 2b changes both the forecast engine and risk tier); Pair 3 compares advisor-enabled vs.\ no-advisor execution within the same Tier 2 deep-tail rule (exact four-decimal CIs and raw $p$-values in Appendix Tables \ref{tab:app_bootstrap_full}--\ref{tab:app_bootstrap_csi500}). All rows except the last (2021--2025 evaluation window) evaluate the 2018--2026 full sample (2,163 days).}
\end{table}

\begin{enumerate}[leftmargin=2em,itemsep=2pt]
  \item \textbf{Pair 1 (Short-Budget \code{CART} Deep-Tail Full vs.\ Matched Low-Turnover No-Risk Baseline, no advisor on either side)}: Full-sample $\Delta\mathrm{NetSR}$ equals $+0.0080$ on CSI 300 and $-0.0938$ on CSI 500, both with Holm $p = 1.0000$ (navy circles hugging zero in Figure \ref{fig:frontier_bootstrap}b); MDD shifts from $29.80\%$ to $33.09\%$ and from $37.76\%$ to $38.62\%$ (full-sample annualized net returns $+9.48\%$ vs.\ $+9.32\%$ and $+1.49\%$ vs.\ $+3.30\%$). On portfolios already diversified across 20 stocks with a 20/60 rank buffer damping routine turnover, forced tail exits incur rebound-miss and rebalancing friction---even with 0 market empty days on CSI 300, 70 single-stock forced exits alter holding rotation enough to raise realized full-sample MDD---yielding no Net Sharpe or full-sample drawdown gain over the no-risk baseline.
  \item \textbf{Pair 2 (Matched Short-Budget \code{CART} Deep-Tail Full vs.\ Legacy Tight Tier 0, no advisor on either side)}: Legacy Tier 0's narrow $3.5\%$--$4.0\%$ buffers trigger incessantly amid routine A-share volatility, accumulating 237 and 216 target empty days (163 and 211 realized zero-holding days) and 240 and 222 forced single-stock exits on CSI 300 and CSI 500, repeatedly exiting local pullbacks and missing subsequent rebounds to depress annualized returns to $-0.02\%$ and $-2.22\%$. Retreating to Tier 2's $\sim 10\%$ buffer slashes target empty days to 0 and 19 and forced exits to 70 and 79, lifting full-sample Net Sharpe by $+0.5254$ (Holm $p = 0.0020$, emerald diamond) on CSI 300 and $+0.2225$ (Holm $p = 0.9583$) on CSI 500 (annualized $+9.48\%$ vs.\ $-0.02\%$ and $+1.49\%$ vs.\ $-2.22\%$). Figure \ref{fig:frontier_bootstrap}(b) also plots the post-development CSI 300 2021--2025 contrast, where the point estimate remains $+0.4782$ (amber triangle) but within-family Holm $p = 0.3168$ over the shorter span. Parameterized free-boundary rules in equity portfolios thus belong strictly in the extreme deep tail rather than as frequent tight stops.
  \item \textbf{Pair 2b (Full disclosure of the only other Holm-passing contrast)}: On CSI 300 2018--2026 full sample, \code{CalAbs-LLM} Deep-Tail (Adv.) minus Short-Budget \code{CART} Legacy Tight (Tier 0) yields $\Delta\mathrm{NetSR} = +0.4786$ with Holm $p = 0.0108$ (annualized $+8.52\%$ vs.\ $-0.02\%$, second emerald diamond in Figure \ref{fig:frontier_bootstrap}b). This contrast simultaneously changes both the forecast engine and the risk tier, and neither post-development window (2021--2025 or 2026) alone yields any Holm-passing contrast. Taken together, Pairs 1, 2, and 2b show that the only two Holm-significant contrasts among all 60 tests share legacy Tier 0 as a common reference, reflecting elimination of severe tight-stop over-exit drag rather than outperformance over the low-turnover no-risk baseline.
  \item \textbf{Pair 3 (\code{CalAbs-LLM} Tier 2 Deep-Tail: Advisor vs.\ No Advisor)}: On CSI 300, full-sample $\Delta\mathrm{NetSR} = -0.0199$, Holm $p = 1.0000$ (annualized $+8.52\%$ vs.\ $+8.92\%$; target/realized empty days $0\to 10$d). On CSI 500, full-sample $\Delta\mathrm{NetSR} = -0.1814$, raw $p = 0.0417$, Holm $p = 0.3753$ (amber triangle; target/realized empty days $19\to 47$d): adding the advisor compresses 2021--2025 MDD by $2.29$ pp from $23.39\%$ to $21.10\%$ while reducing 2021--2025 Net Sharpe from $0.3643$ to $0.1891$ (annualized $+4.90\%$ to $+1.79\%$); over the full 2018--2026 sample, MDD moves from $39.91\%$ to $41.54\%$ and Net Sharpe drops from $0.1182$ to $-0.0632$ (annualized $+0.49\%$ to $-2.67\%$). Both full-sample maximum drawdown paths begin on execution day January 25, 2018 and trough on October 18 and October 24, 2018, respectively, capturing the classic trade-off of defensive rate shifts: extra cash residency compresses intermediate drawdown during 2021--2025 while forfeiting equity risk premium across subsequent rebounds.
\end{enumerate}

Appendix \ref{app:tables} (Tables \ref{tab:attribution_core} and \ref{tab:app_attr_csi300}--\ref{tab:app_attr_csi500}) further contrasts three sequential historical settings: Setting I (original implementation and original parameters) $\to$ Setting II (main tables: repaired prior-close broker clock and volatility-adaptive PDE surface + exact original development parameters) $\to$ Setting III (repaired implementation + 1+3+7 parameter adjustments across tiers, including Tier 2 minimum empty cycle $5\to 4$d, near-boundary buffer $1.0\%\to 1.2\%$, and minimum gross exposure $85\%\to 80\%$). For CSI 500 Short-Budget \code{CART} Deep-Tail (Full), 2026 Net Sharpe progresses across Settings I/II/III as $-0.0839$, $-0.0775$ (main table), and $+0.0149$, with 2026 target empty days of 9, 9, and 8 and full-sample target empty days of 20, 19, and 16; CSI 500 \code{CalAbs-LLM} (Adv.) logs 47/47/41 full-sample empty days with 2021--2025 MDD of ``Not reported'' / $21.10\%$ / $21.21\%$, and CSI 300 \code{CalAbs-LLM} (Adv.) logs 15/10/8 full-sample empty days. Synthesizing Section \ref{sec:option_risk}'s numerical and economic audits, high-precision PDE solving and $\pm 60\text{ bp}$ critical-band rechecks first eliminate discretization noise from boundary triggers, allowing downstream paired tests to evaluate the economic rule objectively: retreating to deep-tail buffers eliminates tight-stop drag, yet on diversified low-turnover portfolios parameterized exits and advisor rate shifts remain governed by an inherent trade-off between drawdown cushioning and rebound participation.

% ==================== Section 6 ====================
\needspace{6\baselineskip}
\section{Discussion, Scope Boundaries, and Conclusion}
\label{sec:conclusion}

\subsection{Core Conclusions and Layered Mechanism Discussion}
\label{sec:discussion}

In online financial forecasting environments characterized by delayed label settlement, the \textbf{Martingale-CEGAR} framework separates reversible probationary predictive weights from formal structural admission, providing clean conditional statistical guarantees for two distinct estimands. Under Assumption A1 on $\mathcal{B}_b$-measurable persistent true nulls, three-phase virtual supermartingale domination across interleaved substreams enables absolute admission (\code{CalAbs}) and same-stream joint admission (\code{CalIUT}) to control online formal-promotion FDR (and time-uniform SupFDR) on absolute and union nulls respectively, while progressive shadow weight caps bound the expected true-null shadow weight ratio by $\alpha$ at any pre-specified fixed time and stock, complemented by a single-detector mean waiting-time lower bound and an active-tree trajectory squared-loss regret bound for $p_{\mathrm{active}}$.

Historical replays on CSI 300 and CSI 500 reveal consistent \textbf{directional divergence} across formal promotion counts, realized formal non-root participation, five-day cross-sectional ranking quality, and net trading returns. Under \code{CalAbs}, promotions occur in both pools while all four \code{BalancedIUT} paths record zero promotions. On CSI 500 under \code{CalAbs}, \code{CART} and \code{LLM} each promote 2 warmup nodes and 16 vs.\ 18 evaluation nodes (18 vs.\ 20 total), achieve formal non-root participation in $393/432$ vs.\ $357/432$ evaluation epochs, post five-day RankIC of $0.05869$ vs.\ $0.05961$ (\code{LLM} $+0.00092$), geometric annualized net return of $+2.09\%$ vs.\ $+1.87\%$ (unrounded \code{LLM} $-0.23$ pp), and Net Sharpe of $+0.2042$ vs.\ $+0.1922$ (\code{LLM} $-0.0120$), while exhibiting positive shadow weights in $455/516$ and $456/516$ full-trajectory epochs.

In the downstream execution case study, we maintain the same layered separation between numerical solver precision and multi-asset economic effectiveness. Volatility-adaptive 3D surfaces, $\pm 60\text{ bp}$ fine-grid rechecks, and independent CRR dual-benchmark cross-validation confirm numerical stability at critical pullback dates; built upon that verified foundation, Tier 2 deep-tail rules sharply reduce empty cycles and forced exits relative to legacy tight stops (Tier 0) and significantly improve Net Sharpe on the CSI 300 full sample, yet show zero-spanning Net Sharpe intervals against the diversified no-risk baseline in both pools, while advisor rate shifts trade lower intermediate drawdown on CSI 500 against lower full-sample returns and Sharpe. These findings position parameterized tail-exit boundaries as extreme-tail guardrails rather than frequent market-timing overlays.

\needspace{10\baselineskip}
\subsection{Scope Boundaries and Limitations}
\label{sec:limitations}

To keep the methodological and empirical exposition of Sections 1--5 and Appendices A--D concise and uncluttered, all theoretical preconditions, data-construction constraints, inferential boundaries, multi-parameter attribution limits, and numerical verification scopes are consolidated in this subsection and summarized in Table \ref{tab:theorem_boundaries}:
\begin{enumerate}[leftmargin=2em,itemsep=2.5pt]
  \item \textbf{Theoretical preconditions, estimand distinctions, and finite-precision certificate scope}: Real financial markets lack observable true-null labels for candidate rules; the birth-measurable persistent true-null condition (Assumption A1) is a statistical modeling assumption that cannot be verified by software checks or single-path fixed-stream circular-permutation diagnostics (label exchangeability is insufficient for Brier scoring---Appendix \ref{app:proof_fdr} presents a $+0.8182$ counterexample at $Y=(0,0)$---and return-dependent informative endpoint missingness can push expected wealth to $1.45 > 1$; referencing CEGAR denotes conceptual inspiration from closed-loop refinement without claiming formal-verification completeness or termination; the code field \code{birth\_daily\_exec\_t} may store the last settled daily execution index at birth and is not used directly as the proof decision clock $b_j$). The comparative null $\mathcal{H}_0^c$ is defined strictly via the rescaled score $Z_c$ and does not generalize to zero mean AUC difference, RankIC gain, or trading-return gain (Appendix \ref{app:proof_fdr}'s 4-stock example exhibits zero mean $2\Delta\mathrm{AUC}$ alongside $+1/7$ mean $Z_c$); Theorem \ref{thm:calabs} (\code{CalAbs}) controls only $\mathcal{H}_0^a$ and does not control $\mathcal{H}_0^c$; finite-budget $\sum_j \gamma_j \le 1$ does not imply $\sum_j \alpha_j \le \alpha$, nor do single-slot weight ratios equal statistical power or promotion-rate multiples. In Theorem \ref{thm:shadow}, the two-channel minimum cap provides a sufficient rather than necessary condition (e.g., halving the cap preserves the same domination); because existing assumptions do not guarantee that cross-stream mean virtual wealth $\bar{W}_{u^*,j}^{\mathrm{virt}}(t)$ is a supermartingale under the global calendar filtration \cite{henzi2022}, the bound holds strictly at a pre-specified fixed time $t$ and stock $i$---not at arbitrary stopping times, nor as a hard per-period total shadow-weight cap $\le \alpha$, capital-allocation cap, or drawdown cap---and targets a distinct estimand from the all-slot observable shadow weights in Table \ref{tab:engines} (which must not be summed with formal participation rates). Theorem \ref{thm:arl} is confined to a single detector with pre-decision eligibility, excluding same-epoch reuse of pre-commit scores on newly promoted nodes (we do not infer reuse counts from archived ledgers), tree-wide earliest alarms across concurrent nodes, or post-cooldown proposal waiting times (Appendix \ref{app:proof_arl}'s 4-stock counterexample also shows that nonnegative raw skill mean does not guarantee nonpositive clipped decay-score mean). Theorem \ref{thm:regret} targets ex-post legal comparator trajectories, where a fixed $\beta$ induces a stay term linear in steps so the bound alone cannot imply vanishing average regret; for the 10-engine trajectory certificates checking $p_{\mathrm{active}}$ against fixed root \code{N0} across 514 settled five-day epochs, \textbf{the values reported for the 514-epoch trajectory certificates are certificate tolerances; row-wise empirical maximum errors are not reported} (exact maximum tolerance $3.3306690738754803\times 10^{-15} < 3.34\times 10^{-15}$), and these certificates do not extrapolate to arbitrary dynamic comparators, blended forecasts $p_{\mathrm{agg}}$, portfolio Sharpe, or live market FDR (unmodeled extreme floating-point corners remain contingent on actual inputs satisfying Assumption A1).
  \item \textbf{Historical panel construction, read-only cache replay, and material availability}: Both 2021--2025 and 2026 (settled through December 3, 2026) are non-overlapping revealed historical windows rather than live forward blind tests or live trading; in the 2026 extended panel, \code{is\_st} is uniformly recorded as normal, certain constituent updates take effect on weight-snapshot dates, and pre-existing rights-issue and delisting tables are carried forward, so internal prefix-truncation and alignment checks do not verify original upstream publication timestamps for every vendor field. Both the \code{LLM} proposer and risk advisor execute in read-only replay over 326 unique pre-recorded sanitized responses (neither call count equals the unique cache entry count), which is not equivalent to live external regeneration. Source code, frozen configurations, summary outputs, and sanitized audit logs are preserved in the research archive, whereas licensed commercial market panels, private API credentials, and unsanitized raw caches are not redistributed.
  \item \textbf{Missing-label handling, sample overlap, and statistical inference scope}: Five-day training and evaluation apply zero-imputation to missing endpoint returns; because models were not retrained under alternative missing-data conventions, we do not estimate how strategy rankings would change under alternative rules (in single-path circular-permutation diagnostics, PEEK $64/64$ confirms detection of that strong look-ahead construction, whereas $0/64$ under the joint gate cannot validate market Assumption A1, adaptive multi-candidate FDR, or absence of every form of leakage). The 2018--2020 development window simultaneously informs four-tier selection ($J_{\mathrm{Dev}}$ is a development objective without significance assertions) and enters the 2018--2026 full-sample tests, while CSI 300 and CSI 500 share A-share macro regimes, non-stationarity, and serial correlation. The paired circular block bootstrap conditions on fixed realized return paths without incorporating variance from re-proposing, retraining, or re-selecting tiers; percentile CIs and centered two-sided raw $p$-values are not exact inverses; and each 10-contrast family contains 5 post-hoc exploratory contrasts (pooled 60-contrast sensitivity Holm values are $0.0120$ and $0.0708$, reported strictly separately from the primary 6-family adjustment). All CIs and $p$-values pertain solely to $\Delta\mathrm{NetSR}$; six zero-spanning proposer CIs neither establish Net Sharpe superiority nor constitute formal equivalence or non-inferiority tests; comparisons against Rolling LightGBM (configured with different training budgets) and Equal-Weight are descriptive point-estimate references only.
  \item \textbf{Multi-parameter bundles and module-level causal attribution}: Contrasts between the balanced finite budget and short-budget baseline, \code{BalancedIUT} (zero promotions) and \code{CalAbs} (simultaneously shifting the comparative early-retirement wealth floor from $0.0$ to $0.45$ and adopting the two-channel minimum cap, precluding single-threshold attribution or claiming zero relative skill), differing candidate slot counts (total promotions do not measure per-proposal quality), the 2026 low-fee schedule (jointly varying commission, transfer fee, stamp duty, and slippage, not a pure slippage effect), cross-version \code{12k}/\code{240k} leaf-memory notes, and sequential Settings I $\to$ II $\to$ III all involve bundled parameter or implementation changes and do not permit single-parameter causal attribution. Furthermore, the three-block nonlinear basis columns are not claimed to be empirically orthogonal; sanitized rejection feedback applies strictly to the \code{LLM} proposer (not \code{CART}, without claiming any individual record caused a specific rule edit or return shift); and node hibernation/retirement (terminal active status does not prove uninterrupted activity, nor are per-node continuous positive-weight lifetimes archived), shadow blending, and low-turnover buffering jointly generate portfolio NAV without isolated causal identification of each component.
  \item \textbf{Execution-layer free-boundary rule and numerical audit scope}: The American put free boundary functions strictly as a parameterized exit-threshold rule---the strategy neither purchases actual put options nor solves a multi-asset optimal portfolio control problem. Six single-point benchmark cases and local 3D surface interpolation spot-checks do not establish a global analytical error bound or point-by-point certification of all 1,540 surface grid nodes; fixed historical input checks do not claim direct telemetry readout of daily recovery sub-conditions (archived ledgers do not preserve all daily recovery sub-conditions), zero-distance $\pm 60\text{ bp}$ fine-grid rechecks do not extend to constituent breadth queries or non-zero recovery/near-boundary thresholds, and end-of-sample empty cycles are not extrapolated to post-sample recovery dates. Pairs 1--3 share historical panels and overlapping reference arms rather than forming independent test samples (Pair 2b simultaneously alters predictor and risk tier, offering no standalone evidence for advisor efficacy, \code{LLM} superiority, or option-rule dominance; 2018 full-sample drawdowns are not explained by later-window events); deep-tail configurations show no consistent advantage over the no-risk baseline, existing contrasts cannot isolate the economic return contribution of fewer empty days, and no exposure-matched simple stop-loss baseline is included.
\end{enumerate}

\begin{table}[H]
\centering
\caption{Consolidated Scope and Non-Extrapolation Boundaries of Core Statistical Guarantees and Empirical Diagnostics}
\label{tab:theorem_boundaries}
\renewcommand{\arraystretch}{1.10}
\setlength{\tabcolsep}{4pt}
\footnotesize
\begin{tabularx}{\textwidth}{@{}>{\raggedright\arraybackslash}p{3.15cm} >{\raggedright\arraybackslash}p{6.25cm} >{\raggedright\arraybackslash}X@{}}
\toprule
\textbf{Object / Diagnostic} & \textbf{Exact Conditions \& Audited Scope} & \textbf{Explicitly Excluded Scope} \\
\midrule
Finite-horizon budget (Eqs.\ \ref{eq:finite_telescoping}--\ref{eq:elond_budget}) & $c=80,q=1,K=120$ allocates $\gamma_j$ over slots 1--120 ($\sum\gamma_j\le 1$; 0 for $j\ge 121$) & $\sum\gamma_j\le 1$ does not imply $\sum\alpha_j\le\alpha$; does not validate market nulls \\
\rowcolor{RowTint}
Theorems \ref{thm:calabs}--\ref{thm:caliut} (Formal FDR) & Online FDR/SupFDR $\le \alpha$ on $\mathcal{B}_{b_j}$-measurable persistent nulls $\mathcal{H}_0^a$ (\code{CalAbs}) and $\mathcal{H}_0^\cup$ (\code{CalIUT}) & \code{CalAbs} does not control $\mathcal{H}_0^c$; real markets lack observable null labels, so checks never replace A1 \\
Theorem \ref{thm:shadow} (Shadow ratio) & Expected true-null shadow weight ratio $\le \alpha$ at pre-specified fixed time $t$ and stock $i$ (min-cap sufficient) & Not arbitrary stopping times; not a hard total shadow cap $\le \alpha$, capital cap, or drawdown cap \\
\rowcolor{RowTint}
Theorem \ref{thm:arl} (Single detector) & Single node with pre-decision eligibility, $L \ge -1$ and $\E[L \mid \mathcal{I}_t] \le 0$ yields mean waiting $\ge B_{\mathrm{ARL}}$ & Excludes same-epoch reuse on newly promoted nodes, tree-wide earliest alarm, and post-cooldown intervals \\
Theorem \ref{thm:regret} (Active regret) & All 10 engines pass 514-epoch $p_{\mathrm{active}}$-vs.-\code{N0} trajectory certificates (uniform row tol.\ $<3.34\times 10^{-15}$) & Fixed $\beta$ yields linear stay term (bound alone cannot imply vanishing avg.\ regret); excludes $p_{\mathrm{agg}}$ \\
\rowcolor{RowTint}
Circular permutation & Fixed stream, 64 seeds, trailing 450d ($\alpha=0.15$); joint gate $0/64$ in both pools, PEEK $64/64$ & Confined to fixed-stream single path; cannot validate market A1, adaptive multi-slot FDR, or zero leakage \\
\bottomrule
\end{tabularx}
\end{table}

% ==================== References ====================
\needspace{7\baselineskip}

% ==================== Appendices ====================
\clearpage
\appendix
\renewcommand{\thesection}{\Alph{section}}
\renewcommand{\thesubsection}{\Alph{section}.\arabic{subsection}}
\titleformat{\section}{\sffamily\Large\bfseries\color{Navy}}{Appendix \thesection}{0.75em}{}[\vspace{-4pt}{\color{Navy!25}\titlerule[0.6pt]}]
\counterwithin{table}{section}
\renewcommand{\thetable}{\Alph{section}.\arabic{table}}

% ==================== Appendix A ====================
\section{Related Work and Theoretical Attribution}
\label{app:related}

Table \ref{tab:attribution} maps each module and theorem in this paper to its foundational prior work alongside the new theoretical arguments and methodological integration contributed here (consolidated scope boundaries appear in Section \ref{sec:limitations}).

\begin{table}[!htbp]
\centering
\caption{Foundational Literature Attribution and New Theoretical/Methodological Integration by Module}
\label{tab:attribution}
\renewcommand{\arraystretch}{1.15}
\setlength{\tabcolsep}{4.5pt}
\footnotesize
\begin{tabularx}{\textwidth}{@{}>{\raggedright\arraybackslash}p{3.60cm} >{\raggedright\arraybackslash}p{4.35cm} >{\raggedright\arraybackslash}X@{}}
\toprule
\textbf{Module / Theorem} & \textbf{Foundational Prior Work} & \textbf{Integration \& New Arguments in This Paper} \\
\midrule
Proposition \ref{prop:virtual} \& Theorems \ref{thm:calabs}--\ref{thm:caliut} (Delayed dual admission) & Ville \cite{ville1939}; Henzi \& Ziegel \cite{henzi2022}; Berger \cite{berger1982}; Xu \& Ramdas \cite{xu2022,xu2024}; Choe \& Ramdas \cite{choe2024} & Three-phase virtual domination handling single-stream early retirement, pre-latch in-flight bets, and daily latching with 5-day commitment; exact tie-broken absolute AUROC, $n_1 n_0$-free \code{dual\_rank}, and $\mathcal{B}_b$ birth filtration chain \\
\rowcolor{RowTint}
Theorem \ref{thm:shadow} (Reversible shadow participation) & Henzi \& Ziegel \cite{henzi2022}; Esteban et al.\ \cite{esteban2024}; Chugg et al.\ \cite{chugg2026}; Qu et al.\ \cite{qu2026} & Separates probationary shadow weights, cumulative formal promotions, and active-tree weights; establishes unified fixed-time true-null weight-ratio bound across unlatched and pending-commit phases \\
Theorem \ref{thm:arl} (Single-detector ARL) & Page \cite{page1954}; Shiryaev \cite{shiryaev1963}; Roberts \cite{roberts1966}; Shin et al.\ \cite{shin2024} & Component-wise recursion proof covering $d=1$, $d\ge 2$ with $B_{\mathrm{ARL}}>1/2$, and $B_{\mathrm{ARL}}\le 1/2$, plus a 4-stock scaled-clipping i.i.d.\ counterexample \\
\rowcolor{RowTint}
Lemma \ref{lem:mixability} \& Theorem \ref{thm:regret} (Active-tree regret) & Freund et al.\ \cite{freund1997}; Herbster \& Warmuth \cite{herbster1998}; Joulani et al.\ \cite{joulani2013}; Mourtada \& Maillard \cite{mourtada17a} & Derives closed-form \code{CountBound} incorporating ancestor borrowing $\eta$, survivor renormalization upon hibernation, and uniform weak-ancestor insertion via backward lineage tracing \\
Downstream American put free-boundary case study & Brennan \& Schwartz \cite{brennan1977}; Cox et al.\ \cite{cox1979}; Rannacher \cite{rannacher1984}; Wilmott et al.\ \cite{wilmott1993}; Ledoit \& Wolf \cite{ledoit2008} & Constructs parameterized free-boundary exit thresholds, three-stage prior-close frozen broker clock, and three paired comparisons with dual-date provenance audits \\
\bottomrule
\end{tabularx}
\end{table}

% ==================== Appendix B ====================
\section{Complete Mathematical Proofs and Analytical Counterexamples}
\label{app:proofs}

\subsection{Three-Phase Proof of Proposition \ref{prop:virtual} and the Latched In-Flight Path}
\label{app:proof_prop1}

\begin{proof}[Proof of Proposition \ref{prop:virtual}]
\textbf{Part I (Supermartingale property of the virtual process).} By the predictable betting domain $\lambda_{u,j,s,t}^{\mathrm{virt}} \in [0, 0.90]$, $\mathcal{I}_t$-measurable eligibility indicator $E_{j,s,t} \in \{0, 1\}$, and $Z_{u,j,t}^{\mathrm{eff}} \ge -1$ a.s.\ under Assumption A1, each multiplier $1 + \lambda^{\mathrm{virt}} Z^{\mathrm{eff}} \ge 0$ is $\mathcal{F}_{s,r}$-measurable. Once substream $s$ retires early, subsequent virtual bets on stream $s$ are set to $\lambda^{\mathrm{virt}} = 0$ (multiplier identically $1$), whereas any pre-latch in-flight bet frozen on the opposite stream settles normally under virtual accounting. Using $\mathcal{F}_{s,r-1} \subseteq \mathcal{I}_{t_{s,r}}$ from Eq.\ \eqref{eq:filtration} and the tower property,
\[
  \E\big[\widetilde{W}_{u,j,s,r} \mid \mathcal{F}_{s,r-1}\big]
  \;=\; \widetilde{W}_{u,j,s,r-1}\,\E\Big[1 + \lambda_{u,j,s,t_{s,r}}^{\mathrm{virt}} \E\big[Z_{u,j,t_{s,r}}^{\mathrm{eff}} \mid \mathcal{I}_{t_{s,r}}\big] \,\Big|\, \mathcal{F}_{s,r-1}\Big]
  \;\le\; \widetilde{W}_{u,j,s,r-1},
\]
so $(\widetilde{W}_{u,j,s,r})_{r \ge 0}$ is a nonnegative $(\mathcal{F}_{s,r})$-supermartingale starting at $1$.

\textbf{Part II (Domination across the three internal \code{SHADOW} phases).}
\begin{itemize}[leftmargin=1.8em,itemsep=1.5pt]
  \item \textbf{Unlatched ($j \in \mathcal{S}_t^{\mathrm{act}}$)}: Production and virtual streams receive identical eligible steps and predictable bets (with downward finite-precision rounding obeying $W^{\mathrm{impl}} \le \widetilde{W}$), yielding $\ind\{j \in \mathcal{S}_t^{\mathrm{act}}\} W_{u,j,s}(t) \le \widetilde{W}_{u,j,s}(t)$ on every stream $s$; hence crossing $d/\alpha_j$ while unlatched implies virtual crossing on the same settlement step (establishing Parts (1) and (4)).
  \item \textbf{Admission-latched pending 5-day commit ($j \in \mathcal{S}_t^{\mathrm{lat+}}$)}: Admission latching is blocked whenever $\alpha_j = 0$. When $\alpha_j > 0$, some triggering substream $s^* \in \{0,\dots,d-1\}$ reached $d/\alpha_j$ on the required channel(s) at latching (channel $a$ for \code{CalAbs}; channels $a$ and $c$ simultaneously on the same stream and step for \code{CalIUT}). Because the triggering stream's settlement lag equals its inter-forecast stride ($d$), settlement strictly precedes the stream's next forecast, and no duplicate in-flight bet exists on the same stream, stream $s^*$ has zero unsettled in-flight bets at latching and places no new bets thereafter (virtual multiplier $1$). Thus $\widetilde{W}_{u^*,j,s^*}(t) \ge d/\alpha_j$ persists for any true-null channel $u^*$, while the opposite stream's pre-latch in-flight bet settles nonnegatively. Consequently,
  \[
    \bar{W}_{u^*,j}^{\mathrm{virt}}(t) \;=\; \frac{1}{d}\sum_{s=0}^{d-1}\widetilde{W}_{u^*,j,s}(t) \;\ge\; \frac{1}{d}\cdot\frac{d}{\alpha_j} \;=\; \frac{1}{\alpha_j}.
  \]
  Because per-stock normalized weights satisfy $w_{j,t,i} \in [0, 1]$, it follows immediately that $w_{j,t,i} \le 1 \le \alpha_j \bar{W}_{u^*,j}^{\mathrm{virt}}(t)$ (establishing Part (2)) without requiring per-stream domination $W_{u,j,s} \le \widetilde{W}_{u,j,s}$ on the opposite stream during the pending-commit window.
  \item \textbf{Retirement-latched or exited ($j \in \mathcal{S}_t^{\mathrm{lat-}}$ or $j \notin \mathcal{S}_t$)}: The implementation skips the slot so $w_{j,t,i} = 0$, and $R_t$ increments by $1$ only upon initial five-day commitment (establishing Part (3)).
\end{itemize}
\end{proof}

\noindent\textbf{Why per-stream domination fails during pending commit ($3/4 \to 3/8$ illustrative path).} Omitting the minimum-step count for clarity, set $d=2$, $\lambda=1/2$, and $\alpha=0.95$ (single slot $\gamma_1=1$, threshold $2/0.95 \approx 2.1053$) with five scores $(Z_2, Z_3, Z_4, Z_5, Z_6) = (-1, +1, +1, +1, -1)$ (even stream receives $-1, +1, -1$; odd stream receives $+1, +1$). When step 5 settles at $t=7$, odd-stream wealth reaches $(3/2)^2 = 9/4 \ge 2/0.95$ and latches admission, freezing even-stream production wealth at $3/4$. At $t=8$, settling the pre-latch in-flight even-stream bet $Z_6=-1$ drops virtual even-stream wealth to $3/8 < 3/4$. Part (2) of Proposition \ref{prop:virtual} cleanly handles this interval via cross-stream virtual mean wealth: $(9/4 + 3/8)/2 = 21/16 > 20/19 = 1/\alpha_1$.

\subsection{Component-Wise Recursion, Limit Proof of Theorem \ref{thm:arl}, and 4-Stock Counterexample}
\label{app:proof_arl}

\begin{proof}[Proof of Theorem \ref{thm:arl}]
\textbf{Step 1 (Component-wise recursion and equal-weight averaging).} For each substream $s \in \{0, \dots, d-1\}$ and grid component $\lambda_g \in \Lambda \subset (0,1)$, initialize at index $-1$ with $R_{s,-1,g}^{\mathrm{SR}} = 0$, $D_{s,-1,g}^{\mathrm{CU}} = 1$, and $N_{s,-1} = 0$ (initial values do not trigger alarms; alarms require $N_{s,r} \ge 1$). Let $f_{s,r,g} := 1 + \lambda_g L_{s,r} \ge 0$. On eligible steps $\{A_{s,r} = 1\}$, update
\[
  R_{s,r,g}^{\mathrm{SR}} = \big(R_{s,r-1,g}^{\mathrm{SR}} + 1\big) f_{s,r,g}, \qquad
  D_{s,r,g}^{\mathrm{CU}} = \max\!\big(1,\, D_{s,r-1,g}^{\mathrm{CU}}\big) f_{s,r,g}, \qquad
  N_{s,r} = N_{s,r-1} + 1;
\]
on ineligible steps $\{A_{s,r} = 0\}$, all three freeze. Equal-weight grid averaging gives $R_{s,r}^{\mathrm{SR}} := |\Lambda|^{-1}\sum_{g \in \Lambda} R_{s,r,g}^{\mathrm{SR}}$ and $D_{s,r}^{\mathrm{CU}} := |\Lambda|^{-1}\sum_{g \in \Lambda} D_{s,r,g}^{\mathrm{CU}}$ (the nonlinear CUSUM recursion is applied per component, never to the averaged statistic). On $\{A_{s,r}=1\}$, since $\E[f_{s,r,g} \mid \mathcal{I}_{t_{s,r}}] \le 1$ and $\mathcal{F}_{s,r-1} \subseteq \mathcal{I}_{t_{s,r}}$,
\[
  \E\big[R_{s,r,g}^{\mathrm{SR}} - N_{s,r} \mid \mathcal{F}_{s,r-1}\big]
  \;\le\; \big(R_{s,r-1,g}^{\mathrm{SR}} + 1\big) - \big(N_{s,r-1} + 1\big) \;=\; R_{s,r-1,g}^{\mathrm{SR}} - N_{s,r-1},
\]
with equality on ineligible steps; averaging over $\Lambda$ confirms that $(R_{s,r}^{\mathrm{SR}} - N_{s,r})_{r \ge -1}$ is an $(\mathcal{F}_{s,r})$-supermartingale starting at $0$. Induction over effective steps $N_{s,r} \ge 1$ shows $0 \le D_{s,r,g}^{\mathrm{CU}} \le R_{s,r,g}^{\mathrm{SR}}$ (first effective step $D = f = R$; subsequently $\max(1, D) \le R + 1$), and averaging yields $0 \le D_{s,r}^{\mathrm{CU}} \le R_{s,r}^{\mathrm{SR}}$.

\textbf{Step 2 (Four alarm times and bounded stopping inequality).} Given $h = h(d, B_{\mathrm{ARL}})$, distinguish: (a) single-stream calendar alarm $T_{s,\mathrm{cal}}^{\mathrm{SR}} := \inf\{r \ge 0 : A_{s,r} = 1,\, R_{s,r}^{\mathrm{SR}} \ge h\}$; (b) single-stream effective alarm $T_{s,\mathrm{eff}}^{\mathrm{SR}} := N_{s, T_{s,\mathrm{cal}}^{\mathrm{SR}}}$; (c) cross-stream minimum effective alarm $T_{\mathrm{min,eff}}^{\mathrm{SR}} := \min_{0 \le s < d} T_{s,\mathrm{eff}}^{\mathrm{SR}}$; and (d) total system effective updates through the first calendar alarm inclusive $N_{\mathrm{tot,eff}}^{\mathrm{SR}}$ (all $+\infty$ on no alarm). Define $\sigma_{s,n} := \inf\{r \ge 0 : N_{s,r} \ge n\}$ and bounded stopping time $\nu_{n,K} := T_{s,\mathrm{cal}}^{\mathrm{SR}} \wedge \sigma_{s,n} \wedge K$ for integers $n, K \ge 1$. Optional stopping, nonnegativity $R_{s,\nu_{n,K}}^{\mathrm{SR}} \ge 0$, and $R_{s,\nu_{n,K}}^{\mathrm{SR}} \ge h$ on $\{T_{s,\mathrm{cal}}^{\mathrm{SR}} \le \sigma_{s,n} \wedge K\}$ give
\[
  h\,\Prob\!\big(T_{s,\mathrm{cal}}^{\mathrm{SR}} \le \sigma_{s,n} \wedge K\big)
  \;\le\; \E\big[R_{s,\nu_{n,K}}^{\mathrm{SR}}\big]
  \;\le\; \E\big[N_{s,\nu_{n,K}}\big]
  \;\le\; \E\big[\min(T_{s,\mathrm{eff}}^{\mathrm{SR}}, n)\big]
  \;\le\; n.
\]
Holding $n$ fixed and letting $K \to \infty$, events $\{T_{s,\mathrm{cal}}^{\mathrm{SR}} \le \sigma_{s,n} \wedge K\}$ increase monotonically to $\{T_{s,\mathrm{cal}}^{\mathrm{SR}} \le \sigma_{s,n}\} = \{T_{s,\mathrm{eff}}^{\mathrm{SR}} \le n\}$ (since alarms occur strictly on effective steps, $T_{s,\mathrm{eff}}^{\mathrm{SR}} \le n$ implies $\sigma_{s,n} < \infty$ and $T_{s,\mathrm{cal}}^{\mathrm{SR}} \le \sigma_{s,n}$). Continuity of probability from below (avoiding monotone convergence on the non-monotone sequence $R_{s,\nu_{n,K}}^{\mathrm{SR}}$) yields
\[
  h\,\Prob\!\big(T_{s,\mathrm{eff}}^{\mathrm{SR}} \le n\big) \;\le\; \E\big[\min(T_{s,\mathrm{eff}}^{\mathrm{SR}}, n)\big] \;\le\; n.
\]

\textbf{Step 3 (Case-by-case completion).}
\begin{enumerate}[leftmargin=1.8em,itemsep=1.5pt]
  \item \textbf{Case 1 ($d = 1$, $h = B_{\mathrm{ARL}} > 0$)}: Letting $n \to \infty$ in $h\,\Prob(T_{0,\mathrm{eff}}^{\mathrm{SR}} \le n) \le \E[\min(T_{0,\mathrm{eff}}^{\mathrm{SR}}, n)]$, the left side converges to $B_{\mathrm{ARL}}\,\Prob(T_{0,\mathrm{eff}}^{\mathrm{SR}} < \infty)$ by event continuity, while the right side converges to $\E[T_{0,\mathrm{eff}}^{\mathrm{SR}}]$ by monotone convergence on $\min(T_{0,\mathrm{eff}}^{\mathrm{SR}}, n) \uparrow T_{0,\mathrm{eff}}^{\mathrm{SR}}$. If $\Prob(T_{0,\mathrm{eff}}^{\mathrm{SR}} = +\infty) > 0$, then $\E[T_{0,\mathrm{eff}}^{\mathrm{SR}}] = +\infty \ge B_{\mathrm{ARL}}$; otherwise $\Prob(T_{0,\mathrm{eff}}^{\mathrm{SR}} < \infty) = 1$, giving $\E[T_{0,\mathrm{eff}}^{\mathrm{SR}}] \ge B_{\mathrm{ARL}}$.
  \item \textbf{Case 2 ($d \ge 2$, $0 < B_{\mathrm{ARL}} \le 1/2$)}: Here $h = 0$; since alarms require $N_{s,r} \ge 1$, $T_{s,\mathrm{eff}}^{\mathrm{SR}} \ge 1$ everywhere, so $\E[T_{\mathrm{min,eff}}^{\mathrm{SR}}] \ge 1 > 1/2 \ge B_{\mathrm{ARL}}$.
  \item \textbf{Case 3 ($d \ge 2$, $B_{\mathrm{ARL}} > 1/2$, $h = d(2B_{\mathrm{ARL}} - 1) > 0$)}: Without cross-stream independence, a union bound across $d$ streams gives $\Prob(T_{\mathrm{min,eff}}^{\mathrm{SR}} \le n) \le \min(1, d n / h)$. Setting $N^* = \lfloor h/d \rfloor$ and $\theta = h/d - N^* \in [0, 1)$, the tail-sum identity yields
  \[
    \E\big[T_{\mathrm{min,eff}}^{\mathrm{SR}}\big] \;=\; \sum_{n=0}^{\infty}\Prob\big(T_{\mathrm{min,eff}}^{\mathrm{SR}} > n\big)
    \;\ge\; \sum_{n=0}^{N^*}\!\left(1 - \frac{dn}{h}\right)
    \;=\; \frac{h/d + 1}{2} + \frac{\theta(1-\theta)}{2h/d} \;\ge\; \frac{h/d + 1}{2} \;=\; B_{\mathrm{ARL}}.
  \]
\end{enumerate}
Finally, $0 \le D_{s,r}^{\mathrm{CU}} \le R_{s,r}^{\mathrm{SR}}$ implies CUSUM alarms never precede SR path-wise, and $N_{\mathrm{tot,eff}}^{\mathrm{CUSUM}} \ge N_{\mathrm{tot,eff}}^{\mathrm{SR}} \ge T_{\mathrm{min,eff}}^{\mathrm{SR}}$, completing Eq.\ \eqref{eq:arl_bound}.
\end{proof}

\noindent\textbf{Four-stock i.i.d.\ scaled-clipping counterexample.} Consider i.i.d.\ draws over four stocks with fixed scores $q=(0.1,0.2,0.3,0.4)$, scale $c=1/2$, and one positive stock per period: with probability $1/4$ the highest-ranked stock is positive (raw $Z^{\mathrm{AUC}} = +1$, clipped decay score $L_{\mathrm{dec}} = \mathrm{clip}(-Z^{\mathrm{AUC}}/c, -1, 1) = -1$), and with probability $3/4$ the second-lowest stock is positive (raw $Z^{\mathrm{AUC}} = -1/3$, decay score $L_{\mathrm{dec}} = +2/3$). Although $\E[Z^{\mathrm{AUC}}] = \frac{1}{4}(+1) + \frac{3}{4}(-1/3) = 0$, clipping raises $\E[L_{\mathrm{dec}}] = \frac{1}{4}(-1) + \frac{3}{4}(2/3) = +0.25 > 0$. With $d=1$, $\lambda = 3/4$, and $B_{\mathrm{ARL}} = 1.4$, after $m \ge 0$ consecutive $-1$ draws ($f = 1/4$), $R_m^{\mathrm{SR}} = (1 - 4^{-m})/3 \in [0, 1/3)$; the first $+2/3$ draw ($f = 3/2$) jumps to $R' = 1.5(R_m^{\mathrm{SR}} + 1) \ge 1.5 \ge 1.4$, triggering alarm immediately at geometric mean time $4/3 < 1.4 = B_{\mathrm{ARL}}$.

\subsection{Scoring Proofs, Analytical Counterexamples, and Proofs of Theorems \ref{thm:calabs}--\ref{thm:shadow}}
\label{app:proof_fdr}

\noindent\textbf{I. Three-stock tied-rank analytical counterexample and zero-mean proof for absolute AUROC.} Fix $(\mathcal{I}_t, V_t)$, $q = (0.2, 0.8, 0.8)$, $c = 1/2$, and one positive stock ($n_1 = 1$) equiprobably at each of the three positions, with $g_c(z) = \mathrm{clip}(z/c, -1, 1)$. Table \ref{tab:tie_counterexample} shows that when stock 2 or 3 is positive, the two strict tie-broken rankings yield clipped scores $0$ and $+1$ (averaging $+1/2$), so Eq.\ \eqref{eq:abs_tie_avg} has exact conditional mean $0$; by contrast, taking midrank AUROC first and then clipping lifts both to $+1$, biasing the conditional mean to $+1/3 > 0$. Nonlinear clipping and tie averaging therefore do not commute.

\begin{table}[!htbp]
\centering
\caption{Three-Stock Tied-Rank Analytical Counterexample ($q=(0.2, 0.8, 0.8)$, $c=1/2$, $n_1=1$ Equiprobable Across Positions): Midrank-Then-Clip vs.\ Exact Tie-Broken Average Eq.\ \eqref{eq:abs_tie_avg}}
\label{tab:tie_counterexample}
\renewcommand{\arraystretch}{1.14}
\setlength{\tabcolsep}{7pt}
\footnotesize
\begin{tabular}{@{}l c c c c@{}}
\toprule
\textbf{Scoring Method} & \textbf{Stock 1 Pos.} & \textbf{Stock 2 Pos.} & \textbf{Stock 3 Pos.} & \textbf{Cond.\ Mean} \\
\midrule
Midrank AUC & $0$ & $3/4$ & $3/4$ & $1/2$ \\
\rowcolor{RowTint}
Linear skill $Z = 2\,\mathrm{AUC} - 1$ & $-1$ & $+1/2$ & $+1/2$ & $0$ \\
Midrank first, then $g_c(Z)$ (non-commuting) & $-1$ & $+1$ & $+1$ & $\mathbf{+1/3}$ \\
\rowcolor{RowHi}
Uniform tie-breaking first, then average $g_c$ (Eq.\ \ref{eq:abs_tie_avg}) & $-1$ & $+1/2$ & $+1/2$ & $\mathbf{0}$ \\
\bottomrule
\end{tabular}
\end{table}

\begin{proof}[Zero-mean proof for the four-branch absolute AUROC channel]
Condition on $(\mathcal{I}_t, V_t, n_1)$, which fixes $A_{j,t}$, $n$, frozen score $q$, scale $c_t > 0$, and tie-group sizes $m_g$. Assume binary labels $Y_t$ on $A_{j,t}$ are conditionally exchangeable (all $\binom{n}{n_1}$ subsets equally likely):
\begin{enumerate}[leftmargin=1.8em,itemsep=1.5pt]
  \item \emph{Degenerate cases} ($n < 2$, $n_1 \in \{0, n\}$, or all entries of $q$ tied): $Z_a^* = 0$ identically, giving conditional mean $0$.
  \item \emph{Untied and moderate-tie branches ($\sum_g \lfloor m_g^2/4 \rfloor \le 10{,}000$)}: Fix any strict order $\pi \in \Pi(q)$ ($|\Pi(q)| = 1$ when untied). The reversing involution $\widetilde{Y}_{\pi(k)} := Y_{\pi(n+1-k)}$ ($k=1,\dots,n$) preserves distribution under exchangeability while flipping every positive-negative pair, so Mann--Whitney count satisfies $U_\pi(\widetilde{Y}) = n_1 n_0 - U_\pi(Y)$ and $2\,\mathrm{AUC}_\pi(\widetilde{Y}) - 1 = -(2\,\mathrm{AUC}_\pi(Y) - 1)$. Oddness $g_{c_t}(-z) = -g_{c_t}(z)$ yields $\E[g_{c_t}(2\,\mathrm{AUC}_\pi(Y_t) - 1) \mid \mathcal{I}_t, V_t, n_1] = 0$. Averaging over the $(\mathcal{I}_t, V_t)$-measurable finite set $\Pi(q)$ gives $\E[Z_a^* \mid \mathcal{I}_t, V_t, n_1] = 0$.
  \item \emph{High-tie-complexity fallback ($\sum_g \lfloor m_g^2/4 \rfloor > 10{,}000$, $1 \le n_1 \le n-1$)}: Branch selection depends solely on $(\mathcal{I}_t, V_t)$-measurable $m_g$. Under exchangeability $\E[Y_{t,i} \mid \mathcal{I}_t, V_t, n_1] = n_1 / n$, and 0-based midranks satisfy $\sum_{i \in A_{j,t}} [2 r_i(q) - (n - 1)] = 0$, giving $\E[Z_{\mathrm{lin}} \mid \mathcal{I}_t, V_t, n_1] = \frac{1}{n_1 n_0} \cdot \frac{n_1}{n} \sum_i [2 r_i(q) - (n-1)] = 0$.
\end{enumerate}
Applying the tower property over $(n_1, V_t)$ back to $\mathcal{I}_t$ yields conditional mean $0$ across all real-valued branches. In finite precision, the untied branch applies odd-symmetric rounding/clipping, while the moderate-tie rational average and linear fallback floor conservatively toward $-\infty$ above $-1$, giving $\E[Z_{a,j,t}^{\mathrm{eff}} \mid \mathcal{I}_t] \le 0$ everywhere.
\end{proof}

\noindent\textbf{II. Proof of Lemma \ref{lem:cmp_rank} and 4-stock discriminating example.}
\begin{proof}[Proof of Lemma \ref{lem:cmp_rank}]
When $n < 2$, $\max_i |q_{t,i}^{\mathrm{raw}} - p_{t,i}^{\mathrm{raw}}| \le 10^{-12}$, or $\bm{\delta} = \mathbf{0}$, $Z_c = 0$ by definition. Otherwise, 0-based midranks satisfy $\sum_{i \in A_{j,t}} r_i(p) = n(n-1)/2$, hence $\sum_i a_i(p) = 0$ and $\sum_i \delta_i = 0$. From $\sum_i (\delta_i^+ - \delta_i^-) = 0$ follows $\sum_i \delta_i^- = \frac{1}{2}\sum_i |\delta_i|$, so for every $Y_t \in [0, 1]^n$,
\[
  \Delta R \;=\; \frac{2\sum_i Y_{t,i}\delta_i}{n(n-1)} \;\ge\; -\frac{2\sum_i \delta_i^-}{n(n-1)} \;=\; -\frac{\sum_i |\delta_i|}{n(n-1)} \;=\; -B_- \;\ge\; -D,
\]
proving $Z_c = \Delta R / D \ge -1$. Next, $D = \max\{10^{-4}, B_-\}$ depends solely on pre-decision frozen $(q_t^{\mathrm{raw}}, p_t^{\mathrm{raw}})$ and $V_t$. Under conditional label exchangeability given $(\mathcal{I}_t, V_t)$, all stocks share equal conditional mean $\bar{\mu}$, yielding $\E[\Delta R \mid \mathcal{I}_t, V_t] = \frac{2\bar{\mu}}{n(n-1)}\sum_i \delta_i = 0$. Upward denominator rounding, downward ratio rounding, and the tower property yield $\E[Z_{c,j,t}^{\mathrm{eff}} \mid \mathcal{I}_t] \le 0$.
\end{proof}

\noindent\emph{Four-stock analytical example separating $\mathcal{H}_0^c$ from mean AUC difference}: Set $n=4$ and $\bm{\delta} = (-2, 2, 0, 0)$; with probability $4/7$ let $Y=(0,1,1,0)$, and with probability $3/7$ let $Y=(1,0,0,0)$. Child-minus-parent $2\Delta\mathrm{AUC}$ equals $+1/2$ and $-2/3$ in the two states (expectation $\frac{4}{7}(\frac{1}{2}) + \frac{3}{7}(-\frac{2}{3}) = 0$), whereas Eq.\ \eqref{eq:dual_rank} has $B_- = 1/3$ and standardized scores $+1$ and $-1$, giving expectation $+1/7 > 0$.

\noindent\textbf{III. Proofs of Theorems \ref{thm:calabs}, \ref{thm:caliut}, and \ref{thm:shadow} under the birth filtration $\mathcal{B}_b$.}
\begin{proof}[Proof of Theorems \ref{thm:calabs} and \ref{thm:caliut}]
Let $H_j := \ind\{j \in \mathcal{H}_0^{\mathrm{mode}}\}$ and let $u^*(j)$ be the birth-measurable persistent null channel ($a$ under \code{CalAbs}; $u^*(j) \in \{a, c\}$ under \code{CalIUT}). For each birth decision clock $b \ge 0$, $\{b_j = b\} \in \mathcal{B}_b$, and the disjoint union satisfies $\{b_j \le T\} = \bigsqcup_{b=0}^T \{b_j = b\} \in \mathcal{B}_T$. On $\{b_j = b\}$, $H_j, u^*(j), R_{b_j}^-$, and $\alpha_j$ are $\mathcal{B}_b$-measurable; if $\alpha_j = 0$, formal admission is disallowed so $D_j(T) = 0$.

For $\alpha_j > 0$ and each substream $s \in \{0, \dots, d-1\}$, let $r_{s,0}(b) := \min\{r \ge 0 : t_{s,r} \ge b\}$ be the first post-birth betting step on stream $s$, initialized at $\widetilde{W}_{u^*,j,s,r_{s,0}(b)-1} \equiv 1$. At that initial post-birth step, combining birth information with the stream's prior settled filtration preserves nesting:
\[
  \mathcal{B}_b \vee \mathcal{F}_{s, r_{s,0}(b)-1} \;\subseteq\; \mathcal{I}_{t_{s, r_{s,0}(b)}} \;\subseteq\; \mathcal{F}_{s, r_{s,0}(b)};
\]
subsequent steps follow Eq.\ \eqref{eq:filtration} along $(\mathcal{F}_{s,r})_{r \ge r_{s,0}(b)}$, so conditioning on $\mathcal{B}_b$ via the tower property shows that $\widetilde{W}_{u^*,j,s,\cdot}$ is a nonnegative supermartingale starting at $1$ given $\mathcal{B}_b$. Regardless of the 8-step minimum count or five-day commitment delay, formal promotion $\{D_j(T) = 1\}$ implies that slot $j$ crossed $d/\alpha_j$ on some substream $s$ while unlatched prior to $T$ (under \code{CalIUT}, both channels cross simultaneously on the same stream and step, so channel $u^*(j)$ crosses on that stream). By Proposition \ref{prop:virtual}(4), conditional Ville's inequality per stream, and a union bound over $d$ streams:
\[
  \E\big[H_j D_j(T) \mid \mathcal{B}_b\big]
  \;\le\; H_j \sum_{s=0}^{d-1}\Prob\!\left(\sup_{r \ge r_{s,0}(b):\, t_{s,r}+d \le T} \widetilde{W}_{u^*,j,s,r} \ge \frac{d}{\alpha_j} \,\Big|\, \mathcal{B}_b\right)
  \;\le\; H_j \sum_{s=0}^{d-1}\frac{\alpha_j}{d} \;\le\; H_j \alpha_j \;\le\; \alpha\gamma_j(1 + R_{b_j}^-).
\]
Because $R_t$ is nondecreasing and each slot contributes at most once, \textbf{strictly on $\{D_j(t) = 1\}$} ($0 \le t \le T$) we have $b_j \le t \le T$, $D_j(t) \le D_j(T)$, and $\max(1, R_t) \ge 1 + R_{b_j}^-$, giving the path-wise bound
\[
  \sup_{0 \le t \le T}\mathrm{FDP}_t \;=\; \sup_{0 \le t \le T}\frac{\sum_j H_j D_j(t)}{\max(1, R_t)} \;\le\; \sum_{j \ge 1}\sum_{b=0}^{T} \ind\{b_j = b\}\,\frac{H_j D_j(T)}{1 + R_{b_j}^-}.
\]
Applying the tower property on $\{b_j = b\} \in \mathcal{B}_b$, summing, and using $\sum_{j \ge 1} \gamma_j \le 1$ yields $\E[\sup_{0 \le t \le T}\mathrm{FDP}_t] \le \alpha$; letting $T \to \infty$ by monotone convergence gives $\E[\mathrm{FDP}_T] \le \sup_{t \ge 0}\E[\mathrm{FDP}_t] \le \E[\sup_{t \ge 0}\mathrm{FDP}_t] \le \alpha$.
\end{proof}

\begin{proof}[Proof of Theorem \ref{thm:shadow}]
Fix a pre-specified time $t \ge 0$ and stock $i$, reusing the same birth filtration chain $(\mathcal{B}_b)_{b \ge 0}$. Set $H_j^{\mathrm{sh}} := \ind\{j \in \mathcal{N}_0\}$ with birth-measurable null channel $u^*(j)$. Only slots with $b_j \le t$ and $j \in \mathcal{S}_t^{\mathrm{act}} \cup \mathcal{S}_t^{\mathrm{lat+}}$ receive positive shadow weights (retired-latched or exited slots have $w_{j,t,i} = 0$):
\begin{itemize}[leftmargin=1.8em,itemsep=1.5pt]
  \item If $j \in \mathcal{S}_t^{\mathrm{act}}$, per-stock normalization yields $w_{j,t,i} \le c_{j,t} \le \alpha_j \bar{W}_j(t)$ ($\bar{W}_{a,j}$ under \code{CalAbs}; $\min\{\bar{W}_{a,j}, \bar{W}_{c,j}\} \le \bar{W}_{u^*,j}$ under dual-channel \code{CalIUT}), and Proposition \ref{prop:virtual}(1) gives $w_{j,t,i} \le \alpha_j \bar{W}_{u^*,j}^{\mathrm{virt}}(t)$.
  \item If $j \in \mathcal{S}_t^{\mathrm{lat+}}$, Proposition \ref{prop:virtual}(2) directly yields $w_{j,t,i} \le 1 \le \alpha_j \bar{W}_{u^*,j}^{\mathrm{virt}}(t)$.
\end{itemize}
Combining both phases on $\{b_j = b\}$ ($0 \le b \le t$), using $1 + R_t \ge 1 + R_{b_j}^-$ and $\alpha_j \le \alpha\gamma_j(1 + R_{b_j}^-)$, we obtain path-wise
\[
  \frac{\sum_{j \in \mathcal{N}_0 \cap \mathcal{S}_t} w_{j,t,i}}{1 + R_t}
  \;\le\; \sum_{j \ge 1}\sum_{b=0}^{t} \ind\{b_j = b\}\, H_j^{\mathrm{sh}}\,\alpha\gamma_j\cdot\frac{1}{d}\sum_{s=0}^{d-1}\widetilde{W}_{u^*,j,s}(t).
\]
At the pre-specified fixed time $t$, every substream $s$ satisfies $\E[\widetilde{W}_{u^*,j,s}(t) \mid \mathcal{B}_b] \le 1$ (retaining unit wealth $1$ if $t$ precedes stream $s$'s first post-birth settlement), so the cross-stream mean has conditional expectation $\le 1$. Taking expectations and applying $\sum_{j \ge 1}\gamma_j \le 1$ proves Eq.\ \eqref{eq:shadow_bound}.
\end{proof}

\noindent\textbf{Three supplementary analytical counterexamples.} (1) \emph{Exchangeable-label Brier counterexample}: two stocks with equal returns give all-zero labels $Y=(0,0)$; parent forecasts $(0.5,0.5)$ and child forecasts $(0.4,0.4)$ reduce Brier loss from $0.25$ to $0.16$, yielding standardized score $\approx +0.8182 > 0$. (2) \emph{Informative missingness counterexample}: two stocks with forecasts $(0.4,0.6)$ have equiprobable latent returns $(-1\%,+1\%)$ and $(+1\%,-1\%)$ (complete-section mean $0$); if stock 2 is suspended and missing next-day open whenever its return is negative, then at $\lambda=0.9$ observed next-step wealth takes values $\{1.9, 1.0\}$ with expectation $1.45 > 1$. (3) \emph{Omitted-survival-indicator $1.125$ selection counterexample}: with $d=2$, fair scores $Z_0 = -Z_1 \in \{-1,+1\}$ (equiprobable), and $\lambda=1/2$, stream $0$ settles first; if $Z_0=+1$, stream $0$ hits $1.5$ and exits while stream $1$ stays at $1.0$ (mean $1.25$), whereas if $Z_0=-1$, stream $0$ drops to $0.5$ and stream $1$ settles to $1.5$ (mean $1.0$); ignoring exit status inflates expected mean wealth to $(1.25+1.0)/2 = 1.125 > 1$.

\subsection{Proofs of Lemma \ref{lem:mixability} and Theorem \ref{thm:regret} (Closed-Form \code{CountBound})}
\label{app:proof_thm3}

\begin{proof}[Proof of Lemma \ref{lem:mixability} and Theorem \ref{thm:regret}]
\textbf{Lemma \ref{lem:mixability}.} Because $p_{k,v}^{\mathrm{cal}}(x_i) \in [0, 1]$ and $W_i > 0$, both $p_{\mathrm{active},k}(x_i)$ and sleeping completion $\tilde{p}_{k,v}(x_i)$ lie in $[0, 1]$ with $\sum_v w_{k,v}\tilde{p}_{k,v}(x_i) = p_{\mathrm{active},k}(x_i)$. For $0 < \mu \le 1/2$ and $y \in [0, 1]$, $f(z) = e^{-\mu(z-y)^2}$ satisfies $f''(z) = 2\mu f(z)[2\mu(z-y)^2 - 1] \le 0$ on $[0, 1]$; concavity and Jensen's inequality give $(p_{\mathrm{active},k}(x_i) - y)^2 \le -\frac{1}{\mu}\ln(\sum_v w_{k,v} e^{-\mu(\tilde{p}_{k,v}(x_i)-y)^2})$. Applying Jensen's inequality a second time across the cross-section via convexity of $\psi(\mathbf{u}) = \ln(\sum_v w_{k,v} e^{u_v})$ yields $\ell_k(p_{\mathrm{active},k}) \le \tilde{\ell}_{k,v} + \frac{1}{\mu}\ln(\tilde{w}_{k,v}/w_{k,v})$.

\textbf{Theorem \ref{thm:regret}.} Partition a legal comparator trajectory $(i_0, \dots, i_{T-1})$ modulo $d$ across nonempty substreams $s \in \mathcal{S}_+$ ($T_s \ge 1$ settled steps indexed $r = 0, \dots, T_s - 1$, comparator $i_{s,r}$). Summing Lemma \ref{lem:mixability} and telescoping log-weight ratios gives
\[
  \sum_{k=0}^{T-1}\big[\ell_k(p_{\mathrm{active},k}) - \tilde{\ell}_{k,i_k}\big]
  \;\le\; \frac{1}{\mu}\sum_{s \in \mathcal{S}_+}\left[\ln\frac{1}{w_{0,s}} + \sum_{r=1}^{T_s-1}\ln\frac{\tilde{w}_{r-1,i_{s,r-1}}^{(s)}}{w_{r,i_{s,r}}^{(s)}} + \ln\tilde{w}_{T_s-1,i_{s,T_s-1}}^{(s)}\right]
  \;=\; \mathrm{TeleFinal},
\]
where $w_{0,s} > 0$ is the first comparator's pre-forecast weight. Since $\tilde{w}_{T_s-1, i_{s,T_s-1}}^{(s)} \in (0, 1]$, dropping the nonpositive terminal log yields $\mathrm{TeleFinal} \le \mathrm{TelePre}$.

Between posterior update $r-1$ and pre-forecast $r$, substream $s$ applies Fixed-Share mixing $w_{r,v}^{\mathrm{FS}} = (1-\beta)\tilde{w}_{r-1,v}^{(s)} + \beta / K_{r-1}$ ($K_{r-1} \le K_{\max}$), followed by zero or more logged topological synchronization operations, each with an explicit \textbf{weight-preservation lower bound}:
\begin{enumerate}[leftmargin=1.8em,itemsep=1.5pt]
  \item \emph{Hibernation removal and survivor renormalization}: Removing a hibernated node multiplies every surviving active weight by a normalization factor $\ge 1$ (negative-log cost $\le 0$).
  \item \emph{Ancestor borrowing (recipient entry and donor dilution)}: When a new node borrows fraction $\eta$ from a donor, the recipient receives at least $\eta w_p$ (cost $\ln\frac{1}{\eta}$), while the donor retains \textbf{at least fraction $1-\eta$} of its weight (cost at most $\ln\frac{1}{1-\eta}$).
  \item \emph{Uniform weak-ancestor insertion}: Inserting a node uniformly into a pool reaching size $m$ dilutes no existing member if $m=1$; for $m \ge 2$, the inserted node receives weight $1/m \ge 1/K_{\max} \ge \beta/K_{\max}$, while every existing member retains \textbf{at least fraction $\frac{m-1}{m}$} (cost at most $\ln\frac{m}{m-1}$).
\end{enumerate}

Tracing weight ancestry backward from $i_{s,r}$ across all inter-step synchronizations (encountering $e_{s,r}$ recipient borrowing edges, each scaling by $\eta$), every other donor event preserves at least $1-\eta$ and every size-$m \ge 2$ uniform insertion preserves at least $(m-1)/m$. Depending on the traced origin, $w_{r, i_{s,r}}^{(s)} / \tilde{w}_{r-1, i_{s,r-1}}^{(s)}$ satisfies one of two lower bounds:
\begin{itemize}[leftmargin=1.8em,itemsep=1.5pt]
  \item \textbf{Lineage stay} (backward trace reaches Fixed-Share origin $a_0 = i_{s,r-1}$ unbroken by uniform insertion): $w_{r,a_0}^{\mathrm{FS}} \ge (1-\beta)\tilde{w}_{r-1, i_{s,r-1}}^{(s)}$ yields retention factor $(1-\beta)$ and cost $\ln\frac{1}{1-\beta}$.
  \item \textbf{Effective switch} (defined by weight ancestry rather than label identity): Reaching a different Fixed-Share origin $a_0 \ne i_{s,r-1}$ gives $w_{r,a_0}^{\mathrm{FS}} \ge \beta/K_{r-1} \ge \beta/K_{\max}$ (with $\tilde{w}_{r-1,i_{s,r-1}}^{(s)} \le 1$); encountering a fresh uniform-insertion origin uses its direct weight $1/m \ge 1/K_{\max} \ge \beta/K_{\max}$ without fabricating a prior donor. Both incur cost at most $\ln\frac{K_{\max}}{\beta}$.
\end{itemize}
Summing negative-log bounds over steps---with $S_s^{\mathrm{eff}}$ effective switches ($T_s - 1 - S_s^{\mathrm{eff}}$ stays), $E_s = \sum_{r=1}^{T_s-1} e_{s,r}$ recipient entry edges, $D_s^{\mathrm{don}} \ge E_s$ total donor events (making $D_s^{\mathrm{don}} - E_s$ a conservative upper bound on remaining donor dilutions), and $c_{s,m}$ uniform insertions at size $m \ge 2$ ($U_s = \sum_{m \ge 2} c_{s,m}\ln\frac{m}{m-1}$)---proves $\mathrm{TelePre} \le \mathrm{CountBound}$ and yields Eq.\ \eqref{eq:countbound_closed}.
\end{proof}

% ==================== Appendix C ====================
\section{Finite-Precision Implementation Contracts and American Put LCP Audit}
\label{app:numerics}

This appendix documents the finite-precision arithmetic contracts, trajectory certificate tolerances, and numerical American put LCP verification details of the frozen implementation:
\begin{enumerate}[leftmargin=2em,itemsep=2pt]
  \item \textbf{Finite-budget rational rounding, dyadic wealth, and conservative \code{dual\_rank} rounding}: For $q=1$, Eq.\ \eqref{eq:finite_telescoping} is computed in exact rationals $\mathbb{Q}$ and floored toward $-\infty$ into IEEE-754 binary64, so every slot $1 \le j \le 120$ never exceeds its analytical value, the exact rational sum is $\frac{2305843009213693769}{2305843009213693952} \le 1$, and all slots $j \ge 121$ are identically $0.0$. E-process wealth is tracked as canonical dyadic pairs $(m, e) \in (\{0\}\cup[0.5, 1.0)) \times \mathbb{Z}$ with downward-rounded multiplication \cite{dekker1971,higham2002}; Eq.\ \eqref{eq:dual_rank} rounds denominator $D$ upward and ratio $\Delta R / D_{\mathrm{impl}}$ downward, preserving $Z_{c,\mathrm{impl}} \ge -1$ and conservative conditional expectation.
  \item \textbf{Grouped trajectory certificate tolerances for Theorem \ref{thm:regret} and tiny-weight rational fallback}: The real-arithmetic regret theorem (Eq.\ \ref{eq:countbound_closed}), finite-precision certificate tolerances, and audited trajectories are reported separately. Across all ten engines over 514 settled five-day epochs (comparing $p_{\mathrm{active}}$ against fixed root \code{N0}), all trajectory certificates pass with grouped per-row certificate tolerances (6/2/2 arms: 6 short-budget/joint arms, 2 CSI 300 \code{CalAbs} arms, 2 CSI 500 \code{CalAbs} arms) of approximately $2.22\times 10^{-16}$, $4.44\times 10^{-16}$, and $3.33\times 10^{-15}$ (exact maximum tolerance $3.3306690738754803\times 10^{-15}$, uniformly $< 3.34\times 10^{-15}$). Whenever any covering active weight satisfies $w < 2^{-960}$, the weighted average is computed in exact rationals before rounding once to binary64 (the $0.5\text{ ULP}$ round-to-nearest bound applies strictly to that conversion, with subsequent probability clipping checked separately). Without rational fallback, taking minimum positive subnormal $u = 2^{-1074}$, weights $(2u, u)$, and predictions $(0.5, 0.5)$ produces $1/3$ under naive binary64 multiply-add vs.\ exact mean $1/2$ (deviation $1/6$).
  \item \textbf{American put LCP discretization, conditional PSOR, and 3D surface audit}: In log-spot coordinate $y = \ln x$ with drift $\mu = r_{\mathrm{eff}} - q - \frac{1}{2}\sigma^2$, the PDE uses second-order central differencing by default and switches locally to first-order upwinding in low-volatility convection-dominated cells to preserve the M-matrix property; time stepping applies 2 Rannacher implicit Euler half-steps \cite{rannacher1984} followed by Crank--Nicolson. Single-point queries run Brennan--Schwartz tridiagonal projection \cite{brennan1977} and invoke conditional PSOR polishing (2 sweeps, $\omega = 1.25$) only when the discrete complementarity residual exceeds $10^{-12}$. Batch 3D surface construction ($[11\times 14\times 10] = 1{,}540$ nodes, build time $5.23\text{ s}$) uses vectorized tridiagonal projection and trilinear interpolation over truncated $(\sqrt{\tau}, \sigma, \ln r_{\mathrm{eff}})$ coordinates (8-point interior max diff $1.96\times 10^{-3}$; 6-point low-vol corner max diff $2.94\times 10^{-4}$). Table \ref{tab:solver_audit} details the 6-case separated audit and $+100$ negative sensitivity control, and Table \ref{tab:dev_tiers} details 2018--2020 four-tier frontier selection.
\end{enumerate}

\begin{table}[!htbp]
\centering
\caption{Six-Case Single-Point American Put Free-Boundary Solver Audit (Separated Price, Boundary, Delta, Smooth-Pasting, and LCP Residuals vs.\ Independent CRR 600/1200) and $+100$ Negative Sensitivity Control}
\label{tab:solver_audit}
\renewcommand{\arraystretch}{1.15}
\setlength{\tabcolsep}{1.7pt}
\footnotesize
\begin{tabular}{@{}l c r c | r r r r r@{}}
\toprule
\textbf{Benchmark Case} & \textbf{$\tau/\sigma/r_{\mathrm{eff}}/q$} & \textbf{$b_\infty$} & \textbf{PDE / CRR $b^*$} & \textbf{Price} & \textbf{Bdy} & \textbf{Delta} & \textbf{Paste} & \textbf{LCP} \\
\midrule
Short Calm (5d) & 0.0198/0.20/0.03/0.005 & 0.5756 & 0.9379/0.9378 & $1.12\times 10^{-5}$ & $1.19\times 10^{-4}$ & $1.46\times 10^{-4}$ & $2.17\times 10^{-3}$ & $1.39\times 10^{-17}$ \\
\rowcolor{RowTint}Mid-Cycle Mid-Vol (10d) & 0.0397/0.30/0.04/0.005 & 0.4560 & 0.8791/0.8791 & $9.53\times 10^{-6}$ & $6.40\times 10^{-5}$ & $4.55\times 10^{-5}$ & $2.57\times 10^{-3}$ & $5.55\times 10^{-17}$ \\
Stock High-Vol (15d) & 0.0595/0.45/0.05/0.005 & 0.3233 & 0.7933/0.7925 & $2.41\times 10^{-5}$ & $7.60\times 10^{-4}$ & $6.57\times 10^{-5}$ & $2.70\times 10^{-3}$ & $1.39\times 10^{-16}$ \\
\rowcolor{RowTint}Stress High-Rate (10d) & 0.0397/0.40/0.18/0.005 & 0.6882 & 0.8815/0.8817 & $1.14\times 10^{-5}$ & $1.87\times 10^{-4}$ & $1.60\times 10^{-4}$ & $2.11\times 10^{-3}$ & $6.94\times 10^{-17}$ \\
Monthly Low-Vol (30d) & 0.1190/0.15/0.03/0.000 & 0.7273 & 0.9166/0.9159 & $1.59\times 10^{-5}$ & $6.67\times 10^{-4}$ & $8.81\times 10^{-5}$ & $4.00\times 10^{-4}$ & $4.16\times 10^{-17}$ \\
\rowcolor{RowTint}Quarterly Div. (63d) & 0.2500/0.35/0.08/0.010 & 0.5488 & 0.7711/0.7717 & $2.22\times 10^{-5}$ & $6.60\times 10^{-4}$ & $1.79\times 10^{-4}$ & $4.43\times 10^{-3}$ & $3.05\times 10^{-16}$ \\
\midrule
\rowcolor{RowHi}\textbf{6-Case Max} & \multicolumn{3}{l|}{Bounds, monotonicity, convexity, stiffness: PASS} & \textbf{$2.41\times 10^{-5}$} & \textbf{$7.60\times 10^{-4}$} & \textbf{$1.79\times 10^{-4}$} & \textbf{$4.43\times 10^{-3}$} & \textbf{$3.05\times 10^{-16}$} \\\\
\rowcolor{CrimsonBg}\textbf{$+100$ Neg.\ Ctrl} & \multicolumn{3}{l|}{Injected $+100$ ref.\ perturbation rejection} & 100.00 & 100.00 & \multicolumn{3}{c}{\textbf{Rejected (all\_passed=False)}} \\\\
\bottomrule
\end{tabular}
\tblnote{Note: Reports separated single-point solver discrepancies across six representative parameter sets against an independent Cox--Ross--Rubinstein binomial tree benchmark ($N=600/1200$ Richardson extrapolation); for the zero-dividend case (Monthly Low-Vol, $q=0$), the analytical upper bound is $1$.}
\end{table}

\begin{table}[!htbp]
\centering
\caption{2018--2020 Development-Period Four-Tier Tail-Risk Frontier Parameters and Selection Results under Eq.\ \eqref{eq:j_dev}}
\label{tab:dev_tiers}
\renewcommand{\arraystretch}{1.15}
\setlength{\tabcolsep}{1.4pt}
\footnotesize
\begin{tabular}{@{}l c r c r r r r c@{}}
\toprule
\textbf{Tier} & \textbf{Stock; Market Params} & \textbf{$J_{\mathrm{Dev}}$} & \textbf{Pool} & \textbf{Dev SR(MDD)} & \textbf{21--25 SR(MDD)} & \textbf{2026 SR(MDD)} & \textbf{Full SR(MDD)} & \textbf{Ex/Em} \\
\midrule
 &  &  & 300 & +0.2089(27.8\%) & $-$0.0587(37.4\%) & $-$0.0149(9.0\%) & +0.0782(37.4\%) & 240/237d \\
\multirow{-2}{*}{Tier 0 (Tight)} & \multirow{-2}{*}{4.0\%/15d; 3.5\%/28\%} & \multirow{-2}{*}{$-$0.3344} & 500 & $-$0.4140(45.4\%) & +0.2481(23.4\%) & $-$0.1561(12.6\%) & $-$0.0501(45.4\%) & 222/216d \\
\midrule
\rowcolor{RowTint} &  &  & 300 & +0.3744(26.1\%) & +0.4004(38.1\%) & +0.8042(7.4\%) & +0.4337(38.1\%) & 130/32d \\
\rowcolor{RowTint}\multirow{-2}{*}{Tier 1 (Mod.)} & \multirow{-2}{*}{7.5\%/18d; 7.0\%/36\%} & \multirow{-2}{*}{+0.0325} & 500 & $-$0.0163(38.6\%) & +0.2608(25.1\%) & $-$0.3099(12.6\%) & +0.1096(38.6\%) & 143/42d \\
\midrule
\rowcolor{RowHi} &  &  & 300 & +0.7262(20.3\%) & +0.4195(33.1\%) & +1.1556(7.2\%) & +0.6036(33.1\%) & 70/0d \\
\rowcolor{RowHi}\multirow{-2}{*}{\textbf{Tier 2 (Deep, Sel.)}} & \multirow{-2}{*}{10.5\%/20d; 9.5\%/44\%} & \multirow{-2}{*}{\textbf{+0.2442}} & 500 & +0.0347(38.6\%) & +0.3033(25.9\%) & $-$0.0775(11.9\%) & +0.1724(38.6\%) & 79/19d \\
\midrule
\rowcolor{RowTint} &  &  & 300 & +0.5364(18.8\%) & +0.5062(31.7\%) & +0.8606(8.1\%) & +0.5568(31.7\%) & 47/0d \\
\rowcolor{RowTint}\multirow{-2}{*}{Tier 3 (Circuit)} & \multirow{-2}{*}{13.5\%/20d; 12.0\%/52\%} & \multirow{-2}{*}{+0.1709} & 500 & +0.0750(38.5\%) & +0.3678(25.3\%) & +0.3844(11.5\%) & +0.2583(38.5\%) & 52/0d \\
\bottomrule
\end{tabular}
\tblnote{Note: Among candidate tiers generating at least one forced-exit date record or target empty day across the two pools in the 2018--2020 development period, selection maximizes the recorded four-decimal objective $J_{\mathrm{Dev}}$: Tier 2 attains $+0.2442$ vs.\ $+0.1709$ for Tier 3 (difference $0.0733$). Parenthesized MDD values are shown to one decimal place here (two-decimal exact figures in Appendix Tables \ref{tab:csi300_risk} and \ref{tab:csi500_risk}); all four tiers share a 5-day minimum empty cycle and 5-day single-stock re-entry cooldown.}
\end{table}

% ==================== Appendix D ====================
\clearpage
\section{Supplementary Empirical Data Tables}
\label{app:tables}

This appendix compiles the full empirical tables referenced in Sections \ref{sec:experiments}--\ref{sec:option_risk} (splitting full strategy performance into windowed return/Sharpe tables and drawdown/rank tables to maintain full readability without compression):
\begin{itemize}[leftmargin=2em,itemsep=1.5pt]
  \item \textbf{Tables \ref{tab:csi300_main}--\ref{tab:csi500_risk}}: Windowed geometric annualized net return, Net Sharpe (including 2026 dual fee schedules), MDD, Calmar ratio, and four-decimal tied ranks across all 16 CSI 300 and 16 CSI 500 strategies;
  \item \textbf{Tables \ref{tab:app_exec_csi300}--\ref{tab:app_exec_csi500}}: Cross-sectional RankIC (Equal-Weight displayed as N/A), daily turnover, cash share, forced stock exits, target/zero-holding empty days, entry channels, fine-grid rechecks, and risk-advisor calls across all 32 arms;
  \item \textbf{Tables \ref{tab:attribution_core} and \ref{tab:app_attr_csi300}--\ref{tab:app_attr_csi500}}: Sequential three-setting version comparisons (Setting I $\to$ Setting II [main tables] $\to$ Setting III);
  \item \textbf{Tables \ref{tab:app_bootstrap_full}--\ref{tab:app_bootstrap_csi500}}: Complete 60-contrast paired 10-day circular block bootstrap and within-family Holm adjustment tables across both pools and three windows;
  \item \textbf{Table \ref{tab:app_promoted_nodes}}: Parent lineage, raw predicate, branch direction, and effective complemented macro coverage of representative formally promoted nodes under \code{CalAbs}.
\end{itemize}

\noindent\textbf{Background note (cross-version leaf-model historical memory cap).} In earlier cross-version records sharing the leaf-model base, configuration \code{G2b\_v17\_12k\_Truncated} recorded 2026 five-day RankIC of $0.00054$ on CSI 300 and $-0.00042$ on CSI 500 (archived \code{v17.2\_CalIUT\_Sealed} recorded $0.00055$ on CSI 300), whereas \code{G2b\_v18\_Anchored\_240k} recorded $0.06073$ and $0.07393$.

\begin{table}[!htbp]
\centering
\caption{CSI 300 Windowed Geometric Annualized Net Return and Net Sharpe Ratio Across All 16 Strategies (Including 2026 Dual Fee Schedules, 2018--2026)}
\label{tab:csi300_main}
\renewcommand{\arraystretch}{1.13}
\setlength{\tabcolsep}{1.8pt}
\footnotesize
\begin{tabular}{@{}l r r r r r r r r r@{}}
\toprule
\multirow{2}{*}{\textbf{Strategy}} & \multicolumn{2}{c}{\textbf{Dev (18--20)}} & \multicolumn{2}{c}{\textbf{Eval (21--25)}} & \multicolumn{3}{c}{\textbf{2026 Revealed}} & \multicolumn{2}{c}{\textbf{Full (18--26)}} \\
\cmidrule(lr){2-3}\cmidrule(lr){4-5}\cmidrule(lr){6-8}\cmidrule(lr){9-10}
 & \textbf{Ann.} & \textbf{SR} & \textbf{Ann.} & \textbf{SR} & \textbf{Ann.} & \textbf{Base SR} & \textbf{Low-Fee} & \textbf{Ann.} & \textbf{SR} \\
\midrule
\rowcolor{RowHi}\textbf{Short-Budget Baseline} & +10.62\% & +0.6132 & +7.78\% & +0.5228 & +10.36\% & +0.8901 & +0.9047 & +9.32\% & +0.5956 \\
\rowcolor{RowTint}Legacy Tight (Tier 0) & +2.17\% & +0.2089 & $-$1.87\% & $-$0.0587 & $-$0.73\% & $-$0.0149 & +0.0170 & $-$0.02\% & +0.0782 \\
CART Deep-Tail (Stock) & +13.25\% & +0.7262 & +5.84\% & +0.4195 & +14.00\% & +1.1556 & +1.1736 & +9.48\% & +0.6036 \\
\rowcolor{RowTint}CART Deep-Tail (Full) & +13.25\% & +0.7262 & +5.84\% & +0.4195 & +14.00\% & +1.1556 & +1.1736 & +9.48\% & +0.6036 \\
BalancedIUT-CART & +10.62\% & +0.6132 & +7.78\% & +0.5228 & +10.36\% & +0.8901 & +0.9047 & +9.32\% & +0.5956 \\
\rowcolor{RowTint}BalancedIUT-LLM & +10.62\% & +0.6132 & +7.78\% & +0.5225 & +10.33\% & +0.8865 & +0.9016 & +9.32\% & +0.5952 \\
BalIUT-LLM Deep-Tail (No Adv.) & +12.11\% & +0.6704 & +6.64\% & +0.4662 & +12.48\% & +1.0701 & +1.0891 & +9.41\% & +0.6002 \\
\rowcolor{RowTint}BalIUT-LLM Deep-Tail (Adv.) & +12.27\% & +0.6773 & +5.32\% & +0.3925 & +8.94\% & +0.7942 & +0.8194 & +8.34\% & +0.5446 \\
\rowcolor{RowHi}\textbf{CalAbs-CART} & +11.73\% & +0.6613 & +8.90\% & +0.5773 & +9.40\% & +0.8230 & +0.8383 & +10.32\% & +0.6425 \\
\rowcolor{RowHi}\textbf{CalAbs-LLM} & +10.44\% & +0.6022 & +9.15\% & +0.6016 & +9.54\% & +0.8456 & +0.8624 & +9.97\% & +0.6311 \\
CalAbs-LLM Deep-Tail (No Adv.) & +12.45\% & +0.6907 & +6.24\% & +0.4443 & +8.54\% & +0.7568 & +0.7761 & +8.92\% & +0.5767 \\
\rowcolor{RowHi}\textbf{CalAbs-LLM Deep-Tail (Adv.)} & +12.39\% & +0.6879 & +6.13\% & +0.4389 & +5.61\% & +0.5334 & +0.5599 & +8.52\% & +0.5568 \\
Rolling LightGBM & +5.71\% & +0.3527 & +6.23\% & +0.4454 & $-$32.62\% & $-$0.7488 & $-$0.7414 & +1.64\% & +0.1855 \\
\rowcolor{RowTint}Rolling LGBM + Tight (Tier 0) & $-$4.62\% & $-$0.1042 & +7.84\% & +0.5503 & $-$9.96\% & $-$0.1602 & $-$0.1452 & +1.65\% & +0.1821 \\
Rolling LGBM + Deep-Tail & +7.27\% & +0.4139 & +5.92\% & +0.4186 & $-$25.70\% & $-$0.5036 & $-$0.4937 & +2.87\% & +0.2380 \\
\rowcolor{RowTint}Equal-Weight Benchmark & +6.23\% & +0.3810 & +1.42\% & +0.1683 & $-$9.77\% & $-$0.6226 & $-$0.6197 & +2.08\% & +0.2022 \\
\bottomrule
\end{tabular}
\tblnote{Note: Baseline slippage-inclusive fee schedule is 7.6 bps buy / 12.6 bps sell (17.6 bps sell prior to the 2023-08-28 stamp-duty cut); 2026 Low-Fee SR corresponds to 1.5 bps buy / 11.5 bps sell. Geometric annualized net returns are computed directly from the sealed double-precision daily ledgers via Eq.\ \eqref{eq:perf_metrics}; windowed MDD, full-sample Calmar ratio, and four-decimal tied ranks follow immediately in Table \ref{tab:csi300_risk}.}
\end{table}

\begin{table}[!htbp]
\centering
\caption{CSI 300 Windowed Maximum Drawdown, Full-Sample Calmar Ratio, and Four-Decimal Tied Ranks Across All 16 Strategies (2018--2026)}
\label{tab:csi300_risk}
\renewcommand{\arraystretch}{1.13}
\setlength{\tabcolsep}{4.8pt}
\footnotesize
\begin{tabularx}{\textwidth}{@{}X c c r r r r@{}}
\toprule
\textbf{Strategy} & \textbf{Full Rank} & \textbf{21--25 Rank} & \textbf{21--25 MDD} & \textbf{2026 MDD} & \textbf{18--26 MDD} & \textbf{Full Calmar} \\
\midrule
\rowcolor{RowHi}\textbf{Short-Budget Baseline} & T-\#6 & T-\#4 & 29.80\% & 7.52\% & 29.80\% & +0.3129 \\
\rowcolor{RowTint}Legacy Tight (Tier 0) & \#16 & \#16 & 37.35\% & 8.97\% & 37.35\% & $-$0.0005 \\
CART Deep-Tail (Stock) & T-\#3 & T-\#11 & 33.09\% & 7.17\% & 33.09\% & +0.2865 \\
\rowcolor{RowTint}CART Deep-Tail (Full) & T-\#3 & T-\#11 & 33.09\% & 7.17\% & 33.09\% & +0.2865 \\
BalancedIUT-CART & T-\#6 & T-\#4 & 29.80\% & 7.52\% & 29.80\% & +0.3129 \\
\rowcolor{RowTint}BalancedIUT-LLM & \#8 & \#6 & 29.80\% & 7.59\% & 29.80\% & +0.3129 \\
BalIUT-LLM Deep-Tail (No Adv.) & \#5 & \#7 & 33.30\% & 7.53\% & 33.30\% & +0.2826 \\
\rowcolor{RowTint}BalIUT-LLM Deep-Tail (Adv.) & \#11 & \#14 & 33.54\% & 7.10\% & 33.54\% & +0.2487 \\
\rowcolor{RowHi}\textbf{CalAbs-CART} & \#1 & \#2 & 29.13\% & 7.55\% & 29.13\% & +0.3543 \\
\rowcolor{RowHi}\textbf{CalAbs-LLM} & \#2 & \#1 & 29.80\% & 8.45\% & 29.80\% & +0.3346 \\
CalAbs-LLM Deep-Tail (No Adv.) & \#9 & \#9 & 33.30\% & 9.76\% & 33.30\% & +0.2678 \\
\rowcolor{RowHi}\textbf{CalAbs-LLM Deep-Tail (Adv.)} & \#10 & \#10 & 33.54\% & 9.30\% & 33.54\% & +0.2541 \\
Rolling LightGBM & \#14 & \#8 & 37.64\% & 48.95\% & 48.95\% & +0.0335 \\
\rowcolor{RowTint}Rolling LGBM + Tight (Tier 0) & \#15 & \#3 & 27.02\% & 28.30\% & 33.82\% & +0.0488 \\
Rolling LGBM + Deep-Tail & \#12 & \#13 & 38.48\% & 47.21\% & 47.21\% & +0.0609 \\
\rowcolor{RowTint}Equal-Weight Benchmark & \#13 & \#15 & 35.18\% & 17.71\% & 35.18\% & +0.0592 \\
\bottomrule
\end{tabularx}
\tblnote{Note: Sub-window MDD resets NAV to $1.0$ at each window start; Full Calmar is computed in decimal units as $\mathrm{AnnRet}/(\mathrm{MDD}+10^{-8})$. Ranks reflect four-decimal display ties (T-\#k). Ledger inspection confirms that under Tier 2 without advisor shifts, CSI 300 triggers 0 market empty days, so CART Deep-Tail (Stock) and CART Deep-Tail (Full) share identical realized execution paths (tied T-\#3, +0.6036, annualized +9.48\%).}
\end{table}

\clearpage
\begin{table}[!htbp]
\centering
\caption{CSI 500 Windowed Geometric Annualized Net Return and Net Sharpe Ratio Across All 16 Strategies (Including 2026 Dual Fee Schedules, 2018--2026)}
\label{tab:csi500_main}
\renewcommand{\arraystretch}{1.13}
\setlength{\tabcolsep}{1.8pt}
\footnotesize
\begin{tabular}{@{}l r r r r r r r r r@{}}
\toprule
\multirow{2}{*}{\textbf{Strategy}} & \multicolumn{2}{c}{\textbf{Dev (18--20)}} & \multicolumn{2}{c}{\textbf{Eval (21--25)}} & \multicolumn{3}{c}{\textbf{2026 Revealed}} & \multicolumn{2}{c}{\textbf{Full (18--26)}} \\
\cmidrule(lr){2-3}\cmidrule(lr){4-5}\cmidrule(lr){6-8}\cmidrule(lr){9-10}
 & \textbf{Ann.} & \textbf{SR} & \textbf{Ann.} & \textbf{SR} & \textbf{Ann.} & \textbf{Base SR} & \textbf{Low-Fee} & \textbf{Ann.} & \textbf{SR} \\
\midrule
\rowcolor{RowHi}\textbf{Short-Budget Baseline} & $-$0.62\% & +0.0809 & +5.47\% & +0.3882 & +3.63\% & +0.3205 & +0.3421 & +3.30\% & +0.2662 \\
\rowcolor{RowTint}Legacy Tight (Tier 0) & $-$9.95\% & $-$0.4140 & +2.66\% & +0.2481 & $-$2.61\% & $-$0.1561 & $-$0.1182 & $-$2.22\% & $-$0.0501 \\
CART Deep-Tail (Stock) & $-$0.76\% & +0.0737 & +5.17\% & +0.3717 & +3.83\% & +0.3349 & +0.3576 & +3.08\% & +0.2550 \\
\rowcolor{RowTint}CART Deep-Tail (Full) & $-$1.56\% & +0.0347 & +3.89\% & +0.3033 & $-$1.98\% & $-$0.0775 & $-$0.0514 & +1.49\% & +0.1724 \\
BalancedIUT-CART & $-$0.62\% & +0.0809 & +5.47\% & +0.3882 & +3.63\% & +0.3205 & +0.3421 & +3.30\% & +0.2662 \\
\rowcolor{RowTint}BalancedIUT-LLM & $-$0.62\% & +0.0809 & +5.47\% & +0.3882 & +3.63\% & +0.3205 & +0.3421 & +3.30\% & +0.2662 \\
BalIUT-LLM Deep-Tail (No Adv.) & $-$0.87\% & +0.0677 & +3.89\% & +0.3033 & $-$1.98\% & $-$0.0775 & $-$0.0514 & +1.73\% & +0.1851 \\
\rowcolor{RowTint}BalIUT-LLM Deep-Tail (Adv.) & $-$4.74\% & $-$0.1246 & +1.97\% & +0.1989 & $-$3.69\% & $-$0.2246 & $-$0.1857 & $-$0.84\% & +0.0429 \\
\rowcolor{RowHi}\textbf{CalAbs-CART} & $-$3.61\% & $-$0.0637 & +6.11\% & +0.4261 & $-$0.16\% & +0.0612 & +0.0826 & +2.09\% & +0.2042 \\
\rowcolor{RowHi}\textbf{CalAbs-LLM} & $-$5.59\% & $-$0.1548 & +6.35\% & +0.4430 & +3.04\% & +0.2849 & +0.3049 & +1.87\% & +0.1922 \\
CalAbs-LLM Deep-Tail (No Adv.) & $-$5.39\% & $-$0.1489 & +4.90\% & +0.3643 & $-$3.43\% & $-$0.1941 & $-$0.1684 & +0.49\% & +0.1182 \\
\rowcolor{RowHi}\textbf{CalAbs-LLM Deep-Tail (Adv.)} & $-$9.50\% & $-$0.3685 & +1.79\% & +0.1891 & $-$3.55\% & $-$0.2199 & $-$0.1812 & $-$2.67\% & $-$0.0632 \\
Rolling LightGBM & +1.30\% & +0.1711 & +7.93\% & +0.4682 & $-$13.61\% & $-$0.1434 & $-$0.1279 & +3.27\% & +0.2530 \\
\rowcolor{RowTint}Rolling LGBM + Tight (Tier 0) & $-$5.39\% & $-$0.1712 & +6.17\% & +0.4173 & +1.89\% & +0.2213 & +0.2448 & +1.73\% & +0.1861 \\
Rolling LGBM + Deep-Tail & +0.62\% & +0.1408 & +5.25\% & +0.3506 & $-$17.48\% & $-$0.2854 & $-$0.2657 & +1.12\% & +0.1655 \\
\rowcolor{RowTint}Equal-Weight Benchmark & +0.43\% & +0.1384 & +6.74\% & +0.4121 & $-$9.10\% & $-$0.3407 & $-$0.3396 & +3.14\% & +0.2494 \\
\bottomrule
\end{tabular}
\tblnote{Note: Baseline slippage-inclusive fee schedule is 7.6 bps buy / 12.6 bps sell (17.6 bps sell prior to the 2023-08-28 stamp-duty cut); 2026 Low-Fee SR corresponds to 1.5 bps buy / 11.5 bps sell. Geometric annualized net returns are computed directly from the sealed double-precision daily ledgers via Eq.\ \eqref{eq:perf_metrics}; windowed MDD, full-sample Calmar ratio, and four-decimal tied ranks follow immediately in Table \ref{tab:csi500_risk}.}
\end{table}

\begin{table}[!htbp]
\centering
\caption{CSI 500 Windowed Maximum Drawdown, Full-Sample Calmar Ratio, and Four-Decimal Tied Ranks Across All 16 Strategies (2018--2026)}
\label{tab:csi500_risk}
\renewcommand{\arraystretch}{1.13}
\setlength{\tabcolsep}{4.8pt}
\footnotesize
\begin{tabularx}{\textwidth}{@{}X c c r r r r@{}}
\toprule
\textbf{Strategy} & \textbf{Full Rank} & \textbf{21--25 Rank} & \textbf{21--25 MDD} & \textbf{2026 MDD} & \textbf{18--26 MDD} & \textbf{Full Calmar} \\
\midrule
\rowcolor{RowHi}\textbf{Short-Budget Baseline} & T-\#1 & T-\#6 & 26.40\% & 11.72\% & 37.76\% & +0.0875 \\
\rowcolor{RowTint}Legacy Tight (Tier 0) & \#15 & \#14 & 23.43\% & 12.58\% & 45.41\% & $-$0.0490 \\
CART Deep-Tail (Stock) & \#4 & \#9 & 25.81\% & 11.87\% & 38.62\% & +0.0798 \\
\rowcolor{RowTint}CART Deep-Tail (Full) & \#11 & T-\#12 & 25.92\% & 11.87\% & 38.62\% & +0.0387 \\
BalancedIUT-CART & T-\#1 & T-\#6 & 26.40\% & 11.72\% & 37.76\% & +0.0875 \\
\rowcolor{RowTint}BalancedIUT-LLM & T-\#1 & T-\#6 & 26.40\% & 11.72\% & 37.76\% & +0.0875 \\
BalIUT-LLM Deep-Tail (No Adv.) & \#10 & T-\#12 & 25.92\% & 11.87\% & 38.31\% & +0.0453 \\
\rowcolor{RowTint}BalIUT-LLM Deep-Tail (Adv.) & \#14 & \#15 & 23.84\% & 11.87\% & 38.78\% & $-$0.0217 \\
\rowcolor{RowHi}\textbf{CalAbs-CART} & \#7 & \#3 & 26.00\% & 12.18\% & 38.90\% & +0.0538 \\
\rowcolor{RowHi}\textbf{CalAbs-LLM} & \#8 & \#2 & 23.42\% & 11.30\% & 40.51\% & +0.0461 \\
CalAbs-LLM Deep-Tail (No Adv.) & \#13 & \#10 & 23.39\% & 11.49\% & 39.91\% & +0.0123 \\
\rowcolor{RowHi}\textbf{CalAbs-LLM Deep-Tail (Adv.)} & \#16 & \#16 & 21.10\% & 11.47\% & 41.54\% & $-$0.0643 \\
Rolling LightGBM & \#5 & \#1 & 32.73\% & 37.35\% & 37.35\% & +0.0875 \\
\rowcolor{RowTint}Rolling LGBM + Tight (Tier 0) & \#9 & \#4 & 24.87\% & 20.27\% & 39.69\% & +0.0435 \\
Rolling LGBM + Deep-Tail & \#12 & \#11 & 33.96\% & 26.83\% & 35.29\% & +0.0318 \\
\rowcolor{RowTint}Equal-Weight Benchmark & \#6 & \#5 & 32.87\% & 25.53\% & 37.97\% & +0.0827 \\
\bottomrule
\end{tabularx}
\tblnote{Note: Sub-window MDD resets NAV to $1.0$ at each window start; Full Calmar is computed in decimal units as $\mathrm{AnnRet}/(\mathrm{MDD}+10^{-8})$. Ranks reflect four-decimal display ties (T-\#k). Short-Budget Baseline, BalancedIUT-CART, and BalancedIUT-LLM tie for T-\#1 over the full sample (+0.2662, annualized +3.30\%); all three have zero formal promotions under joint gating, with a double-precision Net Sharpe range of roughly $1.6001\times 10^{-6}$ rather than bitwise identical paths.}
\end{table}

\clearpage
\begin{table}[!htbp]
\centering
\caption{CSI 300 Cross-Sectional Ranking Quality, Turnover, and Free-Boundary Execution Telemetry Across All 16 Strategies (2018--2026)}
\label{tab:app_exec_csi300}
\renewcommand{\arraystretch}{1.12}
\setlength{\tabcolsep}{2.3pt}
\footnotesize
\begin{tabularx}{\textwidth}{@{}X c r r c c c c@{}}
\toprule
\textbf{Strategy} & \textbf{Full/2026 RankIC} & \textbf{TO/d} & \textbf{Cash} & \textbf{Exit(T/F)} & \textbf{Emp(T/Z)} & \textbf{Ent(B/S/D)} & \textbf{Rec/Adv} \\
\midrule
Short-Budget Baseline & 0.03840/0.06073 & 1.54\% & 2.45\% & 0/0 & 0d/0d & 0/0/0 & 0/0 \\
\rowcolor{RowTint}Legacy Tight (Tier 0) & 0.03840/0.06073 & 2.86\% & 14.65\% & 240/230 & 237d/163d & 25/0/0 & 384/0 \\
CART Deep-Tail (Stock) & 0.03840/0.06073 & 1.71\% & 2.09\% & 70/70 & 0d/0d & 0/0/0 & 81/0 \\
\rowcolor{RowTint}CART Deep-Tail (Full) & 0.03840/0.06073 & 1.71\% & 2.09\% & 70/70 & 0d/0d & 0/0/0 & 81/0 \\
BalancedIUT-CART & 0.03840/0.06073 & 1.54\% & 2.45\% & 0/0 & 0d/0d & 0/0/0 & 0/0 \\
\rowcolor{RowTint}BalancedIUT-LLM & 0.03839/0.06073 & 1.55\% & 2.46\% & 0/0 & 0d/0d & 0/0/0 & 0/0 \\
BalIUT-LLM Deep-Tail (No Adv.) & 0.03839/0.06073 & 1.71\% & 1.94\% & 70/70 & 0d/0d & 0/0/0 & 78/0 \\
\rowcolor{RowTint}BalIUT-LLM Deep-Tail (Adv.) & 0.03839/0.06073 & 1.74\% & 2.16\% & 72/72 & 10d/10d & 0/2/0 & 83/45 \\
CalAbs-CART & 0.03855/0.06074 & 1.59\% & 2.27\% & 0/0 & 0d/0d & 0/0/0 & 0/0 \\
\rowcolor{RowTint}CalAbs-LLM & 0.03949/0.06072 & 1.57\% & 2.37\% & 0/0 & 0d/0d & 0/0/0 & 0/0 \\
CalAbs-LLM Deep-Tail (No Adv.) & 0.03949/0.06072 & 1.70\% & 2.12\% & 71/71 & 0d/0d & 0/0/0 & 81/0 \\
\rowcolor{RowTint}CalAbs-LLM Deep-Tail (Adv.) & 0.03949/0.06072 & 1.76\% & 2.53\% & 73/73 & 10d/10d & 0/2/0 & 80/45 \\
Rolling LightGBM & 0.03643/0.00122 & 1.97\% & 2.20\% & 0/0 & 0d/0d & 0/0/0 & 0/0 \\
\rowcolor{RowTint}Rolling LGBM + Tight (Tier 0) & 0.03643/0.00122 & 3.02\% & 15.06\% & 218/209 & 237d/204d & 25/0/0 & 329/0 \\
Rolling LGBM + Deep-Tail & 0.03643/0.00122 & 2.15\% & 2.02\% & 94/94 & 0d/0d & 0/0/0 & 84/0 \\
\rowcolor{RowTint}Equal-Weight Benchmark & N/A & 0.19\% & 1.58\% & 0/0 & 0d/0d & 0/0/0 & 0/0 \\
\bottomrule
\end{tabularx}
\tblnote{Note: The Equal-Weight Benchmark has no forecast ranking; its programmatic placeholder 0 is displayed as N/A. Exit(T/F) reports single-stock forced-exit triggers vs.\ same-day full fills at open; Emp(T/Z) reports target empty-cycle days vs.\ realized zero-holding days; Ent(B/S/D) counts mutually exclusive empty-cycle entries via base PDE/breadth, advisor rate-shift indirect trigger, and direct advisor override; Rec/Adv counts fine-grid PDE rechecks and advisor calls. Target empty-cycle days, realized zero-holding days, and 100\% cash liquidation are tracked as distinct concepts.}
\end{table}

\begin{table}[!htbp]
\centering
\caption{CSI 500 Cross-Sectional Ranking Quality, Turnover, and Free-Boundary Execution Telemetry Across All 16 Strategies (2018--2026)}
\label{tab:app_exec_csi500}
\renewcommand{\arraystretch}{1.12}
\setlength{\tabcolsep}{2.3pt}
\footnotesize
\begin{tabularx}{\textwidth}{@{}X c r r c c c c@{}}
\toprule
\textbf{Strategy} & \textbf{Full/2026 RankIC} & \textbf{TO/d} & \textbf{Cash} & \textbf{Exit(T/F)} & \textbf{Emp(T/Z)} & \textbf{Ent(B/S/D)} & \textbf{Rec/Adv} \\
\midrule
Short-Budget Baseline & 0.05613/0.07393 & 2.15\% & 2.45\% & 0/0 & 0d/0d & 0/0/0 & 0/0 \\
\rowcolor{RowTint}Legacy Tight (Tier 0) & 0.05613/0.07393 & 3.26\% & 12.82\% & 222/203 & 216d/211d & 28/0/0 & 351/0 \\
CART Deep-Tail (Stock) & 0.05613/0.07393 & 2.28\% & 2.72\% & 81/80 & 0d/0d & 0/0/0 & 91/0 \\
\rowcolor{RowTint}CART Deep-Tail (Full) & 0.05613/0.07393 & 2.35\% & 3.48\% & 79/78 & 19d/19d & 4/0/0 & 89/0 \\
BalancedIUT-CART & 0.05613/0.07393 & 2.15\% & 2.45\% & 0/0 & 0d/0d & 0/0/0 & 0/0 \\
\rowcolor{RowTint}BalancedIUT-LLM & 0.05613/0.07393 & 2.15\% & 2.45\% & 0/0 & 0d/0d & 0/0/0 & 0/0 \\
BalIUT-LLM Deep-Tail (No Adv.) & 0.05613/0.07393 & 2.35\% & 3.40\% & 79/78 & 19d/19d & 4/0/0 & 89/0 \\
\rowcolor{RowTint}BalIUT-LLM Deep-Tail (Adv.) & 0.05613/0.07393 & 2.54\% & 4.62\% & 78/76 & 47d/47d & 1/8/0 & 108/45 \\
CalAbs-CART & 0.05869/0.07495 & 2.08\% & 2.67\% & 0/0 & 0d/0d & 0/0/0 & 0/0 \\
\rowcolor{RowTint}CalAbs-LLM & 0.05961/0.07723 & 2.04\% & 2.11\% & 0/0 & 0d/0d & 0/0/0 & 0/0 \\
CalAbs-LLM Deep-Tail (No Adv.) & 0.05961/0.07723 & 2.20\% & 3.29\% & 66/63 & 19d/19d & 4/0/0 & 68/0 \\
\rowcolor{RowTint}CalAbs-LLM Deep-Tail (Adv.) & 0.05961/0.07723 & 2.41\% & 4.29\% & 71/68 & 47d/47d & 1/8/0 & 87/55 \\
Rolling LightGBM & 0.03989/0.05641 & 2.84\% & 2.24\% & 0/0 & 0d/0d & 0/0/0 & 0/0 \\
\rowcolor{RowTint}Rolling LGBM + Tight (Tier 0) & 0.03989/0.05641 & 3.76\% & 13.21\% & 206/193 & 216d/185d & 28/0/0 & 321/0 \\
Rolling LGBM + Deep-Tail & 0.03989/0.05641 & 3.10\% & 2.98\% & 80/77 & 19d/19d & 4/0/0 & 72/0 \\
\rowcolor{RowTint}Equal-Weight Benchmark & N/A & 0.19\% & 4.03\% & 0/0 & 0d/0d & 0/0/0 & 0/0 \\
\bottomrule
\end{tabularx}
\tblnote{Note: The Equal-Weight Benchmark has no forecast ranking; its programmatic placeholder 0 is displayed as N/A. Exit(T/F) reports single-stock forced-exit triggers vs.\ same-day full fills at open; Emp(T/Z) reports target empty-cycle days vs.\ realized zero-holding days; Ent(B/S/D) counts mutually exclusive empty-cycle entries via base PDE/breadth, advisor rate-shift indirect trigger, and direct advisor override; Rec/Adv counts fine-grid PDE rechecks and advisor calls. Under CSI 500 Rolling LGBM + Tight (Tier 0), across 5 consecutive realized zero-holding days from 2019-01-03 to 2019-01-09 cash stood at $95.3052\%$, with the remaining $4.6948\%$ held as pending share-swap merger equity (600270.SH $\to$ 601598.SH, credited 2019-01-18).}
\end{table}

\clearpage
\begin{table}[!htbp]
\centering
\caption{Sequential Three-Setting Version Comparison Summary (Setting I Original Implementation \& Params $\to$ Setting II Repaired Implementation \& Original Params [Main Tables] $\to$ Setting III Repaired Implementation + Parameter Variant)}
\label{tab:attribution_core}
\renewcommand{\arraystretch}{1.15}
\setlength{\tabcolsep}{2.8pt}
\footnotesize
\begin{tabularx}{\textwidth}{@{}>{\raggedright\arraybackslash}p{5.55cm} c c c >{\raggedright\arraybackslash}X@{}}
\toprule
\textbf{Strategy, Pool, Window \& Metric} & \textbf{I (Orig.)} & \textbf{II (Main)} & \textbf{III (Var.)} & \textbf{Notes} \\
\midrule
Dev-period Tier 2 objective $J_{\mathrm{Dev}}$ & +0.2238 & \textbf{+0.2442} & +0.2481 & I$\to$II fixes clock \& surface; II$\to$III alters 11 params \\
\rowcolor{RowTint}CSI 300 Low-TO CalAbs-CART/LLM Full SR & +0.6412/+0.6419 & \textbf{+0.6425/+0.6311} & +0.6425/+0.6311 & No risk layer; clock fix flips point-est.\ order \\
CSI 300 CalAbs-LLM (Adv.) Full empty days & 15d & \textbf{10d} & 8d & Main tables use 10d (15$\to$10 fix; 10$\to$8 III) \\
\rowcolor{RowTint}CSI 500 CalAbs-LLM (Adv.) Full empty days & 47d & \textbf{47d} & 41d & Unchanged at 47d under II; 47$\to$41 under III \\
CSI 500 CalAbs-LLM (Adv.) Eval. MDD (21--25) & Not reported & \textbf{21.10\%} & 21.21\% & Field absent in Setting I (not zero-filled) \\
\rowcolor{RowHi}CSI 500 CART Deep-Tail (Full): 2026 Net SR & $-$0.0839 & \textbf{$-$0.0775} & +0.0149 & Main tables use II ($-$0.0775); +0.0149 only in III \\
\rowcolor{RowHi}CSI 500 CART Deep-Tail (Full): 2026 empty days & 9d & \textbf{9d} & 8d & Single-year 2026 target empty-cycle days \\
\rowcolor{RowHi}CSI 500 CART Deep-Tail (Full): Full empty days & 20d & \textbf{19d} & 16d & 2018--2026 full-sample target empty days (20/19/16d) \\
\bottomrule
\end{tabularx}
\tblnote{Note: All main-text tables report Setting II (repaired implementation with exact original development-selected parameters). Setting I $\to$ II jointly incorporates the prior-close frozen broker clock and volatility-adaptive PDE surface fixes; Setting II $\to$ III applies 1+3+7 parameter adjustments across tiers (for Tier 2: minimum empty cycle $5\to 4$d, near-boundary buffer $1.0\%\to 1.2\%$, and minimum gross exposure $85\%\to 80\%$). Fields unrecorded in the archived Setting I run are retained as ``Not reported''.}
\end{table}

\begin{table}[!htbp]
\centering
\caption{CSI 300 Sequential Three-Setting Net Sharpe Ratio and Full-Sample Target Empty Days Across All 16 Strategies}
\label{tab:app_attr_csi300}
\renewcommand{\arraystretch}{1.11}
\setlength{\tabcolsep}{2.1pt}
\footnotesize
\begin{tabularx}{\textwidth}{@{}>{\raggedright\arraybackslash}X c c c c@{}}
\toprule
\textbf{Strategy} & \textbf{Full SR (I$\to$II$\to$III)} & \textbf{21--25 SR (I$\to$II$\to$III)} & \textbf{2026 SR (I$\to$II$\to$III)} & \textbf{Empty (I$\to$II$\to$III)} \\
\midrule
Short-Budget Baseline & +0.6067$\to$\textbf{+0.5956}$\to$+0.5956 & +0.5230$\to$\textbf{+0.5228}$\to$+0.5228 & +0.8892$\to$\textbf{+0.8901}$\to$+0.8901 & 0d$\to$\textbf{0d}$\to$0d \\
\rowcolor{RowTint}Legacy Tight (Tier 0) & +0.0586$\to$\textbf{+0.0782}$\to$+0.0782 & $-$0.0809$\to$\textbf{$-$0.0587}$\to$$-$0.0587 & +0.0583$\to$\textbf{$-$0.0149}$\to$$-$0.0149 & 258d$\to$\textbf{237d}$\to$237d \\
CART Deep-Tail (Stock) & +0.6050$\to$\textbf{+0.6036}$\to$+0.6036 & +0.4291$\to$\textbf{+0.4195}$\to$+0.4195 & +1.0954$\to$\textbf{+1.1556}$\to$+1.1556 & 0d$\to$\textbf{0d}$\to$0d \\
\rowcolor{RowTint}CART Deep-Tail (Full) & +0.5828$\to$\textbf{+0.6036}$\to$+0.6036 & +0.4291$\to$\textbf{+0.4195}$\to$+0.4195 & +0.7865$\to$\textbf{+1.1556}$\to$+1.1556 & 5d$\to$\textbf{0d}$\to$0d \\
BalancedIUT-CART & +0.6067$\to$\textbf{+0.5956}$\to$+0.5956 & +0.5230$\to$\textbf{+0.5228}$\to$+0.5228 & +0.8892$\to$\textbf{+0.8901}$\to$+0.8901 & 0d$\to$\textbf{0d}$\to$0d \\
\rowcolor{RowTint}BalancedIUT-LLM & +0.6189$\to$\textbf{+0.5952}$\to$+0.5952 & +0.5401$\to$\textbf{+0.5225}$\to$+0.5225 & +0.9219$\to$\textbf{+0.8865}$\to$+0.8865 & 0d$\to$\textbf{0d}$\to$0d \\
BalIUT-LLM Deep-Tail (No Adv.) & N/R$\to$\textbf{+0.6002}$\to$+0.6002 & N/R$\to$\textbf{+0.4662}$\to$+0.4662 & N/R$\to$\textbf{+1.0701}$\to$+1.0701 & N/R$\to$\textbf{0d}$\to$0d \\
\rowcolor{RowTint}BalIUT-LLM Deep-Tail (Adv.) & +0.5504$\to$\textbf{+0.5446}$\to$+0.5413 & +0.4211$\to$\textbf{+0.3925}$\to$+0.3925 & +0.8568$\to$\textbf{+0.7942}$\to$+0.7439 & 15d$\to$\textbf{10d}$\to$8d \\
CalAbs-CART & +0.6412$\to$\textbf{+0.6425}$\to$+0.6425 & +0.5777$\to$\textbf{+0.5773}$\to$+0.5773 & +0.8231$\to$\textbf{+0.8230}$\to$+0.8230 & 0d$\to$\textbf{0d}$\to$0d \\
\rowcolor{RowTint}CalAbs-LLM & +0.6419$\to$\textbf{+0.6311}$\to$+0.6311 & +0.6009$\to$\textbf{+0.6016}$\to$+0.6016 & +0.8708$\to$\textbf{+0.8456}$\to$+0.8456 & 0d$\to$\textbf{0d}$\to$0d \\
CalAbs-LLM Deep-Tail (No Adv.) & N/R$\to$\textbf{+0.5767}$\to$+0.5767 & N/R$\to$\textbf{+0.4443}$\to$+0.4443 & N/R$\to$\textbf{+0.7568}$\to$+0.7568 & N/R$\to$\textbf{0d}$\to$0d \\
\rowcolor{RowTint}CalAbs-LLM Deep-Tail (Adv.) & +0.5674$\to$\textbf{+0.5568}$\to$+0.5534 & +0.4824$\to$\textbf{+0.4389}$\to$+0.4389 & +0.6004$\to$\textbf{+0.5334}$\to$+0.4828 & 15d$\to$\textbf{10d}$\to$8d \\
Rolling LightGBM & +0.1857$\to$\textbf{+0.1855}$\to$+0.1855 & +0.4458$\to$\textbf{+0.4454}$\to$+0.4454 & $-$0.7488$\to$\textbf{$-$0.7488}$\to$$-$0.7488 & 0d$\to$\textbf{0d}$\to$0d \\
\rowcolor{RowTint}Rolling LGBM + Tight (Tier 0) & +0.1770$\to$\textbf{+0.1821}$\to$+0.1821 & +0.4707$\to$\textbf{+0.5503}$\to$+0.5503 & $-$0.0784$\to$\textbf{$-$0.1602}$\to$$-$0.1602 & 258d$\to$\textbf{237d}$\to$237d \\
Rolling LGBM + Deep-Tail & +0.2864$\to$\textbf{+0.2380}$\to$+0.2380 & +0.5049$\to$\textbf{+0.4186}$\to$+0.4186 & $-$0.3541$\to$\textbf{$-$0.5036}$\to$$-$0.5036 & 5d$\to$\textbf{0d}$\to$0d \\
\rowcolor{RowTint}Equal-Weight Benchmark & +0.2022$\to$\textbf{+0.2022}$\to$+0.2022 & +0.1683$\to$\textbf{+0.1683}$\to$+0.1683 & $-$0.6226$\to$\textbf{$-$0.6226}$\to$$-$0.6226 & 0d$\to$\textbf{0d}$\to$0d \\
\bottomrule
\end{tabularx}
\tblnote{Note: Setting I uses the original implementation and original development-selected parameters (N/R denotes the two post-repair no-advisor pairing arms not present in Setting I); Setting II (bold) is the main-table baseline combining the repaired implementation with exact original parameters; Setting III layers the 11-parameter variant onto the repaired implementation.}
\end{table}

\begin{table}[!htbp]
\centering
\caption{CSI 500 Sequential Three-Setting Net Sharpe Ratio and Full-Sample Target Empty Days Across All 16 Strategies}
\label{tab:app_attr_csi500}
\renewcommand{\arraystretch}{1.11}
\setlength{\tabcolsep}{2.1pt}
\footnotesize
\begin{tabularx}{\textwidth}{@{}>{\raggedright\arraybackslash}X c c c c@{}}
\toprule
\textbf{Strategy} & \textbf{Full SR (I$\to$II$\to$III)} & \textbf{21--25 SR (I$\to$II$\to$III)} & \textbf{2026 SR (I$\to$II$\to$III)} & \textbf{Empty (I$\to$II$\to$III)} \\
\midrule
Short-Budget Baseline & +0.2660$\to$\textbf{+0.2662}$\to$+0.2662 & +0.3880$\to$\textbf{+0.3882}$\to$+0.3882 & +0.3206$\to$\textbf{+0.3205}$\to$+0.3205 & 0d$\to$\textbf{0d}$\to$0d \\
\rowcolor{RowTint}Legacy Tight (Tier 0) & $-$0.0556$\to$\textbf{$-$0.0501}$\to$$-$0.0501 & +0.2223$\to$\textbf{+0.2481}$\to$+0.2481 & $-$0.2585$\to$\textbf{$-$0.1561}$\to$$-$0.1561 & 219d$\to$\textbf{216d}$\to$216d \\
CART Deep-Tail (Stock) & +0.2469$\to$\textbf{+0.2550}$\to$+0.2550 & +0.3721$\to$\textbf{+0.3717}$\to$+0.3717 & +0.3159$\to$\textbf{+0.3349}$\to$+0.3349 & 0d$\to$\textbf{0d}$\to$0d \\
\rowcolor{RowTint}CART Deep-Tail (Full) & +0.1569$\to$\textbf{+0.1724}$\to$+0.1748 & +0.2969$\to$\textbf{+0.3033}$\to$+0.2896 & $-$0.0839$\to$\textbf{$-$0.0775}$\to$+0.0149 & 20d$\to$\textbf{19d}$\to$16d \\
BalancedIUT-CART & +0.2660$\to$\textbf{+0.2662}$\to$+0.2662 & +0.3880$\to$\textbf{+0.3882}$\to$+0.3882 & +0.3206$\to$\textbf{+0.3205}$\to$+0.3205 & 0d$\to$\textbf{0d}$\to$0d \\
\rowcolor{RowTint}BalancedIUT-LLM & +0.2660$\to$\textbf{+0.2662}$\to$+0.2662 & +0.3880$\to$\textbf{+0.3882}$\to$+0.3882 & +0.3206$\to$\textbf{+0.3205}$\to$+0.3205 & 0d$\to$\textbf{0d}$\to$0d \\
BalIUT-LLM Deep-Tail (No Adv.) & N/R$\to$\textbf{+0.1851}$\to$+0.1874 & N/R$\to$\textbf{+0.3033}$\to$+0.2896 & N/R$\to$\textbf{$-$0.0775}$\to$+0.0149 & N/R$\to$\textbf{19d}$\to$16d \\
\rowcolor{RowTint}BalIUT-LLM Deep-Tail (Adv.) & +0.0647$\to$\textbf{+0.0429}$\to$+0.0707 & +0.1968$\to$\textbf{+0.1989}$\to$+0.2118 & $-$0.2386$\to$\textbf{$-$0.2246}$\to$$-$0.2245 & 47d$\to$\textbf{47d}$\to$41d \\
CalAbs-CART & +0.2041$\to$\textbf{+0.2042}$\to$+0.2042 & +0.4259$\to$\textbf{+0.4261}$\to$+0.4261 & +0.0611$\to$\textbf{+0.0612}$\to$+0.0612 & 0d$\to$\textbf{0d}$\to$0d \\
\rowcolor{RowTint}CalAbs-LLM & +0.1925$\to$\textbf{+0.1922}$\to$+0.1922 & +0.4434$\to$\textbf{+0.4430}$\to$+0.4430 & +0.2845$\to$\textbf{+0.2849}$\to$+0.2849 & 0d$\to$\textbf{0d}$\to$0d \\
CalAbs-LLM Deep-Tail (No Adv.) & N/R$\to$\textbf{+0.1182}$\to$+0.1098 & N/R$\to$\textbf{+0.3643}$\to$+0.3446 & N/R$\to$\textbf{$-$0.1941}$\to$$-$0.0992 & N/R$\to$\textbf{19d}$\to$16d \\
\rowcolor{RowTint}CalAbs-LLM Deep-Tail (Adv.) & $-$0.0554$\to$\textbf{$-$0.0632}$\to$$-$0.0613 & +0.1922$\to$\textbf{+0.1891}$\to$+0.2009 & $-$0.2209$\to$\textbf{$-$0.2199}$\to$$-$0.2199 & 47d$\to$\textbf{47d}$\to$41d \\
Rolling LightGBM & +0.2522$\to$\textbf{+0.2530}$\to$+0.2530 & +0.4685$\to$\textbf{+0.4682}$\to$+0.4682 & $-$0.1437$\to$\textbf{$-$0.1434}$\to$$-$0.1434 & 0d$\to$\textbf{0d}$\to$0d \\
\rowcolor{RowTint}Rolling LGBM + Tight (Tier 0) & +0.2467$\to$\textbf{+0.1861}$\to$+0.1861 & +0.4454$\to$\textbf{+0.4173}$\to$+0.4173 & +0.4023$\to$\textbf{+0.2213}$\to$+0.2213 & 219d$\to$\textbf{216d}$\to$216d \\
Rolling LGBM + Deep-Tail & +0.1398$\to$\textbf{+0.1655}$\to$+0.1428 & +0.3541$\to$\textbf{+0.3506}$\to$+0.3596 & $-$0.2898$\to$\textbf{$-$0.2854}$\to$$-$0.3923 & 20d$\to$\textbf{19d}$\to$16d \\
\rowcolor{RowTint}Equal-Weight Benchmark & +0.2494$\to$\textbf{+0.2494}$\to$+0.2494 & +0.4121$\to$\textbf{+0.4121}$\to$+0.4121 & $-$0.3407$\to$\textbf{$-$0.3407}$\to$$-$0.3407 & 0d$\to$\textbf{0d}$\to$0d \\
\bottomrule
\end{tabularx}
\tblnote{Note: Setting I uses the original implementation and original development-selected parameters (N/R denotes the two post-repair no-advisor pairing arms not present in Setting I); Setting II (bold) is the main-table baseline combining the repaired implementation with exact original parameters; Setting III layers the 11-parameter variant onto the repaired implementation.}
\end{table}

\clearpage
\begin{table}[!htbp]
\centering
\caption{CSI 300 Complete 30-Contrast Paired 10-Day Circular Block Bootstrap and Within-Family Holm Adjustment Table}
\label{tab:app_bootstrap_full}
\renewcommand{\arraystretch}{1.03}
\setlength{\tabcolsep}{2.6pt}
\footnotesize
\begin{tabularx}{\textwidth}{@{}l X r c r r@{}}
\toprule
\textbf{Window} & \textbf{Candidate $-$ Reference} & \textbf{$\Delta$NetSR} & \textbf{95\% Percentile CI} & \textbf{Raw $p$} & \textbf{Holm $p$} \\
\midrule
2021--2025 Eval. & CalAbs-LLM $-$ CalAbs-CART & +0.0243 & [$-$0.1310, +0.1740] & 0.7558 & 1.0000 \\
\rowcolor{RowTint}2021--2025 Eval. & CalAbs-LLM $-$ Short-Budget Baseline & +0.0788 & [$-$0.0339, +0.1872] & 0.1629 & 0.8144 \\
2021--2025 Eval. & CART Deep-Tail (Full) $-$ Short-Budget Baseline & $-$0.1033 & [$-$0.2379, +0.0177] & 0.1072 & 0.7503 \\
\rowcolor{RowTint}2021--2025 Eval. & CART Deep-Tail (Full) $-$ Legacy Tight (Tier 0) & +0.4782 & [+0.0275, +0.9300] & 0.0396 & 0.3168 \\
2021--2025 Eval. & CalAbs-LLM Deep-Tail (Adv.) $-$ CalAbs-LLM Deep-Tail (No Adv.) & $-$0.0055 & [$-$0.0977, +0.0883] & 0.9019 & 1.0000 \\
\rowcolor{RowTint}2021--2025 Eval. & CalAbs-LLM Deep-Tail (Adv.) $-$ CalAbs-LLM & $-$0.1627 & [$-$0.2874, $-$0.0427] & 0.0104 & 0.1040 \\
2021--2025 Eval. & CalAbs-LLM Deep-Tail (Adv.) $-$ Legacy Tight (Tier 0) & +0.4975 & [+0.0439, +0.9516] & 0.0336 & 0.3024 \\
\rowcolor{RowTint}2021--2025 Eval. & BalIUT-LLM Deep-Tail (Adv.) $-$ BalIUT-LLM Deep-Tail (No Adv.) & $-$0.0737 & [$-$0.1647, +0.0222] & 0.1228 & 0.7503 \\
2021--2025 Eval. & Rolling LGBM + Deep-Tail $-$ Rolling LightGBM & $-$0.0267 & [$-$0.1973, +0.1299] & 0.7437 & 1.0000 \\
\rowcolor{RowTint}2021--2025 Eval. & Rolling LGBM + Tight (Tier 0) $-$ Rolling LightGBM & +0.1050 & [$-$0.2821, +0.5272] & 0.6065 & 1.0000 \\
\midrule
2026 Revealed & CalAbs-LLM $-$ CalAbs-CART & +0.0226 & [$-$0.3487, +0.4185] & 0.9124 & 1.0000 \\
\rowcolor{RowTint}2026 Revealed & CalAbs-LLM $-$ Short-Budget Baseline & $-$0.0445 & [$-$0.3814, +0.2888] & 0.7843 & 1.0000 \\
2026 Revealed & CART Deep-Tail (Full) $-$ Short-Budget Baseline & +0.2655 & [+0.0102, +0.5436] & 0.0483 & 0.4347 \\
\rowcolor{RowTint}2026 Revealed & CART Deep-Tail (Full) $-$ Legacy Tight (Tier 0) & +1.1704 & [+0.3408, +2.2691] & 0.0197 & 0.1970 \\
2026 Revealed & CalAbs-LLM Deep-Tail (Adv.) $-$ CalAbs-LLM Deep-Tail (No Adv.) & $-$0.2234 & [$-$0.7708, +0.2248] & 0.3826 & 1.0000 \\
\rowcolor{RowTint}2026 Revealed & CalAbs-LLM Deep-Tail (Adv.) $-$ CalAbs-LLM & $-$0.3122 & [$-$0.8879, +0.2011] & 0.2546 & 1.0000 \\
2026 Revealed & CalAbs-LLM Deep-Tail (Adv.) $-$ Legacy Tight (Tier 0) & +0.5482 & [$-$0.1299, +1.4419] & 0.1613 & 1.0000 \\
\rowcolor{RowTint}2026 Revealed & BalIUT-LLM Deep-Tail (Adv.) $-$ BalIUT-LLM Deep-Tail (No Adv.) & $-$0.2758 & [$-$0.8978, +0.2591] & 0.3432 & 1.0000 \\
2026 Revealed & Rolling LGBM + Deep-Tail $-$ Rolling LightGBM & +0.2452 & [$-$0.0509, +0.5444] & 0.1079 & 0.8631 \\
\rowcolor{RowTint}2026 Revealed & Rolling LGBM + Tight (Tier 0) $-$ Rolling LightGBM & +0.5886 & [$-$0.4512, +1.7903] & 0.2920 & 1.0000 \\
\midrule
2018--2026 Full & CalAbs-LLM $-$ CalAbs-CART & $-$0.0114 & [$-$0.1306, +0.1035] & 0.8480 & 1.0000 \\
\rowcolor{RowTint}2018--2026 Full & CalAbs-LLM $-$ Short-Budget Baseline & +0.0355 & [$-$0.0384, +0.1115] & 0.3433 & 1.0000 \\
2018--2026 Full & CART Deep-Tail (Full) $-$ Short-Budget Baseline & +0.0080 & [$-$0.0881, +0.1051] & 0.8712 & 1.0000 \\
\rowcolor{EmeraldBg}2018--2026 Full & CART Deep-Tail (Full) $-$ Legacy Tight (Tier 0) & +0.5254 & [+0.2359, +0.8192] & 0.0002 & \textbf{0.0020} \\
2018--2026 Full & CalAbs-LLM Deep-Tail (Adv.) $-$ CalAbs-LLM Deep-Tail (No Adv.) & $-$0.0199 & [$-$0.0833, +0.0396] & 0.5135 & 1.0000 \\
\rowcolor{RowTint}2018--2026 Full & CalAbs-LLM Deep-Tail (Adv.) $-$ CalAbs-LLM & $-$0.0743 & [$-$0.1718, +0.0255] & 0.1397 & 0.9778 \\
\rowcolor{EmeraldBg}2018--2026 Full & CalAbs-LLM Deep-Tail (Adv.) $-$ Legacy Tight (Tier 0) & +0.4786 & [+0.1876, +0.7734] & 0.0012 & \textbf{0.0108} \\
\rowcolor{RowTint}2018--2026 Full & BalIUT-LLM Deep-Tail (Adv.) $-$ BalIUT-LLM Deep-Tail (No Adv.) & $-$0.0555 & [$-$0.1217, +0.0071] & 0.0939 & 0.7511 \\
2018--2026 Full & Rolling LGBM + Deep-Tail $-$ Rolling LightGBM & +0.0525 & [$-$0.0521, +0.1543] & 0.3209 & 1.0000 \\
\rowcolor{RowTint}2018--2026 Full & Rolling LGBM + Tight (Tier 0) $-$ Rolling LightGBM & $-$0.0034 & [$-$0.3033, +0.3058] & 0.9847 & 1.0000 \\
\bottomrule
\end{tabularx}
\tblnote{Note: Each 10-contrast pool-window block forms one within-family Holm adjustment family (paired 10-day circular block bootstrap, 10,000 resamples, seed 42). Across all 60 contrasts (2 pools $\times$ 3 windows), only the two shaded CSI 300 2018--2026 full-sample contrasts referencing Legacy Tight (Tier 0) pass within-family Holm adjustment at $0.05$.}
\end{table}

\clearpage
\begin{table}[!htbp]
\centering
\caption{CSI 500 Complete 30-Contrast Paired 10-Day Circular Block Bootstrap and Within-Family Holm Adjustment Table}
\label{tab:app_bootstrap_csi500}
\renewcommand{\arraystretch}{1.03}
\setlength{\tabcolsep}{2.6pt}
\footnotesize
\begin{tabularx}{\textwidth}{@{}l X r c r r@{}}
\toprule
\textbf{Window} & \textbf{Candidate $-$ Reference} & \textbf{$\Delta$NetSR} & \textbf{95\% Percentile CI} & \textbf{Raw $p$} & \textbf{Holm $p$} \\
\midrule
2021--2025 Eval. & CalAbs-LLM $-$ CalAbs-CART & +0.0169 & [$-$0.1534, +0.1988] & 0.8490 & 1.0000 \\
\rowcolor{RowTint}2021--2025 Eval. & CalAbs-LLM $-$ Short-Budget Baseline & +0.0547 & [$-$0.1621, +0.2810] & 0.6108 & 1.0000 \\
2021--2025 Eval. & CART Deep-Tail (Full) $-$ Short-Budget Baseline & $-$0.0849 & [$-$0.3074, +0.0856] & 0.3875 & 1.0000 \\
\rowcolor{RowTint}2021--2025 Eval. & CART Deep-Tail (Full) $-$ Legacy Tight (Tier 0) & +0.0551 & [$-$0.4172, +0.5111] & 0.8026 & 1.0000 \\
2021--2025 Eval. & CalAbs-LLM Deep-Tail (Adv.) $-$ CalAbs-LLM Deep-Tail (No Adv.) & $-$0.1752 & [$-$0.5104, +0.0444] & 0.1989 & 1.0000 \\
\rowcolor{RowTint}2021--2025 Eval. & CalAbs-LLM Deep-Tail (Adv.) $-$ CalAbs-LLM & $-$0.2539 & [$-$0.6040, $-$0.0356] & 0.0682 & 0.6819 \\
2021--2025 Eval. & CalAbs-LLM Deep-Tail (Adv.) $-$ Legacy Tight (Tier 0) & $-$0.0591 & [$-$0.4819, +0.3397] & 0.7585 & 1.0000 \\
\rowcolor{RowTint}2021--2025 Eval. & BalIUT-LLM Deep-Tail (Adv.) $-$ BalIUT-LLM Deep-Tail (No Adv.) & $-$0.1044 & [$-$0.4866, +0.1397] & 0.5262 & 1.0000 \\
2021--2025 Eval. & Rolling LGBM + Deep-Tail $-$ Rolling LightGBM & $-$0.1177 & [$-$0.2859, +0.0203] & 0.1263 & 1.0000 \\
\rowcolor{RowTint}2021--2025 Eval. & Rolling LGBM + Tight (Tier 0) $-$ Rolling LightGBM & $-$0.0510 & [$-$0.4662, +0.3547] & 0.8020 & 1.0000 \\
\midrule
2026 Revealed & CalAbs-LLM $-$ CalAbs-CART & +0.2237 & [$-$0.1519, +0.6130] & 0.2360 & 1.0000 \\
\rowcolor{RowTint}2026 Revealed & CalAbs-LLM $-$ Short-Budget Baseline & $-$0.0356 & [$-$0.4315, +0.3317] & 0.8523 & 1.0000 \\
2026 Revealed & CART Deep-Tail (Full) $-$ Short-Budget Baseline & $-$0.3980 & [$-$1.0369, +0.1264] & 0.1764 & 1.0000 \\
\rowcolor{RowTint}2026 Revealed & CART Deep-Tail (Full) $-$ Legacy Tight (Tier 0) & +0.0786 & [$-$0.6884, +0.7503] & 0.8298 & 1.0000 \\
2026 Revealed & CalAbs-LLM Deep-Tail (Adv.) $-$ CalAbs-LLM Deep-Tail (No Adv.) & $-$0.0258 & [$-$0.5283, +0.4325] & 0.9121 & 1.0000 \\
\rowcolor{RowTint}2026 Revealed & CalAbs-LLM Deep-Tail (Adv.) $-$ CalAbs-LLM & $-$0.5047 & [$-$1.4026, +0.1477] & 0.2020 & 1.0000 \\
2026 Revealed & CalAbs-LLM Deep-Tail (Adv.) $-$ Legacy Tight (Tier 0) & $-$0.0637 & [$-$0.8037, +0.6009] & 0.8639 & 1.0000 \\
\rowcolor{RowTint}2026 Revealed & BalIUT-LLM Deep-Tail (Adv.) $-$ BalIUT-LLM Deep-Tail (No Adv.) & $-$0.1470 & [$-$0.6573, +0.2909] & 0.5303 & 1.0000 \\
2026 Revealed & Rolling LGBM + Deep-Tail $-$ Rolling LightGBM & $-$0.1420 & [$-$1.4487, +0.9641] & 0.8334 & 1.0000 \\
\rowcolor{RowTint}2026 Revealed & Rolling LGBM + Tight (Tier 0) $-$ Rolling LightGBM & +0.3647 & [$-$0.4068, +1.1532] & 0.3515 & 1.0000 \\
\midrule
2018--2026 Full & CalAbs-LLM $-$ CalAbs-CART & $-$0.0120 & [$-$0.1499, +0.1216] & 0.8613 & 1.0000 \\
\rowcolor{RowTint}2018--2026 Full & CalAbs-LLM $-$ Short-Budget Baseline & $-$0.0741 & [$-$0.2343, +0.0823] & 0.3554 & 1.0000 \\
2018--2026 Full & CART Deep-Tail (Full) $-$ Short-Budget Baseline & $-$0.0938 & [$-$0.2338, +0.0280] & 0.1565 & 1.0000 \\
\rowcolor{RowTint}2018--2026 Full & CART Deep-Tail (Full) $-$ Legacy Tight (Tier 0) & +0.2225 & [$-$0.0650, +0.5054] & 0.1198 & 0.9583 \\
2018--2026 Full & CalAbs-LLM Deep-Tail (Adv.) $-$ CalAbs-LLM Deep-Tail (No Adv.) & $-$0.1814 & [$-$0.3810, $-$0.0310] & 0.0417 & 0.3753 \\
\rowcolor{RowTint}2018--2026 Full & CalAbs-LLM Deep-Tail (Adv.) $-$ CalAbs-LLM & $-$0.2554 & [$-$0.4619, $-$0.0987] & 0.0098 & 0.0980 \\
2018--2026 Full & CalAbs-LLM Deep-Tail (Adv.) $-$ Legacy Tight (Tier 0) & $-$0.0131 & [$-$0.2679, +0.2376] & 0.9203 & 1.0000 \\
\rowcolor{RowTint}2018--2026 Full & BalIUT-LLM Deep-Tail (Adv.) $-$ BalIUT-LLM Deep-Tail (No Adv.) & $-$0.1422 & [$-$0.3674, +0.0341] & 0.1555 & 1.0000 \\
2018--2026 Full & Rolling LGBM + Deep-Tail $-$ Rolling LightGBM & $-$0.0875 & [$-$0.3351, +0.1200] & 0.4414 & 1.0000 \\
\rowcolor{RowTint}2018--2026 Full & Rolling LGBM + Tight (Tier 0) $-$ Rolling LightGBM & $-$0.0668 & [$-$0.3509, +0.2149] & 0.6395 & 1.0000 \\
\bottomrule
\end{tabularx}
\tblnote{Note: Each 10-contrast pool-window block forms one within-family Holm adjustment family (paired 10-day circular block bootstrap, 10,000 resamples, seed 42). Across all 60 contrasts (2 pools $\times$ 3 windows), only the two shaded CSI 300 2018--2026 full-sample contrasts referencing Legacy Tight (Tier 0) pass within-family Holm adjustment at $0.05$.}
\end{table}

\clearpage
\begin{table}[!htbp]
\centering
\caption{Parent Lineage, Local Raw Predicate, Branch Side, and Effective Complemented Macro Coverage of Representative Formally Promoted Nodes under \code{CalAbs}}
\label{tab:app_promoted_nodes}
\renewcommand{\arraystretch}{1.12}
\setlength{\tabcolsep}{2.2pt}
\footnotesize
\begin{tabularx}{\textwidth}{@{}l l l c c >{\raggedright\arraybackslash}p{3.45cm} >{\raggedright\arraybackslash}X c@{}}
\toprule
\textbf{Pool} & \textbf{Arm} & \textbf{Node (Par/d)} & \textbf{Side} & \textbf{Log$\to$Elig.} & \textbf{Local Raw Predicate} & \textbf{Effective Macro Coverage (\code{false} Complemented)} & \textbf{Final} \\
\midrule
300 & CART & \code{N6}(N0/d1) & false & 109$\to$111 & (mkt\_vol\_ratio\_5\_20 $\le$ 0.738) \textbf{AND} (mkt\_ret\_60d > 0.039) & (mkt\_vol\_ratio\_5\_20 > 0.738) \textbf{OR} (mkt\_ret\_60d $\le$ 0.039) & Retired \\
\rowcolor{RowTint}300 & LLM & \code{N15}(N0/d1) & true & 331$\to$333 & (mkt\_ret\_60d > 0.003) \textbf{OR} (mkt\_dd\_60d > -0.053) & (mkt\_ret\_60d > 0.003) \textbf{OR} (mkt\_dd\_60d > -0.053) & Hibernated \\
\midrule
500 & CART & \code{N1}(N0/d1) & true & 26$\to$28 & (mkt\_dd\_60d > -0.058) & (mkt\_dd\_60d > -0.058) & Active \\
\rowcolor{RowTint}500 & CART & \code{N4}(N0/d1) & false & 39$\to$41 & (mkt\_cs\_disp\_20d > 0.071) & (mkt\_cs\_disp\_20d $\le$ 0.071) & Active \\
500 & CART & \code{N9}(N4/d2) & true & 131$\to$133 & (mkt\_limit\_dn\_breadth > 0.000) \textbf{AND} (mkt\_cs\_disp\_20d $\le$ 0.067) & [N4] \textbf{AND} (mkt\_limit\_dn\_breadth > 0.000) \textbf{AND} (mkt\_cs\_disp\_20d $\le$ 0.067) & Active \\
\rowcolor{RowTint}500 & CART & \code{N11}(N0/d1) & true & 99$\to$101 & (mkt\_ret\_60d > -0.041) & (mkt\_ret\_60d > -0.041) & Hibernated \\
500 & CART & \code{N13}(N1/d2) & true & 91$\to$93 & (mkt\_limit\_dn\_breadth > 0.000) & [N1] \textbf{AND} (mkt\_limit\_dn\_breadth > 0.000) & Active \\
\rowcolor{RowTint}500 & CART & \code{N20}(N0/d1) & false & 169$\to$171 & (mkt\_cs\_disp\_20d > 0.070) \textbf{AND} (mkt\_ret\_60d $\le$ -0.006) & (mkt\_cs\_disp\_20d $\le$ 0.070) \textbf{OR} (mkt\_ret\_60d > -0.006) & Retired \\
\midrule
500 & LLM & \code{N2}(N0/d1) & false & 25$\to$27 & (mkt\_dd\_60d $\le$ -0.067) & (mkt\_dd\_60d > -0.067) & Retired \\
\rowcolor{RowTint}500 & LLM & \code{N3}(N0/d1) & true & 39$\to$41 & (mkt\_cs\_disp\_20d $\le$ 0.070) & (mkt\_cs\_disp\_20d $\le$ 0.070) & Retired \\
500 & LLM & \code{N6}(N2/d2) & false & 93$\to$95 & (mkt\_cs\_disp\_20d $\le$ 0.065) & [N2] \textbf{AND} (mkt\_cs\_disp\_20d > 0.065) & Retired \\
\rowcolor{RowTint}500 & LLM & \code{N11}(N2/d1) & remet. & 90$\to$92 & No new split predicate & Inherits N2 ((mkt\_dd\_60d > -0.067)) & Active \\
500 & LLM & \code{N14}(N6/d2) & remet. & 171$\to$173 & No new split predicate & Inherits N6 ([N2] \textbf{AND} (mkt\_cs\_disp\_20d > 0.065)) & Hibernated \\
\rowcolor{RowTint}500 & LLM & \code{N17}(N0/d1) & true & 149$\to$151 & (mkt\_dd\_60d $\le$ -0.059) & (mkt\_dd\_60d $\le$ -0.059) & Retired \\
\bottomrule
\end{tabularx}
\tblnote{Note: A \code{false} branch takes the logical complement of the entire local predicate (converting compound predicates by De Morgan's law), whereas leaf re-metric edits inherit the parent coverage condition. At table display precision, CSI 500 \code{CART} node \code{N4} (\code{false} branch) covers cross-sectional dispersion $\le 0.071$, and \code{LLM} node \code{N2} (\code{false} branch) covers 60-day drawdown $> -0.067$. On CSI 300 \code{CalAbs-LLM}, node \code{N15} logs settled epoch 331, commits while preparing epoch 333 forecasts, becomes formally eligible at epoch 333, and terminates in \code{HIBERNATED} status. Over the full trajectory, CSI 500 \code{CalAbs-CART} promotes 18 nodes (9 Active / 3 Hibernated / 6 Retired at end of sample) and \code{CalAbs-LLM} promotes 20 nodes (8 Active / 6 Hibernated / 6 Retired).}
\end{table}

\end{document}